\documentclass[letterpaper,11pt]{article}
\usepackage[T1]{fontenc}
\usepackage{lmodern}
\usepackage{microtype}

\usepackage[margin=1in]{geometry}
\usepackage{amsmath,amssymb,amsthm,mathtools}
\usepackage{graphicx}
\usepackage{booktabs}
\usepackage{xcolor}
\usepackage{enumitem}
\usepackage{todonotes}
\usepackage{tcolorbox}
\usepackage{array}
\usepackage[font=small,labelfont=bf]{caption}
\usepackage{tikz}
\usetikzlibrary{decorations.pathreplacing,positioning,shapes.geometric,arrows.meta,calc}
\usepackage{cite}

\usepackage[
    plainpages=false,
    pdfpagelabels,
    bookmarks=false,
    breaklinks=true,
    linktocpage,
    pagebackref,
    colorlinks=true,
    linkcolor=blue,
    urlcolor=blue,
    citecolor=red
]{hyperref}

\setlist{topsep=3pt,itemsep=2pt,parsep=0pt}

\newtheorem{lemma}{Lemma}
\numberwithin{lemma}{section}
\newtheorem{theorem}[lemma]{Theorem}
\newtheorem{corollary}[lemma]{Corollary}
\newtheorem{definition}[lemma]{Definition}
\newtheorem{observation}[lemma]{Observation}

\newtheorem{proposition}[lemma]{Proposition}
\newtheorem{claim}{Claim}[lemma]
\newenvironment{claimproof}[1][Proof of the claim]%
  {\begin{proof}[#1]}{\end{proof}}
\newcommand{\restatedname}{}
\newtheorem*{restatedthm}{\restatedname}
\newenvironment{restatement}[1]%
  {\renewcommand{\restatedname}{Theorem~\ref*{#1}}\begin{restatedthm}}{\end{restatedthm}}
\theoremstyle{remark}
\newtheorem{remark}[lemma]{Remark}

\newcommand{\defn}[1]{\textcolor[RGB]{128,0,0}{\emph{#1}}}

\definecolor{inkblue}{HTML}{245A79}
\definecolor{inkred}{HTML}{944327}

\newcommand{\lam}{\lambda}                          % thickness threshold  ceil(k^{2/3})
\newcommand{\cT}{\mathcal T}                        % the decomposition tree
\newcommand{\torso}{\operatorname{torso}}
\newcommand{\tw}{\operatorname{tw}}
\newcommand{\ch}{\operatorname{ch}}                 % children of a node
\newcommand{\Eloc}[1]{E^{\mathrm{loc}}_{#1}}        % edges kept at a node
\newcommand{\Pst}{P^\star}                          % the first s-t path on k vertices
\newcommand{\Lst}[1]{L^\star_{#1}}                  % its edges inside the host of a node
\newcommand{\bdry}[1]{\partial_{#1}}                % boundary of a node
\newcommand{\idx}{\operatorname{idx}}               % index (delta, pi, length) of a boundary forest
\newcommand{\off}{\operatorname{off}}               % spine incidences outside the sparsifier
\newcommand{\Opt}{\mathrm{Opt}}                     % forests stored by a child
\newcommand{\First}{\operatorname{First}}           % the node search
\newcommand{\Wit}{\Phi}                             % witness table
\newcommand{\vG}{\vec\Gamma}                        % orientation of the outside matching
\newcommand{\xlen}{x_{\mathrm{len}}}
\newcommand{\xoff}{x_{\mathrm{off}}}
\newcommand{\xwt}{x_{\mathrm{wt}}}
\newcommand{\val}{\operatorname{val}}
\newcommand{\pin}{p_{\mathrm{in}}}
\newcommand{\pout}{p_{\mathrm{out}}}
\newcommand{\cl}{\vartheta}                         % cluster capacity ceil(k^{7/8})
\newcommand{\FF}{\mathbb F}

\tikzset{vtx/.style={circle,draw,fill=white,inner sep=0pt,minimum size=6mm,font=\small},
         root/.style={vtx,fill=black!10,thick},
         arc/.style={-{Stealth[length=1.7mm,width=1.35mm]},line width=.62pt}}

\title{After ETH: Subexponential Parameterized Algorithms for Undirected Paths and Cycles}
\author{%
  Ajaykrishnan E S\thanks{%
    Department of Computer Science,
    University of California, Santa Barbara, USA.
    Email: \href{mailto:aj66@ucsb.edu}{\nolinkurl{aj66@ucsb.edu}}.
    Web: \url{https://ajaykrishnan-es.github.io}.
  }
  \and
  Daniel Lokshtanov\thanks{%
    Department of Computer Science,
    University of California, Santa Barbara, USA.
    Email: \href{mailto:daniello@ucsb.edu}{\nolinkurl{daniello@ucsb.edu}}.
    Web: \url{https://sites.cs.ucsb.edu/~daniello}.
  }
  \and
  Saket Saurabh\thanks{%
    The Institute of Mathematical Sciences, Chennai, India;
    Department of Informatics, University of Bergen, Norway.
    Email: \href{mailto:saket@imsc.res.in}{\nolinkurl{saket@imsc.res.in}}.
    Web: \url{https://sites.google.com/view/sakethome/home}.
  }
  \and
  Jie Xue\thanks{%
    Department of Computer Science,
    New York University Shanghai, China.
    Email: \href{mailto:jiexue@nyu.edu}{\nolinkurl{jiexue@nyu.edu}}.
    Web: \url{https://jie-xue.github.io}.
  }
}
\date{}
\hypersetup{pdftitle={After ETH: Subexponential Parameterized Algorithms for Undirected Paths and Cycles}, pdfauthor={Ajaykrishnan E S, Daniel Lokshtanov, Saket Saurabh, Jie Xue}}
\begin{document}
\pagenumbering{gobble}
\maketitle
\begin{abstract}
Finding a simple path on $k$ vertices in an $n$-vertex graph is a classical problem in parameterized algorithms. For undirected graphs, Bj\"orklund, Husfeldt, Kaski, and Koivisto gave a randomized algorithm running in $1.66^k n^{O(1)}$ time. For directed graphs, Williams gave a randomized algorithm running in $2^k n^{O(1)}$ time, and Nederlof gave a deterministic algorithm running in $2^{k+o(k)}n^{O(1)}$ time.

When $k=n$, the problem is {\sc Hamiltonian Path}. Recent algorithms for counting satisfying assignments of fixed-width CNF formulas yield a $2^{o(n)}$-time algorithm for {\sc Hamiltonian Path}, even on directed graphs. Does $k$-Path admit a $2^{o(k)}n^{O(1)}$-time algorithm when $k$ can be much smaller than $n$?

\begin{itemize}[leftmargin=*,nosep]
\item We give a randomized algorithm that finds a simple path on $k$ vertices in an undirected graph in $2^{O(k\log\log k/(\log k)^{1/4})}n^{O(1)}$ time.
\item We show that a deterministic algorithm for {\sc Directed $k$-Path} running in $2^{k/s(k)}n^{O(1)}$ time for some computable, nondecreasing, unbounded function $s\colon\mathbb N\to\mathbb N_{\ge1}$ would imply $\mathsf{FPT}=\mathsf{W}[1]$.
\end{itemize}

% The same approach finds an undirected cycle of length at least $k$ within the same running time. For every fixed $c\ge1$, it also finds a cycle of length exactly $k$ within this bound on graphs in which every cycle has at most $ck$ edges. Our undirected algorithms use the Boolean tensor contraction theorem underlying OpenAI's algorithm for counting satisfying assignments.

\end{abstract}
\setcounter{tocdepth}{2}
\begingroup
% \footnotesize
\let\tocaddvspace\addvspace
\renewcommand{\addvspace}[1]{\tocaddvspace{2pt}}
\newpage
\tableofcontents
\endgroup
\newpage
\pagenumbering{arabic}

\section{Introduction}\label{sec:intro}
% \input{k-path-Humanization-Attempt/1_Introduction}
% Alternative introduction for main_with_hardness.tex.
% The original introduction is retained in 1_Introduction_AI.tex.

\newcommand{\FPT}{\mathsf{FPT}}
\newcommand{\Wone}{\mathsf{W}[1]}
\newcommand{\mcclique}{\textnormal{\sc Multicolored Clique}}
\newcommand{\dpath}{\textnormal{\sc Directed \(k\)-Path}}
\newcommand{\MainThmStatement}{%
    If \dpath{} admits a deterministic algorithm with running time \(2^{k/s(k)}N^{O(1)}\) for some computable, nondecreasing, and unbounded function \(s\colon\mathbb N\to\mathbb N_{\ge1}\), where \(N\) is the input size, then \(\FPT=\Wone\).%
}

Finding a simple path on $k$ vertices in an $n$-vertex graph is a classical problem in parameterized algorithms. The parameter is $k$, and the host graph may be arbitrarily large compared to the desired path. In {\sc Undirected $k$-Path} the input graph is undirected; in {\sc Directed $k$-Path} the path must follow the orientations of the arcs. Both problems have algorithms with running time $2^{O(k)}n^{O(1)}$~\cite{AlonYusterZwick1995}. For undirected graphs, Bj\"orklund, Husfeldt, Kaski, and Koivisto~\cite{BjorklundHusfeldtKaskiKoivisto2017} obtained a randomized algorithm running in $O^*(1.66^k)$ time. For directed graphs, Williams~\cite{Williams2009} gave a randomized $O^*(2^k)$-time algorithm, and Nederlof~\cite{Nederlof2025} obtained a deterministic $2^{k+o(k)}n^{O(1)}$-time algorithm. Here $O^*$ suppresses factors polynomial in the input size.

When $k=n$, the problem is {\sc Hamiltonian Path}. Under the Exponential Time Hypothesis (ETH)~\cite{ImpagliazzoPaturi2001,ImpagliazzoPaturiZane2001}, standard reductions from sparse {\sc 3-SAT} rule out a $2^{o(n)}$-time algorithm for {\sc Hamiltonian Path}, and hence a $2^{o(k)}n^{O(1)}$-time algorithm for {\sc $k$-Path}. Recent manuscripts of OpenAI~\cite{OpenAI2026ETH} and Claude~\cite{Claude2026SAT} report subexponential algorithms for counting satisfying assignments of CNF formulas of fixed clause width. These results have led to subexponential algorithms for {\sc Hamiltonian Path} and {\sc Hamiltonian Cycle}, including on directed graphs~\cite{KoanaKumabeNederlof2026,ham-working}.

A subexponential algorithm for {\sc Hamiltonian Path} does not settle the parameterized problem. Its running time depends on the number of vertices of the host graph, which may be much larger than $k$. 
% Similarly, specifying $k$ vertices with $O(k\log n)$ bits does not by itself give a running time of $2^{o(k)}n^{O(1)}$. 
This leads to the following question.
\begin{quote}
Does {\sc $k$-Path} admit an algorithm with running time $2^{o(k)}n^{O(1)}$ on arbitrary host graphs?
\end{quote}
We give such a randomized algorithm for undirected graphs, using a Boolean tensor contraction result from~\cite{OpenAI2026ETH}. For directed graphs, we show that a deterministic algorithm with this dependence on $k$ would imply $\FPT=\Wone$. Our undirected algorithm also extends to finding a cycle of length at least $k$.

\subsection{Our results}\label{subsec:results}

We state the algorithms and their dependence on tensor contraction, followed by the hardness result for directed graphs. All path sizes count vertices, whereas cycle lengths count edges.

\paragraph{The contraction result used by the algorithms.}
Our algorithms use the Boolean tensor contraction bound stated in Lemma~\ref{lem:interface} of Section~\ref{sec:prelim}, which is obtained from Theorem~D.1 of~\cite{OpenAI2026ETH}. A Boolean tensor network consists of local zero-one tables whose inputs are bits shared between pairs of tables. Its value over $\mathbb F_2$ is the parity of the number of assignments for which every table returns one. The result evaluates a bipartite network with $O(N)$ shared bits and $O(N)$ tables, each reading at most $\lceil N^{9/10}\rceil$ bits, in time $(N+L)^{O(1)}2^{O(N/\sqrt{\log N})}$, where $L$ is the total description length of the explicitly given tables. We use this quantitative contraction bound throughout. A qualitative subexponential decision algorithm for {\sc 3-SAT} alone is not the premise of our algorithms.

\paragraph{Algorithms for undirected graphs.}
Our first theorem gives a subexponential dependence on the target number of vertices.

\begin{theorem}\label{thm:normal-kpath}
Assuming the Boolean tensor contraction bound of Lemma~\ref{lem:interface}, there is a randomized algorithm for {\sc Undirected $k$-Path} with running time
\[
 2^{O(k\log\log k/(\log k)^{1/4})}n^{O(1)}
\]
for $k\ge64$. If a path on $k$ vertices exists, the algorithm returns one with probability at least $2/3$. Every returned path is a valid witness in the input graph.
\end{theorem}

In the \emph{{\sc Long Cycle}} problem, the input is an undirected graph and an integer $k$, and the task is to find a simple cycle with at least $k$ edges. The same running time is obtained for this problem.

\begin{theorem}\label{thm:normal-longcycle}
Assuming the Boolean tensor contraction bound of Lemma~\ref{lem:interface}, there is a randomized algorithm for {\sc Long Cycle} with running time $2^{O(k\log\log k/(\log k)^{1/4})}n^{O(1)}$ for $k\ge64$. If a cycle of length at least $k$ exists, the algorithm returns one with probability at least $2/3$. Every returned cycle is a valid witness in the input graph.
\end{theorem}

% The cycle argument also yields an exact-length result when the maximum cycle length is bounded in terms of $k$.

% \begin{corollary}\label{cor:normal-bounded-exactcycle}
% Assume the Boolean tensor contraction bound of Lemma~\ref{lem:interface}. For every fixed constant $c\ge1$, there is a randomized algorithm that finds a cycle of exactly $k$ edges in an undirected graph in which every cycle has length at most $ck$. For $k\ge64$, its running time is $2^{O_c(k\log\log k/(\log k)^{1/4})}n^{O(1)}$. If such a cycle exists, the algorithm returns one with probability at least $2/3$, and every returned cycle is a valid witness.
% \end{corollary}

% For smaller fixed $k$, enumeration handles paths and cycles of exactly $k$ edges. 
% For {\sc Long Cycle}, we first inspect the fundamental cycles of a spanning tree and then, if necessary, enumerate the bounded range of lengths supplied by Lemma~\ref{lem:cycle-window} in Section~\ref{sec:long-cycles}.

\paragraph{Hardness for directed graphs.}
The following theorem is independent of the contraction result.

\begin{theorem}\label{thm:main}
\MainThmStatement
\end{theorem}

The requirement that $s$ be computable ensures that the resulting algorithm for {\sc Multicolored Clique}, parameterized by the number of color classes, has a computable dependence on its parameter. This convention is standard in formulations of subexponential parameterized running times~\cite{CyganFKLMPPS15,ChenEickmeyerFlum2012,Molter2026LowerBounds} and covers the explicit running times considered here.

The undirected algorithm is randomized, whereas Theorem~\ref{thm:main} concerns deterministic algorithms. Our reduction is deterministic, so a bounded-error randomized algorithm for {\sc Directed $k$-Path} with the stated running time would give a bounded-error randomized FPT algorithm for {\sc Multicolored Clique}. Thus a separation between the directed and undirected problems within the randomized model additionally requires the assumption that {\sc Multicolored Clique} has no randomized FPT algorithm.

\subsection{Our approach}\label{subsec:techniques}

The undirected algorithm combines a decomposition of the host graph with sparsification inside its parts. We outline how these ingredients let us preserve a solution and search for it using tensor contraction. Section~\ref{sec:overview} gives a more detailed account.

\paragraph{A decomposition with small boundaries.}
An undirected depth-first search either finds a path on $k$ vertices or gives a path decomposition of width less than $k$. A standard connectivity dynamic program on this decomposition has a single-exponential dependence on $k$. We instead construct a tree decomposition with adhesions of size $O(k^{2/3})$. Each bag contains a path, called its \emph{spine}, on fewer than $k$ vertices. After deleting the spine, the torso of the bag has treewidth $O(k^{2/3})$. Here the torso includes clique edges on the intersections with neighboring bags. The small adhesions bound the number of states passed between parts of the graph, and the thin remainder permits local computations inside each bag. Section~\ref{sec:decomposition} proves the decomposition lemma.

\paragraph{Sparse excursions and witness tables.}
Fix two endpoints and an order on the edges of the input graph. Let $P^\star$ be the first solution in the induced order on edge sets. A portion of this path between consecutive visits to a spine is an \emph{excursion}. The sparsification lemma constructs a list of sparse subgraphs such that one member contains all short excursions of the canonical solution in the subgraph handled at and below a node. Representative families handle the internal vertices of the excursions. Section~\ref{sec:excursions} extends the sparsification argument from our companion paper on {\sc Hamiltonicity}~\cite{ham-working} to this setting.

Our table indices record the degree at each boundary vertex, the partition induced on the used boundary vertices by the inside paths, and the number of selected edges. We store a forest at each marked index. Some feasible indices may remain unmarked. The invariant is that the restriction of $P^\star$ is stored at every node.

We find the forests by querying an \emph{outside matching}, which describes how the endpoints of the inside paths are joined outside the current subgraph. For each query we recover the earliest compatible forest and store it under its inside partition $\pi$. The query corresponding to the exterior of $P^\star$ recovers its restriction. An earlier compatible forest would produce an earlier global solution. The same argument applies at an internal node once every child has stored its restriction of $P^\star$. Section~\ref{sec:algorithm} first presents the table and this invariant, then a single-exponential search at a leaf, and finally the subexponential searches at leaves and internal nodes.

\paragraph{Evaluating the searches.}
Each search is expressed as a network of local computations. We group bags of the thin remainder into clusters. A cluster processes its local edges and, at an internal node, the stored options of its children. It reports its contribution at vertices shared with other clusters and at the spine. Other nodes check that these contributions give the required degrees. The checks count oriented selections modulo two. Unwanted cycle components cancel because each can be oriented in two ways. Random weights distinguish the remaining selections with sufficient probability. At leaves the weights are assigned to edges; at internal nodes they are assigned to local edges and nonempty child options.

If the sparsifier has maximum degree $\Delta$, the network has $O(k\Delta)$ possible reports. A selection of $\ell\le k-1$ edges activates at most $2\ell$ reports. Encoding the active positions and their values reduces the total number of shared bits to $O(k\log(2+\Delta))$. We choose the parameters so that $\log(2+\Delta)=O((\log k)^{1/4}\log\log k)$. Together with bounds on the size and computation time of each local table, the quantitative tensor contraction result gives the running time in Theorem~\ref{thm:normal-kpath}. These bounds are established in Section~\ref{sec:normal-bits} and extended to internal nodes in Section~\ref{sec:normal-internal}.

\paragraph{Cycles and directed hardness.}
For {\sc Long Cycle}, the decomposition must return a cycle when it stops early. Section~\ref{sec:long-cycles} maintains a cycle through the detour argument. If the decomposition finishes, the path searches find a path between the endpoints of an input edge, which closes the cycle.

For directed graphs, we reduce {\sc Multicolored Clique} with $q$ color classes and $n$ vertices to {\sc Directed $k$-Path} with target $k'=O(q^2\log n)$. Binary trees encode vertex choices in $O(\log n)$ path vertices. Repeated choices are forced to agree by intersections that a simple directed path cannot revisit. The logarithmic dependence on $n$ makes a $2^{k/s(k)}N^{O(1)}$-time algorithm yield an FPT algorithm parameterized by $q$, using the approach of~\cite{CaiJuedes2003,ChenGrohe2007,Molter2026LowerBounds}. Section~\ref{sec:hardness} gives the reduction and the running-time argument.

\subsection{Related work}

We place our results in the development of algorithms for small paths, subexponential algorithms on restricted graph classes, and recent transfers from faster satisfiability algorithms.

\paragraph{Parameterized path algorithms.}
Monien~\cite{Monien1985} and Bodlaender~\cite{Bodlaender1989} established fixed-parameter tractability of {\sc $k$-Path} parameterized by $k$. Color-coding~\cite{AlonYusterZwick1995} gave the first $2^{O(k)}n^{O(1)}$-time algorithm and applies more generally to patterns of bounded treewidth. Later improvements used divide-and-color~\cite{KneisMolleRichterRossmanith2006,ChenEtAl2009}, detection of multilinear monomials~\cite{Koutis2008,Williams2009}, and representative families~\cite{flps,ShachnaiZehavi2016,Zehavi2015,Tsur2019}. Representative families also give a $2^{O(k)}n^{O(1)}$-time algorithm for {\sc Long Cycle}~\cite{flps}. The dynamic representative sets of Nederlof~\cite{Nederlof2025} yield a deterministic algorithm for weighted {\sc Directed $k$-Path} in time $2^{k+O(\sqrt k\log^2k)}(n+m)\log n$ in the word RAM model with word-size weights.

Extensor coding~\cite{BrandDellHusfeldt2018} connects path detection with exterior algebra and approximate counting. Determinantal sieving~\cite{EibenKoanaWahlstrom2025} extends the $O^*(1.66^k)$ bound to {\sc Long $(s,t)$-Path} in undirected graphs. Under Strassen's asymptotic rank conjecture, Bj\"orklund, Kaski, Koana, and Nederlof~\cite{BjorklundKaskiKoanaNederlof2026} obtain a randomized $O^*(c^k)$-time algorithm for {\sc Directed $k$-Path} for every $c>2^{H(1/3)}\approx1.8899$, where $H$ is the binary entropy function. The lower bounds of Koutis and Williams~\cite{KoutisWilliams2016} concern algorithms evaluating polynomials over group algebras and are restricted to that framework.

\paragraph{Restricted graph classes.}
Bidimensionality~\cite{DFHT2005} implies that an $H$-minor-free graph either contains a path on $k$ vertices or has treewidth $O_H(\sqrt k)$. Connectivity dynamic programming~\cite{DPBF2010,DFT2012} then gives a $2^{O_H(\sqrt k)}n^{O(1)}$-time algorithm for {\sc Undirected $k$-Path}. Subexponential algorithms are also known on unit disk graphs~\cite{FLPSZ2020}, map graphs~\cite{FLPSZ2026Map}, and graphs of polynomial growth~\cite{MarxPilipczuk2017Growth}.

For directed graphs, large treewidth of the underlying graph does not guarantee a long directed path. Low-treewidth pattern covering~\cite{FLMPPS2022} gives a randomized $2^{O(\sqrt k\log^2k)}n^{O(1)}$-time algorithm when the underlying graph excludes a fixed apex graph as a minor. Nederlof~\cite{Nederlof2020} gives a different approach to detecting and counting patterns in planar graphs. Marx, Pilipczuk, and Pilipczuk~\cite{MPP2026} extend randomized subexponential algorithms for {\sc Directed $k$-Path} to every fixed-minor-free class. Their pattern-sparse tree decompositions control the intersection of the unknown pattern with each bag even when the bags are large. Our decomposition applies to arbitrary undirected graphs and controls the adhesions and the treewidth remaining after deletion of each spine.

\paragraph{Hamiltonicity and transfers from faster satisfiability.}
The classical algorithms of Bellman~\cite{Bellman1962} and Held and Karp~\cite{HeldKarp1962} solve {\sc Hamiltonicity} in $O^*(2^n)$ time. Determinant sums gave an improved base for undirected graphs~\cite{Bjorklund2014Hamiltonicity}, and Koana and Kumabe~\cite{KoanaKumabe2026} obtained a randomized $O^*(1.9133^n)$-time algorithm for directed graphs. Using a container-based sparsification, Koana, Kumabe, and Nederlof~\cite{KoanaKumabeNederlof2026} obtain a deterministic polynomial-space algorithm for directed {\sc Hamiltonicity} with running time $2^{O(n(\log\log n)^2/\sqrt{\log n})}$.

Our companion paper~\cite{ham-working} uses bounded-width counting algorithms from~\cite{OpenAI2026ETH,Claude2026SAT} to solve {\sc Hamiltonian Path} and {\sc Hamiltonian Cycle}, in directed and undirected graphs, in randomized time $2^{O_\varepsilon(n/\log^{1/2-\varepsilon}n)}$ for every fixed $\varepsilon\in(0,1/2)$. Its deterministic sparsification produces $2^{O(n/\log n)}$ spanning subgraphs of polylogarithmic outdegree, one of which preserves a Hamiltonian cycle whenever one exists. The present paper extends this sparsification to short excursions and combines it with a decomposition to obtain a dependence on $k$.

Kundu, Panolan, Saurabh, Xue, and Zehavi~\cite{KunduPanolanSaurabhXueZehavi2026} develop a framework for transferring subexponential satisfiability and counting algorithms to parameterized problems. Tsur~\cite{Tsur2026Modification} gives such algorithms for graph modification problems. On the lower-bound side, Molter~\cite{Molter2026LowerBounds} develops reductions under $\FPT\ne\Wone$ that encode clique choices in few bits, following connections between subexponential and parameterized complexity studied in~\cite{CaiJuedes2003,ChenGrohe2007}.

\paragraph{Kernelization.}
Subexponential dependence on $k$ does not imply a polynomial kernel. Parameterized by $k$, {\sc $k$-Path} has no polynomial kernel unless ${\sf NP}\subseteq{\sf coNP/poly}$~\cite{BodlaenderDowneyFellowsHermelin2009,FortnowSanthanam2011}. Polynomial Turing kernels are known on restricted graph classes~\cite{JPW2019}. We refer to~\cite{Jansen2026QuoVadis} for a survey of kernelization.

\section{Technical overview}\label{sec:overview}
This section describes the algorithm for {\sc $k$-Path} without proofs. Precise definitions follow in the sections cited. Throughout, $\lam\coloneqq\lceil k^{2/3}\rceil$.

\subsection{One bag: a spine and a thin remainder}\label{sec:ov-bag}

\begin{figure}[htbp]
\centering
\begin{tikzpicture}[x=1cm,y=1cm,font=\small,
  sp/.style={circle,fill=black,inner sep=0pt,minimum size=3.4pt},
  adh/.style={circle,draw=inkred,fill=white,line width=.8pt,inner sep=0pt,minimum size=4.4pt},
  gate/.style={circle,draw=inkblue,fill=inkblue!30,line width=.6pt,inner sep=0pt,minimum size=4.4pt}]
% bag outline
\draw[rounded corners=9pt,black!40,line width=.7pt] (-0.7,-1.75) rectangle (12.7,1.75);
\node[anchor=north west,black!65] at (-0.55,1.7) {bag $\beta(u)$};
% adhesion to the parent
\draw[inkred,dashed,rounded corners=5pt] (4.3,0.75) rectangle (7.7,1.45);
\foreach \x in {4.8,5.6,6.4,7.2} \node[adh] at (\x,1.1) {};
\node[inkred,anchor=west] at (7.85,1.1) {$\sigma(u)$, shared with the parent};
\draw[black!45] (5.6,1.1)--(5,0) (6.4,1.1)--(8,0);
% spine
\draw[line width=1.4pt] (0,0)--(12,0);
\foreach \x in {0,1,...,12} \node[sp] at (\x,0) {};
\node[anchor=south west] at (9.1,0.06) {spine $P_u$};
% a thin block kept in the bag
\draw[fill=black!7,draw=black!55] (1.7,-1.05) ellipse (1.25 and .42);
\node at (1.7,-1.05) {thin block, kept};
\draw[black!45] (0,0)--(0.8,-0.78) (1,0)--(1.4,-0.64) (2,0)--(2.0,-0.64) (3,0)--(2.6,-0.78);
% two children
\draw[fill=inkblue!9,draw=inkblue] (4.6,-1.25)--(6.6,-1.25)--(5.6,-2.75)--cycle;
\draw[fill=inkblue!9,draw=inkblue] (8.6,-1.25)--(10.6,-1.25)--(9.6,-2.75)--cycle;
\node[inkblue] at (5.6,-2.05) {$H_c$};
\node[inkblue] at (9.6,-2.05) {$H_{c'}$};
\foreach \x in {5.0,5.6,6.2} \node[gate] at (\x,-1.25) {};
\foreach \x in {9.0,9.6,10.2} \node[gate] at (\x,-1.25) {};
\draw[inkblue!70] (4,0)--(5.0,-1.25) (5,0)--(5.6,-1.25) (6,0)--(5.6,-1.25) (7,0)--(6.2,-1.25);
\draw[inkblue!70] (9,0)--(9.0,-1.25) (10,0)--(9.6,-1.25) (11,0)--(10.2,-1.25);
\foreach \x in {4,5,6,7,9,10,11} \node[gate] at (\x,0) {};
\node[inkblue,anchor=west] at (10.75,-1.25) {$\sigma(c')$};
\end{tikzpicture}
\caption{A node $u$ of the decomposition. The spine $P_u$ has fewer than $k$ vertices and may be adjacent to everything in the bag. Away from the spine the bag has treewidth $O(\lam)$. Each child host meets the bag in an adhesion of $O(\lam)$ vertices (blue), some on the spine and some off it.}
\label{fig:one-bag}
\end{figure}
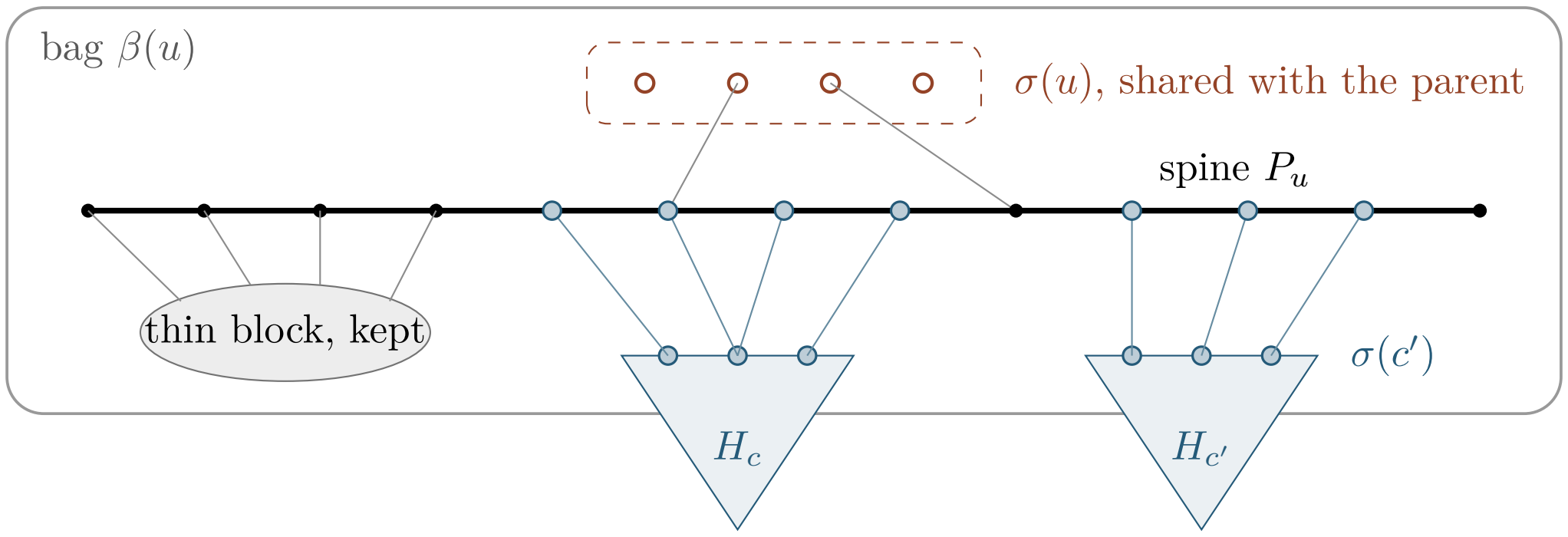

The recursion stack of an undirected depth-first search is a path. If some stack contains $k$ vertices we are done. Otherwise the stacks give a path decomposition of width less than $k$, but consecutive bags may share almost the whole stack. Lemma~\ref{lem:decomposition} trades this for a rooted tree decomposition in which every node $u$ has the following (Figure~\ref{fig:one-bag}).
\begin{itemize}
\item A \emph{host} $H_u$, the connected subgraph of $G$ handled in the subtree of $u$. It touches the rest of $G$ only at the adhesion $\sigma(u)$, and $|\sigma(u)|=O(\lam)$.
\item A \emph{spine} $P_u$, a path on fewer than $k$ vertices inside the bag.
\item A tree decomposition of width $O(\lam)$ of the bag with the spine deleted, with the adhesions made into cliques.
\end{itemize}
The spine starts as a search stack that balances the vertices inherited from the parent. Let a \emph{thick} part be a 2-connected block outside the spine to which more than $\lam$ spine vertices attach at distinct places. Two of these spine vertices are within distance $k/\lam$ along the spine, and unless the block has treewidth less than $\lam$ they can be joined through it by a detour of length at least $\lam/2$. Replacing the short interval by the detour lengthens the spine by at least $\lam/4$, so after fewer than $4k/\lam$ replacements either the spine has $k$ vertices or nothing thick is left. What is not thick either has small treewidth and stays in the bag, or is cut off by $O(\lam)$ vertices and becomes a child.

\subsection{What a node stores}\label{sec:ov-table}

Fix terminals $s,t$ and an order on $E(G)$. Edge sets are compared at the first edge in which they differ, and the set without that edge is the \emph{earlier} one. If an $s$-$t$ path on $k$ vertices exists, let $\Pst$ be the first one. The algorithm never knows $\Pst$, but every step is designed to keep it.

The edges of an $s$-$t$ path inside $H_u$ form a linear forest $L$ whose path ends lie on the \emph{boundary} $\bdry u\coloneqq\sigma(u)\cup(\{s,t\}\cap V(H_u))$. Its \emph{index} records the degree $\delta_L(v)\in\{0,1,2\}$ of each boundary vertex, the partition $\pi_L$ of the used boundary vertices into the paths of $L$, and $|L|$. These are the usual states of a dynamic program for Hamiltonian Path, with a length added. Node $u$ keeps a \emph{witness table} $\Wit_u$ that stores at most one forest per index. Let $\Lst u\coloneqq E(\Pst)\cap E(H_u)$. The invariant is
\[
 \Wit_u[\idx(\Lst u)]=\Lst u\qquad\text{for every node }u .
\]
At the root the boundary is $\{s,t\}$ and the invariant says that the table contains $\Pst$.

The witness table may leave a feasible inside partition $\pi$ unmarked. To find the witnesses, we query an \emph{outside matching} $\Gamma$. It pairs the boundary vertices of degree one and describes how paths inside $H_u$ could be joined outside it. For each choice of degrees $\delta$, length $\ell$, and matching $\Gamma$, we seek the earliest available forest $L$ of those degrees and length that forms a single cycle with the connectors of $\Gamma$. We store $L$ under its own inside partition $\pi_L$.

To see why these queries keep the required forest, suppose $\Lst u$ is nonempty. Closing $\Pst$ with a private $s$-$t$ connector gives a cycle. Its portions outside $\Lst u$ induce one of the matchings we query. An earlier forest closing this matching with the same degrees and length would give an earlier $s$-$t$ path on $k$ vertices by replacing $\Lst u$ (Lemma~\ref{lem:exchange}). At a leaf, every boundary forest is available. At an internal node, the local edges of $\Lst u$ together with its restrictions stored by the children make $\Lst u$ available. The empty forest is always stored. This gives the invariant from the leaves to the root (Proposition~\ref{prop:invariant}).

\subsection{Three ways to pay for the spine}\label{sec:ov-spine}

It remains to run this search. Away from the spine the bag has treewidth $O(\lam)$, and a dynamic program over it costs $2^{O(\lam)}$. The difficulty is the spine: it has up to $k-1$ vertices, each of unbounded degree, and $\Pst$ may visit all of them. Call an end of a solution edge at a spine vertex a \emph{spine incidence}. We count solutions modulo two with every edge oriented, so a spine incidence is incoming or outgoing. There are three ways to make the count respect the degree constraint at spine vertices.
\begin{description}[leftmargin=1.3em,itemsep=2pt]
\item[State.] Keep two bits per spine vertex in every dynamic-programming state. This costs $4^k$.
\item[Slots.] Guess in advance the set $\eta$ of pairs (spine vertex, direction) that the solution will occupy, let every edge check that its spine incidences are in $\eta$, and use inclusion--exclusion modulo two to force every guessed pair to be occupied exactly once (Lemma~\ref{lem:slot-sieve}). The cost is the number of guesses. If all spine incidences are slots this is again $2^{O(k)}$.
\item[Wires.] Cut the thin part of the bag into clusters. For every candidate edge at a spine vertex $v$ introduce a shared variable, a \emph{wire}, between the cluster that owns the edge and a check at $v$. The count becomes the value of a tensor network, which the contraction theorem (Lemma~\ref{lem:interface}) evaluates in time subexponential in the number of shared bits. This is affordable only if few edges at each spine vertex are candidates.
\end{description}

Section~\ref{sec:warmup} runs the search at a leaf with slots only. This gives a $2^{O(k)}n^{O(1)}$ algorithm that does not use the contraction theorem and already contains the closing by $\Gamma$, the cancellation of cycles, the isolation of a single solution, and the recovery of the first forest. Its only expensive step is the guess of $\eta$.

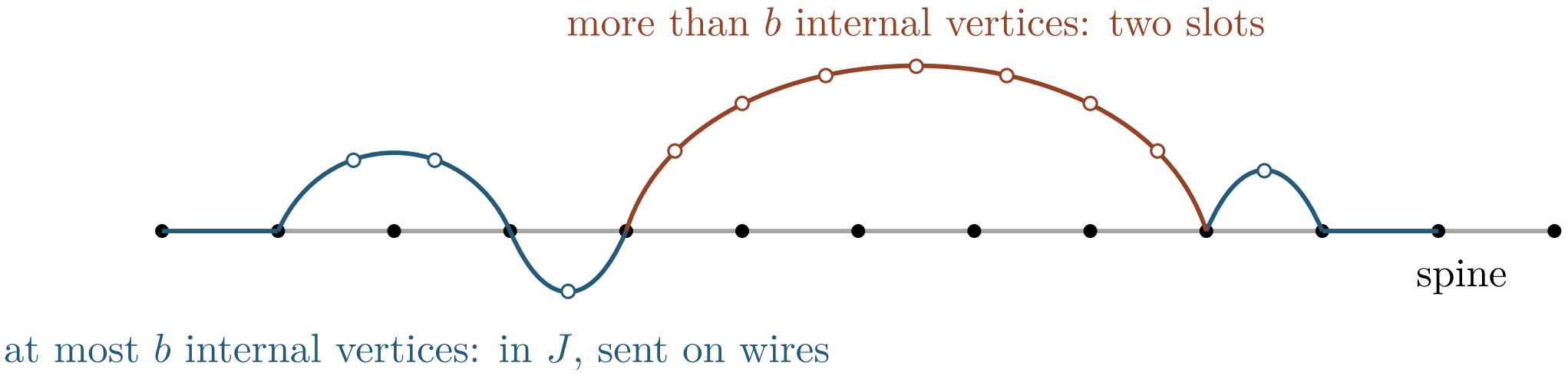
\begin{figure}[htbp]
\centering
\begin{tikzpicture}[x=1cm,y=1cm,font=\small,
  sp/.style={circle,fill=black,inner sep=0pt,minimum size=3.4pt},
  iv/.style={circle,draw=inkblue,fill=white,line width=.6pt,inner sep=0pt,minimum size=3.2pt},
  lv/.style={circle,draw=inkred,fill=white,line width=.6pt,inner sep=0pt,minimum size=3.2pt}]
\draw[black!35,line width=1.1pt] (0,0)--(12,0);
\foreach \x in {0,1,...,12} \node[sp] at (\x,0) {};
% short excursions
\draw[inkblue,line width=1.1pt] (0,0)--(1,0);
\draw[inkblue,line width=1.1pt] (1,0) .. controls (1.4,0.9) and (2.6,0.9) .. (3,0);
\node[iv] at (1.65,0.61) {}; \node[iv] at (2.35,0.61) {};
\draw[inkblue,line width=1.1pt] (3,0) .. controls (3.3,-0.7) and (3.7,-0.7) .. (4,0);
\node[iv] at (3.5,-0.52) {};
\draw[inkblue,line width=1.1pt] (9,0) .. controls (9.3,0.7) and (9.7,0.7) .. (10,0);
\node[iv] at (9.5,0.52) {};
\draw[inkblue,line width=1.1pt] (10,0)--(11,0);
% long excursion
\draw[inkred,line width=1.1pt] (4,0) .. controls (4.6,1.9) and (8.4,1.9) .. (9,0);
\foreach \p in {(4.42,0.69),(5.0,1.1),(5.72,1.34),(6.5,1.42),(7.28,1.34),(8.0,1.1),(8.58,0.69)} \node[lv] at \p {};
\node[inkblue,anchor=north] at (2.2,-0.75) {at most $b$ internal vertices: in $J$, sent on wires};
\node[inkred,anchor=south] at (6.5,1.55) {more than $b$ internal vertices: two slots};
\node[anchor=north] at (11.2,-0.12) {spine};
\end{tikzpicture}
\caption{The canonical path against the spine (grey). Blue excursions are short and lie in one sparse subgraph $J$. A red excursion is long, so there are at most $k/(b+2)$ of them, and only their two spine incidences each are guessed.}
\label{fig:ov-excursions}
\end{figure}

The sparsifier removes most of that guess. Between two consecutive visits of $\Pst$ to the spine lies an \emph{excursion}. Theorem~\ref{thm:sparsifier} produces a list of $2^{o(k)}$ subgraphs of $H_u$ of maximum degree $\Delta=2^{O(b\log b)}$, one of which, call it $J$, contains every excursion of $\Pst$ with at most $b$ internal vertices. Spine incidences on edges of $J$ are sent on wires, of which there are only $O(k\Delta)$. An excursion that is not in $J$ has more than $b$ internal vertices, so $\Pst$ has at most $k/(b+2)$ of them, and only $O(k/b+\lam)$ spine incidences are left to be guessed as slots (Figure~\ref{fig:ov-excursions}).

\subsection{Where the exponent comes from}\label{sec:ov-balance}

Two costs depend on the excursion threshold $b$ in opposite directions.
\begin{itemize}
\item \emph{Slots.} We choose $O(k/b)$ of fewer than $2k$ slots and run inclusion--exclusion over them:
\[
 \binom{2k}{O(k/b)}\,2^{O(k/b)}=2^{O((k/b)\log b)} .
\]
\item \emph{Wires.} There are $O(k\Delta)$ wires, but a solution with at most $k-1$ edges makes at most $2(k-1)$ of them nonzero. Naming the nonzero wires takes $\log_2\binom{O(k\Delta)}{2k}=O(k\log\Delta)=O(kb\log b)$ shared bits, and no group of nodes reads more than $O(k^{7/8})$ of them (Section~\ref{sec:normal-bits}). Lemma~\ref{lem:interface} with $N=O(kb\log b)$ gives
\[
 2^{O(kb\log b/\sqrt{\log k})} .
\]
\end{itemize}
The two exponents agree when $b^2=\sqrt{\log k}$. With $b=\lceil(\log_2k)^{1/4}\rceil$ both are $O(k\log\log k/(\log k)^{1/4})$. Every other step costs $2^{O(k/b)}$ or less; Table~\ref{tab:exponents} lists them. Processing arbitrarily many host edges inside a cluster contributes only a factor polynomial in $n$.

\subsection{Counting, isolating, recovering}\label{sec:ov-parity}

The network counts, modulo two, oriented edge sets in which every vertex has equal in- and out-degree, apart from the two ends of one opened pair of $\Gamma$. Such a set is a directed path between those ends together with some directed cycles. Reversing a cycle gives another such set, so sets with a cycle cancel and the survivors are exactly the forests that close $\Gamma$ into one cycle (Lemma~\ref{lem:orientation}). Distinct survivors may still cancel each other. Random edge weights separate them with constant probability (Lemma~\ref{lem:isolation}), which turns the parity into a one-sided feasibility test. Scanning the edges in order and asking each time whether a forest still exists without the next edge recovers the first forest (Lemma~\ref{lem:recovery}).

\subsection{Where the graph must be undirected}\label{sec:ov-undirected}

\begin{enumerate}
\item \emph{Depth-first search.} A finished vertex has no undiscovered neighbour, so a search stack separates the graph; and all non-tree edges join an ancestor to a descendant (Lemmas~\ref{lem:two-gates} and~\ref{lem:balanced-spine}).
\item \emph{Detours.} The interval of the spine between two attachment vertices is replaced by a path through a block, which may be traversed in either direction (Lemma~\ref{lem:improve}).
\item \emph{Exchange.} Replacing several excursions at once may pair the exposed spine vertices differently, so that a kept piece of the path is traversed backwards (Lemma~\ref{lem:collection-replacement} and Figure~\ref{fig:remainder}). The same happens when $L$ replaces $\Lst u$.
\item \emph{Cancellation.} Every cycle has two orientations. In a digraph it has one, and nothing cancels.
\end{enumerate}

\subsection{Cycles}\label{sec:ov-cycles}

For {\sc Long Cycle} the decomposition must itself return a valid witness if it stops early. Section~\ref{sec:long-cycles} therefore keeps a cycle, not a path, as the spine while it is being lengthened. If the decomposition finishes, a bounded-witness lemma reduces the search to cycles of length between $k$ and $2k-4$, and the path algorithm looks for a path of the right length between the ends of an input edge, which then closes the cycle.

\section{Preliminaries and the contraction theorem}\label{sec:prelim}
\subsection{Graphs and tree decompositions}

All input graphs are finite, simple, and undirected. We write $n\coloneqq|V(G)|$ for the order of the input graph $G$. For $X\subseteq V(G)$, the induced subgraph on $X$ is $G[X]$, and $G-X$ denotes $G[V(G)\setminus X]$.

A path is simple. Its \emph{order} is its number of vertices and its \emph{length} is its number of edges. A \emph{$k$-path} has order $k$. A \emph{linear forest} is a disjoint union of paths. When a forest is given by a set of edges, its \emph{used} vertices are the endpoints of those edges. We specify separately any isolated vertices that must be retained. All logarithms are binary unless written $\ln$.

The parts of a partition are its \defn{classes}. For partitions $\Pi,\Pi'$ of the same set, their \defn{join} $\Pi\vee\Pi'$ is the partition obtained by identifying vertices in each class of either partition and taking the transitive closure. We reserve the word \emph{block} for 2-connected blocks of a graph.

\begin{definition}
A \defn{tree decomposition} of $G$ is a pair $(\cT,\beta)$, where $\cT$ is a tree and $\beta\colon V(\cT)\to 2^{V(G)}$ assigns a \defn{bag} $\beta(u)$ to each node $u$. Every edge has both ends in a common bag. For every vertex $v\in V(G)$, the nodes $u$ with $v\in\beta(u)$ induce a nonempty connected subtree of $\cT$. The \defn{width} of $(\cT,\beta)$ is $\max_{u\in V(\cT)}|\beta(u)|-1$. The \defn{treewidth} of $G$, denoted by $\tw(G)$, is the minimum width of a tree decomposition of $G$. A \defn{path decomposition} is a tree decomposition in which $\cT$ is a path.
\end{definition}

\begin{definition}
Let $(\cT,\beta)$ be rooted at $r$. For a nonroot node $u$ with parent $u'$, its \defn{adhesion} is $\sigma(u)\coloneqq\beta(u)\cap\beta(u')$. We set $\sigma(r)\coloneqq\varnothing$. Let $\cT_u$ denote the subtree consisting of $u$ and its descendants, and let $\ch(u)$ be the set of children of $u$. We write $\gamma(u)\coloneqq\bigcup_{u''\in V(\cT_u)}\beta(u'')$ for the vertices in this subtree's bags and $\alpha(u)\coloneqq\gamma(u)\setminus\sigma(u)$ for its \defn{interior}. The \defn{torso} at $u$, denoted by $\torso(u)$, is obtained from $G[\beta(u)]$ by making $\sigma(u)$ and each child adhesion $\sigma(c)$, $c\in\ch(u)$, into cliques.
\end{definition}

Every edge leaving $\alpha(u)$ has its other end in $\sigma(u)$. Indeed, all bags containing a vertex of $\alpha(u)$ lie in $\cT_u$, by connectedness of its occurrences. A bag containing the edge lies there too, so both ends belong to $\gamma(u)$. Similarly, if $c$ is a child of $u$, every vertex of $\beta(u)\cap\gamma(c)$ belongs to $\sigma(c)$. In particular $\beta(u)\cap\alpha(c)=\varnothing$.

For a graph $H$ and a vertex set $W\subseteq V(H)$, a set $X\subseteq V(H)$ \defn{balances $W$} if every connected component of $H-X$ contains at most $|W|/2$ vertices of $W$.

An \defn{articulation vertex} is a vertex whose deletion increases the number of connected components. A \defn{block} is a maximal 2-connected subgraph, a bridge together with its ends, or an isolated vertex. For a connected graph, its \defn{block-cut tree} has one node for each block and one for each articulation vertex, with a block adjacent to the articulation vertices it contains.

\subsection{The edge order and the canonical path}\label{sec:order}

We fix once and for all an order $e_1,e_2,\ldots$ of the edges of $G$. Edge sets are ordered by their incidence vectors, with $0<1$ at the first differing coordinate. Thus $A$ is \defn{earlier} than $B$ if the first edge in which they differ belongs to $B$. Every subgraph uses the restriction of the order to its own edges. We use the following fact repeatedly.
\begin{equation}\label{eq:order-shift}
 \text{If $X$ is disjoint from $A\cup B$ and $A$ is earlier than $B$, then $A\cup X$ is earlier than $B\cup X$.}
\end{equation}
For distinct vertices $s,t$, if $G$ has an $s$-$t$ path on $k$ vertices, then $\Pst$ denotes the one whose edge set is earliest. We call it the \defn{canonical path} for $(s,t)$.

\subsection{Paths between two prescribed vertices}

\begin{lemma}\label{lem:two-gates}
Let $B$ be a 2-connected graph, let $x,x'$ be distinct vertices of $B$, and let $\lam\ge 2$ be an integer. In polynomial time we can find either a tree decomposition of $B$ of width at most $\lam-1$ or an $x$-$x'$ path of length at least $\lam/2$.
\end{lemma}

\begin{proof}
We run depth-first search in $B$. For each vertex $v$ of the search tree $T$, let $T_v$ be the subtree rooted at $v$. Its bag $\beta(v)$ contains $v$ and every strict ancestor of $v$ with a neighbor in $T_v$. These bags form a tree decomposition. Every edge joins an ancestor to a descendant and is covered at its deeper endpoint. If $z\in\beta(v)$ is a strict ancestor of $v$, then its neighbor in $T_v$ also lies in the subtree of every vertex on the tree path from $z$ to $v$. Hence $z$ occurs in every bag along that path. If every bag has at most $\lam$ vertices, we return $(T,\beta)$.

Otherwise some bag $\beta(v)$ contains at least $\lam$ strict ancestors of $v$. Let $z$ be the highest of them and let $z'$ be a neighbor of $z$ in $T_v$. The tree path from $z$ to $z'$ passes through all these ancestors and $v$, so it has at least $\lam$ edges. Since $\lam\ge 2$, the edge $zz'$ closes a cycle $C$ of length at least $\lam+1$.

Deleting any one vertex leaves $B$ connected, a vertex of $\{x,x'\}$ present, and a vertex of $C$ present. Thus Menger's theorem gives two vertex-disjoint paths from $\{x,x'\}$ to $C$. We take each path up to its first contact with $C$, allowing a path of length zero. Let $y,y'$ be the respective first contacts. Since the paths are disjoint, $y\ne y'$. The two $y$-$y'$ paths along $C$ have total length $|E(C)|$. We use the longer of the two to join the paths from $x$ and $x'$, obtaining a simple $x$-$x'$ path of length at least $|E(C)|/2\ge \lam/2$. We can find the disjoint paths to $C$ by a flow computation with unit vertex capacities.
\end{proof}

\subsection{Boolean tensor contraction}\label{sec:interface}

A \defn{Boolean tensor network} over $\FF_2$ is a finite bipartite multigraph $\mathcal B$ whose edges are called \emph{wires}, together with a table $T_v\colon\{0,1\}^{\delta(v)}\to\FF_2$ for every vertex $v$, where $\delta(v)$ is the set of wires at $v$. Each wire carries one bit, and parallel wires are allowed. The \defn{contraction} of $\mathcal B$ is
\[
 Z(\mathcal B)\coloneqq\sum_{x\in\{0,1\}^{E(\mathcal B)}}\ \prod_{v\in V(\mathcal B)}T_v\bigl(x|_{\delta(v)}\bigr)\ \in\FF_2 .
\]
Thus $Z(\mathcal B)$ is the parity of the number of assignments of bits to the wires for which every table has value one. The following is the only result about satisfiability or tensor networks that we use, and Lemma~\ref{lem:evaluate} is the only place where we use it. We write $N$ for the parameter that is called $s$ in~\cite{OpenAI2026ETH}, because $s$ is a terminal in this paper.

\begin{lemma}[Boolean tensor contraction~{\cite[Theorem~D.1]{OpenAI2026ETH}}]\label{lem:interface}
Fix a constant $C>0$. Let $N\ge2$ be an integer and let $\mathcal B$ be a Boolean tensor network over $\FF_2$ with at most $CN$ wires, at most $CN$ vertices, and maximum degree at most $\lceil N^{9/10}\rceil$, whose tables are given explicitly. Let $L$ be the total length of the description of the graph and the tables. Then $Z(\mathcal B)$ can be computed deterministically in time
\[
 (N+L)^{O(1)}\cdot 2^{O(N/\sqrt{\log N})},
\]
where the constants depend only on $C$.
\end{lemma}

\begin{proof}
Theorem~D.1 of~\cite{OpenAI2026ETH} is stated for a bipartite tensor network with at most $CN$ edges, maximum degree at most $\lceil N^{9/10}\rceil$, and a number of vertices bounded by a fixed polynomial in $N$. Its entries lie in the ring $(\mathbb Z/2^{P_0}\mathbb Z)[V]/(V^{\ell})$ with $1\le P_0,\ell\le CN$, and each entry must be computable from the description in time $(N+L)^{b}2^{AN^{9/10}}$ and space $(N+L)^{b}$ for fixed constants $A,b$. The conclusion is a deterministic algorithm using $(N+L)^{O(1)}2^{O(N/\sqrt{\log N})}$ bit operations. We take $P_0=\ell=1$, for which the ring is $\FF_2$; the theorem explicitly permits $\ell=1$. An entry of an explicitly given table is found by a lookup, in time and space polynomial in $L$.
\end{proof}

\subsection{Notation}

Table~\ref{tab:notation} lists the symbols and terms that are used across sections. Symbols that live inside one proof are not listed.

\begin{table}[htbp]
\centering
\small
\renewcommand{\arraystretch}{1.12}
\begin{tabular}{@{}l>{\raggedright\arraybackslash}p{0.56\linewidth}l@{}}
\toprule
Symbol or term & Meaning & Defined in\\
\midrule
$k$, $n$, $s$, $t$ & target order of the path, $|V(G)|$, the two terminals & \S\ref{sec:intro}\\
$N$ & size parameter of the contraction theorem & Lemma~\ref{lem:interface}\\
$\Pst$, \emph{earlier} & canonical path for $(s,t)$; the order on edge sets & \S\ref{sec:order}\\
$(\cT,\beta)$, $\sigma(u)$, $\gamma(u)$, $\alpha(u)$ & decomposition, adhesion, subtree vertices, interior & \S\ref{sec:prelim}\\
$\lam=\lceil k^{2/3}\rceil$ & thickness threshold of the decomposition & \S\ref{sec:decomposition}\\
$H_u$, $\Eloc u$, $P_u$ & host, local edges and spine of node $u$ & Lemma~\ref{lem:decomposition}\\
$W$, $D$; \emph{gate}, \emph{cover}, \emph{piece} & inherited and retired vertex sets of a recursive call; attachment structure & \S\ref{sec:decomposition}\\
$H$, $S$, $b$, $r$ & host, core, excursion threshold, collection size & \S\ref{sec:excursions}\\
\emph{excursion}, \emph{completion} & path between core vertices; excursions completing a fixed part & \S\ref{sec:excursions}\\
$\mathcal A$, $\mathcal M$, $J_\Lambda$, $d$ & retained excursions, retained collections, output subgraphs, frequency threshold & \S\ref{sec:excursions}\\
$\bdry u$, $S_u$ & boundary $\sigma(u)\cup(\{s,t\}\cap V(H_u))$; spine core $V(P_u)\setminus\bdry u$ & \S\ref{sec:algorithm}\\
\emph{ordinary} vertex & vertex of $\beta(u)\cup\bdry u$ outside $S_u$ & \S\ref{sec:warmup}\\
$\idx(L)=(\delta_L,\pi_L,|L|)$ & index of a boundary forest $L$ & Def.~\ref{def:boundary-forest}\\
$\Lst u$, $\Wit_u$, $\Opt_c$ & $E(\Pst)\cap E(H_u)$; witness table; forests stored by child $c$ & \S\ref{sec:algorithm}\\
$\Gamma$, $\vG$; \emph{connector} & outside matching and an orientation of it; a pair of $\Gamma$ & \S\ref{sec:exchange}, \S\ref{sec:warmup}\\
$\eta$, $\zeta$; \emph{slot} & guessed set of (spine vertex, direction) pairs; sieve subset & \S\ref{sec:warmup}\\
$J$, $\Delta$, $\off_J(L)$, $q(\delta,\ell)$ & sparsifier, its degree bound, spine incidences of $L$ outside $J$, their budget & \S\ref{sec:fast-leaf}\\
$w$ & bound $O(k^{2/3})$ on boundary sizes and auxiliary bag sizes & \S\ref{sec:warmup}\\
\emph{item}, \emph{owner}, \emph{cluster}, \emph{check} & local edge or child; its bag; group of bags; node of the network at a vertex & \S\ref{sec:fast-leaf}\\
\emph{wire}, \emph{report}, \emph{mark} & shared variable; its value; unit charged to a bag for a wire & \S\ref{sec:fast-leaf}\\
$\cl=\lceil k^{7/8}\rceil$, $\mu$, $m$, $g$ & cluster capacity, number of marks, wires, bins per side & \S\ref{sec:normal-bits}\\
\bottomrule
\end{tabular}
\caption{Notation and terminology.}
\label{tab:notation}
\end{table}

\section{A tree decomposition with a path in each bag}\label{sec:decomposition}
In the balanced-separator recursion of Flum and Grohe~\cite[Chapter~11]{fg}, each call constructs a bag containing the vertices it shares with its parent. Here a bag may also contain a long path, its spine. We bound the adhesion to each child and the treewidth of the torso after deleting the spine.

\begin{lemma}\label{lem:decomposition-plain}
Let $G$ be a connected undirected graph, let $k\ge 64$ be an integer, and let $L\coloneqq\lceil k^{2/3}\rceil$. A polynomial-time algorithm returns one of the following.
\begin{enumerate}
\item A path on $k$ vertices in $G$.
\item A rooted tree decomposition $(T,\beta)$ of $G$ with $|\sigma(t)|\le 12L+2$ for every node $t$. For each $t$, the algorithm also returns a connected subgraph $H_t\subseteq G$ with $V(H_t)=\gamma(t)$, a path $P_t$ in $H_t[\beta(t)]$ on fewer than $k$ vertices, and a tree decomposition of $\operatorname{torso}(t)-V(P_t)$ of width $O(L)$. The root host is $G$. The edges of $H_t$ partition into the edges kept at $t$, with both ends in $\beta(t)$, and the sets $E(H_c)$ for the children $c$ of $t$. Any vertex of $H_t$ incident with an edge of $G$ outside $H_t$ belongs to $\sigma(t)$.
\end{enumerate}
\end{lemma}

In this section we prove Lemma~\ref{lem:decomposition-plain}. For our purposes, however, the following version is more useful, and hence it is the one we state and prove. It makes the same statement with its parts named, so that later sections can refer to them, and Lemma~\ref{lem:decomposition-plain} follows from it at once. From here on we write $\lam$ for $L$ and $u$ for a node of the decomposition, because $L$ and $t$ denote a forest and a terminal in later sections. Thus $\lam=\lceil k^{2/3}\rceil$, and since $k\ge64$,
\begin{equation}\label{eq:lam}
 \lam^2\ge 4k\qquad\text{and}\qquad \lam^3\ge k^2 .
\end{equation}

\begin{lemma}[Decomposition]\label{lem:decomposition}
Let $G$ be a connected undirected graph and let $k\ge 64$. A polynomial-time algorithm returns either a path on $k$ vertices in $G$, or a rooted tree decomposition $(\cT,\beta)$ of $G$ together with the following objects for every node $u$.
\begin{enumerate}[label=\textup{(D\arabic*)},leftmargin=3.2em]
\item\label{D:adhesion} \emph{Adhesion.} $|\sigma(u)|\le 12\lam+2$.
\item\label{D:host} \emph{Host.} A connected subgraph $H_u\subseteq G$ with $V(H_u)=\gamma(u)$. The root host is $G$. Any vertex of $H_u$ incident with an edge of $E(G)\setminus E(H_u)$ belongs to $\sigma(u)$.
\item\label{D:edges} \emph{Edge partition.} The edges of $H_u$ partition into a set $\Eloc u$ of \defn{local} edges, with both ends in $\beta(u)$, and the sets $E(H_c)$ for the children $c\in\ch(u)$.
\item\label{D:spine} \emph{Spine.} A path $P_u$ in $H_u[\beta(u)]$ on fewer than $k$ vertices, with $E(P_u)\subseteq\Eloc u$.
\item\label{D:thin} \emph{Thin remainder.} A tree decomposition of $\torso(u)-V(P_u)$ of width $O(\lam)$.
\end{enumerate}
\end{lemma}

We use three consequences later. By \ref{D:edges}, every edge of $G$ is local at exactly one node, which is where the dynamic program processes it. Although $V(H_u)=\gamma(u)$, an edge of $G[\gamma(u)]$ with both ends in $\sigma(u)$ may be local at an ancestor of $u$. Finally, each child adhesion $\sigma(c)$ is a clique of $\torso(u)$, so the decomposition in \ref{D:thin} has a bag containing $\sigma(c)\setminus V(P_u)$.

The proof is a recursion. Sections~\ref{sec:dec-frame}--\ref{sec:dec-pieces} isolate its three steps, and Section~\ref{sec:dec-proof} assembles them. The steps are stated for a spine that is a path or a cycle, because Section~\ref{sec:long-cycles} reuses them with a cycle.

\subsection{Calls, frames, gates and covers}\label{sec:dec-frame}

The input to a recursive call is a pair $(H,W)$, where $H$ is a connected subgraph of $G$ and $W\subseteq V(H)$, satisfying
\begin{enumerate}[label=\textup{(I\arabic*)},leftmargin=3.2em]
\item\label{I:size} $|W|\le 12\lam+2$, and
\item\label{I:contact} every vertex of $H$ incident with an edge of $E(G)\setminus E(H)$ is in $W$.
\end{enumerate}
The call at the root has $H=G$ and $W=\varnothing$.

A \defn{spine} is a path or a cycle $P$ in $H$. A \defn{frame} is a pair $(P,D)$ of a spine $P$ and a set $D\subseteq V(H)\setminus V(P)$ of \defn{retired} vertices. The frame \defn{balances $W$} if $V(P)\cup D$ balances $W$ in $H$.

Fix a frame $(P,D)$, a component $C$ of $H-(V(P)\cup D)$, and a block $B$ of $C$. For each edge $au$ with $a\in V(P)$ and $u\in V(C)$, its \defn{gate} in $B$ is $u$ if $u\in V(B)$. Otherwise the component of $C-V(B)$ containing $u$ attaches to $B$ at a unique articulation vertex, which is the gate. This follows from the block-cut tree of $C$. The \defn{attachment relation} of $B$ consists of the pairs $(a,x)$ in which $x$ is the gate of an edge from $a$. A \defn{cover} of $B$ is a pair of sets $A_B\subseteq V(P)$ and $X_B\subseteq V(B)$ with $|A_B|,|X_B|\le\lam$ such that every pair $(a,x)$ of the attachment relation has $a\in A_B$ or $x\in X_B$. The frame is \defn{settled} if every block of every component of $H-(V(P)\cup D)$ has a cover or a tree decomposition of width at most $\lam-1$. Whether a frame is settled depends only on the vertex sets $V(P)$ and $D$.

\subsection{A spine that balances the inherited set}\label{sec:dec-balance}

\begin{lemma}\label{lem:balanced-spine}
Let $H$ be a connected graph with at least one edge and let $W\subseteq V(H)$. In polynomial time we can find a path $P$ in $H$ with at least two vertices such that $V(P)$ balances $W$.
\end{lemma}

\begin{proof}
We run depth-first search in $H$. If $W$ is nonempty, let $P$ be the search stack at the first discovery for which at least half of $W$ has been discovered. The stack is a path. Fewer than half of $W$ have finished at this point, and at most half of $W$ are undiscovered. No finished vertex has an undiscovered neighbor. Hence every component of $H-V(P)$ contains at most $|W|/2$ vertices of $W$. If $W$ is empty, we start with the root of the search as $P$. If $P$ consists of a single vertex, we extend it by one tree edge. This preserves the balance.
\end{proof}

\subsection{Lengthening the spine}\label{sec:dec-improve}

\begin{lemma}[Improvement step]\label{lem:improve}
Let $(P,D)$ be a frame in a connected graph $H$ with $|E(P)|<k$. In polynomial time we can either find covers and tree decompositions showing that $(P,D)$ is settled, or find a frame $(P',D')$ such that $P'$ is a cycle if $P$ is a cycle and a path with the same ends as $P$ otherwise, and
\begin{enumerate}[label=\textup{(\roman*)}]
\item every component of $H-(V(P')\cup D')$ is contained in a component of $H-(V(P)\cup D)$,
\item $|E(P')|\ge|E(P)|+\lam/4$, and
\item $|D'|\le|D|+k/\lam$.
\end{enumerate}
\end{lemma}

\begin{figure}[htbp]
\centering
\includegraphics[width=\linewidth]{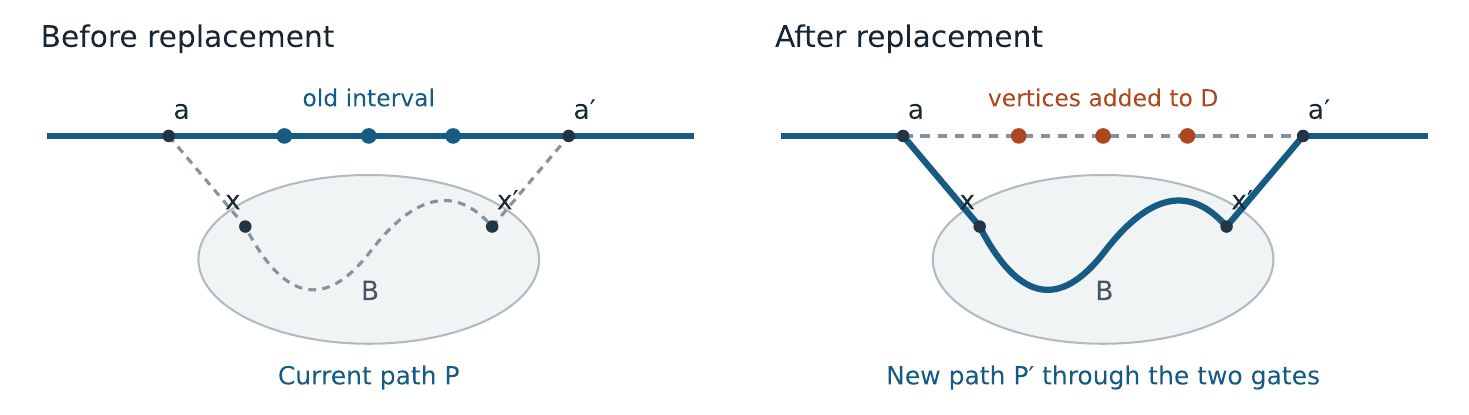}
\caption{The detour through the gates $x,x'$ replaces the interval $P[a,a']$. Its endpoints $a,a'$ stay on the spine. The internal vertices of the old interval enter $D'$, so the separator still contains every vertex of $V(P)\cup D$.}
\label{fig:detour}
\end{figure}

\begin{proof}
Consider a component $C$ of $H-(V(P)\cup D)$ and a block $B$ of $C$. We regard the attachment relation of $B$ as a bipartite graph between $V(P)$ and the gates in $V(B)$, and extend a matching in it greedily until it is maximal or has $\lam+1$ pairs. In the first case, if its size is at most $\lam$, the two sets of matched vertices form a cover of $B$. If every block has a cover we are done.

In the remaining case $\lam+1$ distinct vertices of $P$ are matched to distinct gates of some block $B$. These vertices cut $P$ into subpaths, at least $\lam$ of which join two of them, and the total length of these is at most $|E(P)|$. Hence two matched vertices, say $a,a'$, are the ends of a subpath $P[a,a']$ of $P$ of length at most $|E(P)|/\lam<k/\lam$.

Let $x,x'$ be the distinct gates matched to $a,a'$. Since $B$ contains at least $\lam+1$ gates and $\lam\ge 2$, it is a 2-connected block. We apply Lemma~\ref{lem:two-gates} to $B,x,x'$ and $\lam$. If it returns a tree decomposition, we keep it for $B$ and continue with the next block. Otherwise it returns an $x$-$x'$ path in $B$ of length at least $\lam/2$. The attachment from $a$ reaches $x$ either directly or through a component of $C-V(B)$ whose only neighbor in $B$ is $x$. The same holds for $a'$ and $x'$. Since the gates are distinct, the two approaches are disjoint. Together with the path in $B$ they give an $a$-$a'$ \defn{detour} $Q$ of length at least $\lam/2$ whose internal vertices lie in $C$.

Let $P'$ be obtained from $P$ by replacing $P[a,a']$ by $Q$. The interior of $Q$ avoids $V(P)\cup D$, so $P'$ is a path with the ends of $P$, or a cycle if $P$ is one. We retain the discarded internal vertices in $D'\coloneqq D\cup(V(P[a,a'])\setminus\{a,a'\})$, which is disjoint from $V(P')$. Figure~\ref{fig:detour} shows the replacement. Every vertex of the old interval either stays on $P'$ or enters $D'$, so
\[
 V(P')\cup D'=V(P)\cup D\cup V(Q).
\]
This gives (i). By~\eqref{eq:lam} we have $k/\lam\le\lam/4$, so the spine gains at least $\lam/2-k/\lam\ge \lam/4$ edges, which is (ii). At most $k/\lam$ vertices enter $D$, which is (iii).

If no block yields a detour, every block has a cover or a kept decomposition, and the frame is settled.
\end{proof}

\begin{corollary}[Settling a frame]\label{cor:settle}
Let $(P_0,\varnothing)$ be a frame that balances $W$ in a connected graph $H$. In polynomial time we can find either a spine on at least $k$ vertices, or a settled frame $(P,D)$ that balances $W$ with $|V(P)|<k$ and $|D|\le4\lam$. In both outcomes the spine is a cycle if $P_0$ is a cycle, and a path with the ends of $P_0$ otherwise.
\end{corollary}

\begin{proof}
We apply Lemma~\ref{lem:improve} repeatedly, recomputing the components and their blocks after each replacement, until the spine has at least $k$ vertices or the frame is settled. A spine on fewer than $k$ vertices has fewer than $k$ edges, so the lemma applies at every step. By (i) every frame balances $W$. By (ii) the spine gains at least $\lam/4$ edges at each replacement, so unless a spine on $k$ vertices appears there are fewer than $4k/\lam$ replacements. By (iii) and~\eqref{eq:lam}, $|D|\le 4k^2/\lam^2\le 4\lam$.
\end{proof}

\subsection{Pieces and their adhesions}\label{sec:dec-pieces}

\begin{lemma}[Pieces]\label{lem:pieces}
Let $(H,W)$ satisfy \ref{I:size} and \ref{I:contact}, and let $(P,D)$ be a settled frame that balances $W$, in which $P$ is a path and $|D|\le4\lam$. In polynomial time we can compute subgraphs $H_1,\ldots,H_p$ of $H$, each with at least one edge, sets $W_i\subseteq V(H_i)$, and a set $\beta\subseteq V(H)$ with the following properties. Let $E^{\rm loc}\coloneqq E(H)\setminus\bigcup_iE(H_i)$.
\begin{enumerate}[label=\textup{(P\arabic*)},leftmargin=3.2em]
\item\label{P:hosts} The graphs $H_i$ are connected and have pairwise disjoint edge sets, and $E(P)\subseteq E^{\rm loc}$.
\item\label{P:calls} Each pair $(H_i,W_i)$ satisfies \ref{I:size} and \ref{I:contact}.
\item\label{P:bag} $W\cup V(P)\cup D\subseteq\beta$, both ends of every edge of $E^{\rm loc}$ lie in $\beta$, and $V(H_i)\cap\beta=W_i$ for every $i$. Every vertex of $H$ lies in $\beta$ or in some $H_i$, and $V(H_i)\cap V(H_j)\subseteq\beta$ for $i\ne j$.
\item\label{P:thin} Let $H^{\circ}$ be the graph on $\beta\setminus V(P)$ in which two vertices are adjacent if they are joined by an edge of $E^{\rm loc}$, or both lie in $W$, or both lie in the same $W_i$. We obtain a tree decomposition of $H^{\circ}$ of width $O(\lam)$.
\end{enumerate}
\end{lemma}

\begin{proof}
\emph{The pieces.} We root the block-cut tree of each component of $H-(V(P)\cup D)$ at a block. At a block $B$ with a cover, we form a \defn{piece} $\Omega$ from that block and all descendant branches attached through child articulations outside $X_B$. We continue the partition down the remaining branches. At a block for which we kept a decomposition, we keep the block in the present bag and continue down every child branch. Distinct pieces meet only at articulation vertices.

A piece $\Omega$ formed from a covered block $B$ meets the other pieces at vertices in $X_B$ and possibly at the parent articulation of $B$. Let $X_\Omega$ consist of $X_B$ and that parent articulation when it exists, so $|X_\Omega|\le \lam+1$. Edges from $P$ to $X_\Omega$ stay in the present call. For an edge from $P$ to $\Omega-X_\Omega$, its gate lies in $B-X_B$, even when the edge enters a branch absorbed into $\Omega$. The cover therefore places its endpoint on $P$ in $A_B$.

\emph{The child hosts.} For this piece the child host $H_\Omega$ contains the edges of its blocks, the edges from $P$ to $\Omega-X_\Omega$, and the edges from $D$ to $\Omega-X_\Omega$. We include the vertices of $\Omega$ and the ends of these edges. All other edges stay in the present call, including the edges of $P$ and all edges from $V(P)\cup D$ to an articulation shared by pieces. The child hosts are connected and their edge sets are disjoint. We keep an edgeless piece locally as a singleton. This gives \ref{P:hosts}.

Let $A_\Omega\subseteq A_B\cup D$ consist of the vertices attached to $\Omega$ by edges of $H_\Omega$, and let
\[
 W_\Omega\coloneqq (W\cap V(\Omega))\cup X_\Omega\cup A_\Omega .
\]
Every vertex of $H_\Omega$ incident to an edge of $E(H)\setminus E(H_\Omega)$ belongs to $W_\Omega$, as does each vertex shared with another child host. Moreover, $W\cap V(H_\Omega)\subseteq W_\Omega$, since every vertex of $H_\Omega$ outside $\Omega$ lies in $A_\Omega$. With \ref{I:contact} for $(H,W)$ this shows that every vertex of $H_\Omega$ incident to an edge of $E(G)\setminus E(H_\Omega)$ belongs to $W_\Omega$. Since $\Omega$ lies in one component of $H-(V(P)\cup D)$ and the frame balances $W$,
\[
 |W_\Omega|\le |W|/2+(\lam+1)+(\lam+|D|)\le |W|/2+6\lam+1\le 12\lam+2 .
\]
This gives \ref{P:calls}.

\emph{The bag.} We take $\beta$ to be the union of $W\cup V(P)\cup D$, the vertex sets of the blocks and singletons kept locally, and all sets $W_\Omega$. Both ends of every local edge belong to $\beta$. The construction places every vertex of $W_\Omega$ in $\beta$, and each vertex of $V(H_\Omega)\setminus W_\Omega$ belongs only to this child host and is absent from $\beta$. Every vertex of a component of $H-(V(P)\cup D)$ lies in a block, which is kept locally or belongs to a piece. This gives \ref{P:bag}.

\emph{The thin remainder.} Each locally kept block has its supplied decomposition, and each piece contributes one bag $W_\Omega\setminus V(P)$. We use a singleton bag for a locally kept singleton. Within each component, we join these decompositions along the tree of pieces and articulation vertices. At a shared articulation $x$, a bag $\{x\}$ joins one bag containing $x$ in each incident piece or kept block. The required bag exists for a piece because $x\in X_\Omega$. A central bag joins the different components. We put $D$ and $W\setminus V(P)$ in every bag, including the central one. This covers all local edges with a remaining endpoint in $D$ and the clique on $W\setminus V(P)$. Each clique $W_\Omega\setminus V(P)$ already lies in the bag of its piece. A local edge with no end in $V(P)\cup D$ is an edge of a locally kept block. Thus the bags cover all edges of $H^{\circ}$. Each bag has $O(\lam)$ vertices, which is \ref{P:thin}.
\end{proof}

\subsection{Proof of Lemma~\ref{lem:decomposition}}\label{sec:dec-proof}

\begin{proof}
We describe a call on $(H,W)$ satisfying \ref{I:size} and \ref{I:contact}. A call on a single vertex returns a single bag and takes that vertex as its spine. In the remaining cases $H$ contains an edge.

\emph{The call.} Lemma~\ref{lem:balanced-spine} gives a path $P_0$ on at least two vertices that balances $W$. We apply Corollary~\ref{cor:settle} to the frame $(P_0,\varnothing)$. If it returns a path on at least $k$ vertices, we return $k$ consecutive vertices of it. Otherwise we obtain a settled frame $(P,D)$ that balances $W$, where $P$ is a path with at least one edge and fewer than $k$ vertices, and $|D|\le4\lam$. Lemma~\ref{lem:pieces} gives child hosts $H_i$ with sets $W_i$, and we apply the recursion to each $(H_i,W_i)$. If a child returns a path on $k$ vertices, we return that path in $G$. If all children return decompositions, we join them as follows.

\emph{The node.} Let $u$ be the node created by the present call. We set $H_u\coloneqq H$, $P_u\coloneqq P$, $\Eloc u\coloneqq E^{\rm loc}$, and $\beta(u)\coloneqq\beta$. For each child host $H_i$, let $c$ be the root of the decomposition returned on $(H_i,W_i)$. We make $c$ a child of $u$. By \ref{P:bag}, every vertex of $W_i$ lies in $\beta(u)$, and inductively $W_i\subseteq\beta(c)$, since the bag of a call contains its inherited set. Each vertex of $V(H_i)\setminus W_i$ is absent from $\beta(u)$. Hence $\sigma(c)=W_i$, which with \ref{P:calls} gives \ref{D:adhesion} and the last part of \ref{D:host} for $c$. Inductively the bags below $c$, including $\beta(c)$, cover $V(H_i)$, so $\gamma(c)=V(H_i)$ and $\alpha(c)=V(H_i)\setminus W_i$. With \ref{P:bag} this gives $\gamma(u)=V(H)$. Every vertex shared by child subtrees occurs in $\beta(u)$ and in the root bag of each such child. The bags containing it therefore form a connected subtree. The child decompositions cover the child edges, and $\beta(u)$ covers the local edges. At the root the inherited set is $\sigma(r)=\varnothing$. Properties \ref{D:edges} and \ref{D:spine} are \ref{P:hosts} and \ref{P:bag}.

\emph{The torso.} We claim that $\torso(u)-V(P_u)$ is a subgraph of the graph $H^{\circ}$ of \ref{P:thin}, which gives \ref{D:thin}. The adhesions $\sigma(u)=W$ and $\sigma(c)=W_i$ are cliques of $H^{\circ}$ after deleting $V(P)$. Consider an edge of $G$ with both ends in $\beta(u)$. If it is not local, it either belongs to a child host $H_i$, and then both its ends lie in $V(H_i)\cap\beta(u)=W_i$, or it lies outside $E(H)$, and then both its ends lie in $W$ by \ref{I:contact}.

\emph{Running time.} Every call on a graph with an edge keeps at least one edge of its spine as a local edge. These edges are distinct over the recursion, so there are at most $|E(G)|$ such calls. The searches, flows, and operations on block-cut trees in each call take polynomial time.
\end{proof}

Section~\ref{sec:excursions} allows any core in a given host. At node $u$, the algorithm of Section~\ref{sec:algorithm} takes as its core the vertices of $P_u$ outside its boundary. This core has fewer than $k$ vertices.

\section{Sparsifying short excursions}\label{sec:excursions}
Fix an undirected graph $G$ with the edge order of Section~\ref{sec:order}, two distinct vertices $s,t\in V(G)$, and a target $k$. The input to the sparsification algorithm is a connected subgraph $H\subseteq G$, a set $S\subseteq V(H)$ with $|S|<k$, and a nonnegative integer $b$. We call $H$ the \defn{host}, $S$ the \defn{core}, and $b$ the \defn{excursion threshold}. The path we seek runs from $s$ to $t$ in $G$ and may leave $H$ and return. In the application $H$ is the host of a node of the decomposition and $S$ consists of spine vertices, but this section uses nothing about them.

\begin{definition}
A \defn{short excursion} is a path in $H$ with distinct endpoints in $S$ and at most $b$ internal vertices, all outside $S$. An edge of $H$ with both endpoints in $S$ is a short excursion with no internal vertices.
\end{definition}

The statement used in Section~\ref{sec:algorithm} is the following. Recall that $\Pst$ is the canonical $s$-$t$ path on $k$ vertices.

\begin{theorem}[Short-excursion sparsifier]\label{thm:sparsifier}
Let $k\ge 2$, $b\coloneqq\lceil(\log_2 k)^{1/4}\rceil$, and $r\coloneqq\lceil k/b^6\rceil$. Given a host $H$ and a core $S$, a randomized algorithm running in time $2^{O(k/b+b\log k)}|V(G)|^{O(1)}$ outputs a list $\mathcal J$ of at most $2^{O(br\log(b+2))}$ subgraphs of $H$, each of maximum degree at most $2^{O(b\log(b+2))}$. With probability at least $1-2^{-k}$ the list has the following property. If $\Pst$ exists, then a single $J\in\mathcal J$ contains every edge of every short excursion that is a subpath of $\Pst$.
\end{theorem}

In particular the list has $2^{o(k)}$ members of maximum degree $k^{o(1)}$ and is computed in $2^{o(k)}|V(G)|^{O(1)}$ time.

\paragraph{Plan of the proof.}
The list is built before anything about the solution is known, in three steps.
\begin{enumerate}
\item \emph{Single excursions} (Section~\ref{subsec:individual-excursions}). For each pair of core vertices and each number of internal vertices we keep a representative family $\mathcal A$ of excursions. Any excursion of a solution can be replaced by a member of $\mathcal A$.
\item \emph{Small collections} (Section~\ref{subsec:collection-replacement}). A solution has too many excursions to enumerate, so we look at collections of at most $r$ of them. A colouring of the non-core vertices separates the interiors of such a collection from the rest of the solution, and a representative family in a graphic matroid keeps, for each way the rest of the solution can connect the exposed core vertices, the first collection that reconnects it. This gives a family $\mathcal M$.
\item \emph{Frequent edges} (Section~\ref{subsec:canonical-subcollections}). Every collection of at most $r$ excursions of the canonical solution belongs to $\mathcal M$. The frequency argument of the Hamiltonian sparsification~\cite{ham-working} then gives subgraphs of bounded degree, one of which contains all excursions of the canonical solution.
\end{enumerate}
To make ``the canonical solution'' meaningful when part of the path is fixed in advance, we work with the following more general objects. Theorem~\ref{thm:exc-sparsifiers} is the general statement, and Theorem~\ref{thm:sparsifier} is derived from it at the end of the section.

\begin{definition}
Let $F\subseteq G$ be a subgraph, let $Z\subseteq V(H)\setminus S$ be a set of at most $k$ forbidden vertices, and let $\delta\colon S\to\{0,1,2\}$. A \defn{completion} of $(F,Z,\delta)$ is a collection $\mathcal Q$ of short excursions satisfying the following conditions.
\begin{enumerate}
\item The excursions have pairwise disjoint interiors and pairwise disjoint edge sets. Their internal vertices avoid $V(F)\cup Z$, and their edges avoid $E(F)$. Two excursions may share a core endpoint.
\item For every $v\in S$, the excursions together contribute exactly $\delta(v)$ edges incident to $v$.
\item The union of $F$ and the excursions in $\mathcal Q$ is a simple $s$-$t$ path on exactly $k$ vertices that avoids $Z$.
\end{enumerate}
A triple $(F,Z,\delta)$ is \defn{feasible} if it has a completion.
\end{definition}

\begin{center}
\begin{minipage}{0.94\linewidth}
\centering
\includegraphics[width=\linewidth]{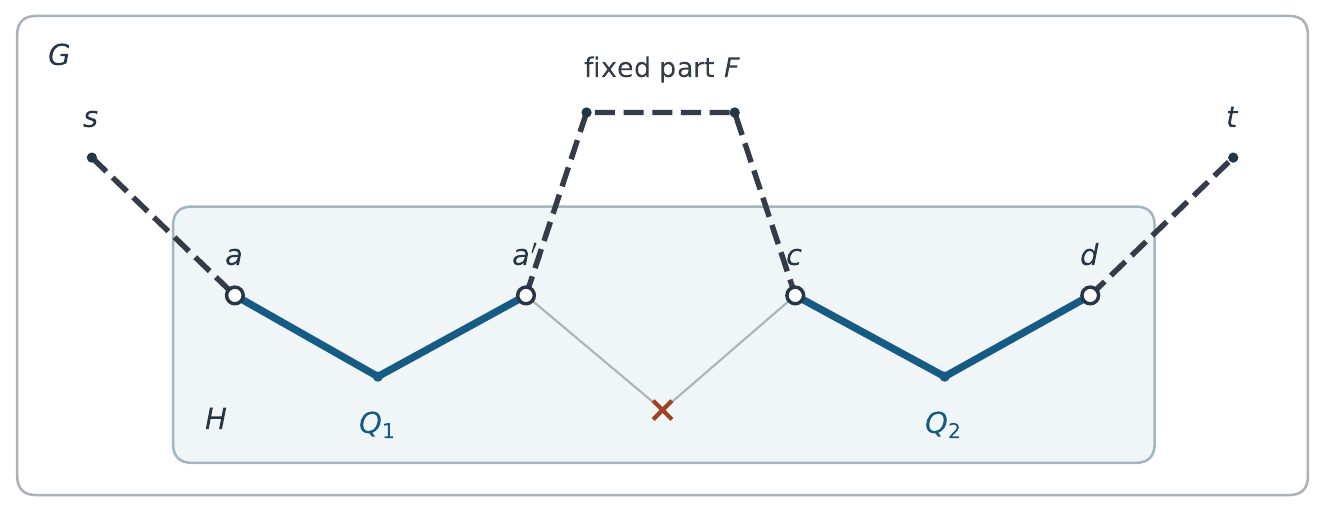}
\captionof{figure}{A completion inside the shaded host $H$. Open circles are core vertices. Dashed edges belong to $F$, solid blue edges form the two excursions, and the cross marks a forbidden vertex.}\label{fig:completion}
\end{minipage}
\end{center}

In Figure~\ref{fig:completion}, we follow $F$ from $s$ to $a$, take $Q_1$ to $a'$, and follow $F$ outside $H$ and back to $c$. We then take $Q_2$ to $d$ and finish along $F$ at $t$. Thus $\delta$ is one at $a,a',c,d$ and zero at every other core vertex. The crossed vertex belongs to $Z$ and is avoided by both excursions.

\subsection{Representative families for individual excursions}\label{subsec:individual-excursions}

Let $U\coloneqq V(H)\setminus S$. For an excursion $Q$, let $I(Q)$ denote its set of internal vertices. We first fix the two endpoints of $Q$ and the number of vertices in $I(Q)$. A subfamily of a family of $p$-element subsets of $U$ is \defn{$q$-representative} if, for every $X\subseteq U$ of size at most $q$, whenever a member of the family is disjoint from $X$, a member of the subfamily is also disjoint from $X$.

\begin{lemma}\label{lem:individual-excursions}
Let $u,v\in S$ be distinct, and let $0\le p\le\min\{b,k-2\}$. In deterministic time $\binom{2k}{p}^{O(1)}|V(H)|^{O(1)}$, we can compute a family $\mathcal A_{u,v}^{p}$ of at most $\binom{2k}{p}$ short $u$-$v$ excursions, each with exactly $p$ internal vertices. Their internal-vertex sets are $(2k-p)$-representative for the internal-vertex sets of all such excursions. Moreover, for every forbidden set of the stated size, the family contains the first feasible excursion in the edge order, whenever one exists.
\end{lemma}

\begin{proof}
For $p=0$ we keep the edge $uv$ if it belongs to $H$. Suppose $p\ge 1$. We use the representative-family construction for paths of Fomin, Lokshtanov, Panolan, and Saurabh~\cite{flps}. Their linear-matroid algorithm, applied to a uniform matroid, compresses an explicit family of $i$-element sets to a $(2k-i)$-representative family of size at most $\binom{2k}{i}$. We use a Vandermonde representation of rank $\min\{2k,|U|\}$ on $U$, over a prime field of order greater than $|U|$. A prime of polynomial size can be found deterministically by testing successive integers between $\max(2,|U|)$ and $2\max(2,|U|)$, including the upper endpoint and requiring the prime to exceed $|U|$. If $|U|<2k$, a set of more than $|U|-i$ vertices cannot be disjoint from any $i$-element set, so this rank suffices. Let $f_1,\ldots,f_{m_H}$ be the edges of the host in order. We give $f_j$ weight $2^{m_H-j}$. A path's weight is the sum of its edge weights, so distinct edge sets are ordered by their weights, and an earlier set has smaller weight. These integers have $O(m_H+1)$ bits. At each compression we use the minimum-weight representative-family algorithm of~\cite{flps}, including when several paths have the same internal-vertex set. Thus an avoidance test answered by a candidate is answered by a retained path of no greater weight.

We start with the path $(u)$ and the empty set. At step $i$, we extend each retained path by one edge to a vertex $x\in U$ that it has not visited. For each last vertex $x$ separately, we compress the sets of $i$ vertices visited in $U$ by the resulting paths ending at $x$.

To see why the extension preserves representativity, fix $X\subseteq U$ of size at most $2k-i$ and a path from $u$ ending at $x$ that visits exactly $i$ vertices of $U$ in succession and avoids $X$. Its prefix ending at the predecessor of $x$ avoids $X\cup\{x\}$. Since $|X\cup\{x\}|\le 2k-(i-1)$, induction gives a retained prefix of no greater weight with the same last vertex avoiding $X\cup\{x\}$. Appending the same edge preserves the weight comparison. Compression retains a candidate avoiding $X$ of no greater weight.

At step $p$ we append $v$ to the retained paths whose last vertex is adjacent to $v$ in $H$. We pool these excursions and compress their internal-vertex sets once more. Every $u$-$v$ excursion avoiding a prescribed $X$ has a prefix ending at a neighbor of $v$, so the final compression preserves the minimum feasible weight as well. Distinct edge sets have distinct weights, so a minimum identifies the first excursion. At every step we extend at most $\binom{2k}{i-1}$ paths per last vertex. Since $i\le p\le k-2$, all the binomial coefficients involved are at most $\binom{2k}{p}$. The linear-matroid algorithm thus gives the stated running time.
\end{proof}

Let $\mathcal A$ be the union of these families over all unordered pairs $\{u,v\}\subseteq S$ and all admissible $p$.

\begin{corollary}\label{cor:excursion-replacement}
Let $\mathcal Q$ be a completion of $(F,Z,\delta)$. We can replace its excursions one at a time by members of $\mathcal A$, preserving the endpoints and the number of internal vertices of each excursion. After every replacement the collection is a completion of the same $(F,Z,\delta)$.
\end{corollary}

\begin{proof}
Let $Y$ be the current completed path, including all replacements made so far. Consider an excursion $Q$ of the current collection with endpoints $u,v$, and let $I\coloneqq I(Q)$ and $p\coloneqq |I|$. If $p=0$, the edge $uv$ already belongs to $\mathcal A_{u,v}^{0}$. Otherwise let
\[
  X\coloneqq Z\cup\bigl((V(Y)\setminus I)\cap U\bigr).
\]
Since $|V(Y)|=k$ and $|Z|\le k$, we have $|X|\le 2k-p$. The set $I$ is disjoint from $X$. Lemma~\ref{lem:individual-excursions} therefore gives an excursion $Q'\in\mathcal A_{u,v}^{p}$ whose internal vertices avoid $X$.

Replacing $Q$ by $Q'$ preserves simplicity, since its new interior lies in $U$ and avoids every vertex of the remaining path. Each edge of $Q'$ has an internal endpoint because $p\ge1$, so it shares no edge with $F$ or the other excursions. The path still avoids $Z$ and has exactly $k$ vertices. The new excursion contributes one edge at each of $u,v$ and none at any other core vertex, so $\delta$ is preserved. This argument applies at every replacement.
\end{proof}

\subsection{Replacing a small collection of excursions}\label{subsec:collection-replacement}

By Corollary~\ref{cor:excursion-replacement}, we may fix a completion $\mathcal Q\subseteq\mathcal A$ of $(F,Z,\delta)$. Let $Y$ be the completed path. We characterize the collections that can replace several excursions of $\mathcal Q$ at once. A replacement may pair the exposed core endpoints differently if it reconnects the remaining subpaths into one path.

Fix an integer $r\ge 1$ and a nonempty subcollection $\mathcal B\subseteq\mathcal Q$ of at most $r$ excursions. Let $\Theta$ be the set of their core endpoints, so $|\Theta|\le 2r$. The \defn{remainder} $R$ is obtained from $Y$ by removing the edges and internal vertices of the excursions in $\mathcal B$. We keep every vertex of $\Theta$. In particular, when two removed excursions share an endpoint, that vertex remains in $R$ as an isolated vertex. Let $\Pi$ be the partition of $\Theta$ in which two vertices belong to the same class if they lie in the same component of $R$.

\begin{figure}[htb]
\centering
\begin{tikzpicture}[x=0.83cm,y=1cm,
    pin/.style={circle,draw,fill=white,inner sep=0pt,minimum size=4pt},
    endpin/.style={circle,fill=black,inner sep=0pt,minimum size=3pt},
    kept/.style={line width=0.9pt},
    exc/.style={draw=inkblue,dashed,line width=1.2pt},
    tag/.style={font=\small,inner sep=1pt}]
\node at (3.4,0.65) {Completed path $Y$};
\node at (11.25,0.65) {Remainder $R$};
\foreach \shift in {0,7.85}{
  \begin{scope}[shift={(\shift,0)}]
    \draw[kept] (0,0)--(1.05,0) (5.75,0)--(6.8,0);
    \draw[kept] (0,-1.52)--(1.05,-1.52) (2.6,-1.52)--(4.2,-1.52) (5.75,-1.52)--(6.8,-1.52);
    \ifdim\shift pt=0pt
      \draw[exc] (1.05,0)--(3.4,0)--(5.75,0);
      \draw[exc] (1.05,-1.52)--(2.6,-1.52) (4.2,-1.52)--(5.75,-1.52);
    \fi
    \foreach \x/\name in {1.05/v_1,3.4/v_2,5.75/v_3}{
      \node[pin] at (\x,0) {}; \node[tag,above=2pt] at (\x,0) {$\name$};
    }
    \foreach \x/\name in {1.05/v_1,2.6/v_2,4.2/v_3,5.75/v_4}{
      \node[pin] at (\x,-1.52) {}; \node[tag,above=2pt] at (\x,-1.52) {$\name$};
    }
    \foreach \y in {0,-1.52}{
      \foreach \x/\name in {0/s,6.8/t}{
        \node[endpin] at (\x,\y) {}; \node[tag,above=2pt] at (\x,\y) {$\name$};
      }
    }
  \end{scope}
}
\node[tag] at (3.4,-.42) {Excursions share $v_2$};
\node[tag] at (11.25,-.42) {$\Pi=\{\{v_1\},\{v_2\},\{v_3\}\}$};
\node[tag] at (3.4,-1.94) {Excursions have distinct endpoints};
\node[tag] at (11.25,-1.94) {$\Pi=\{\{v_1\},\{v_2,v_3\},\{v_4\}\}$};
\end{tikzpicture}
\caption{Each dashed segment is a removed excursion. Each solid segment is a kept subpath. The open circles form $\Theta$. Each component of the remainder gives one class of $\Pi$ by its intersection with $\Theta$.}
\label{fig:remainder}
\end{figure}
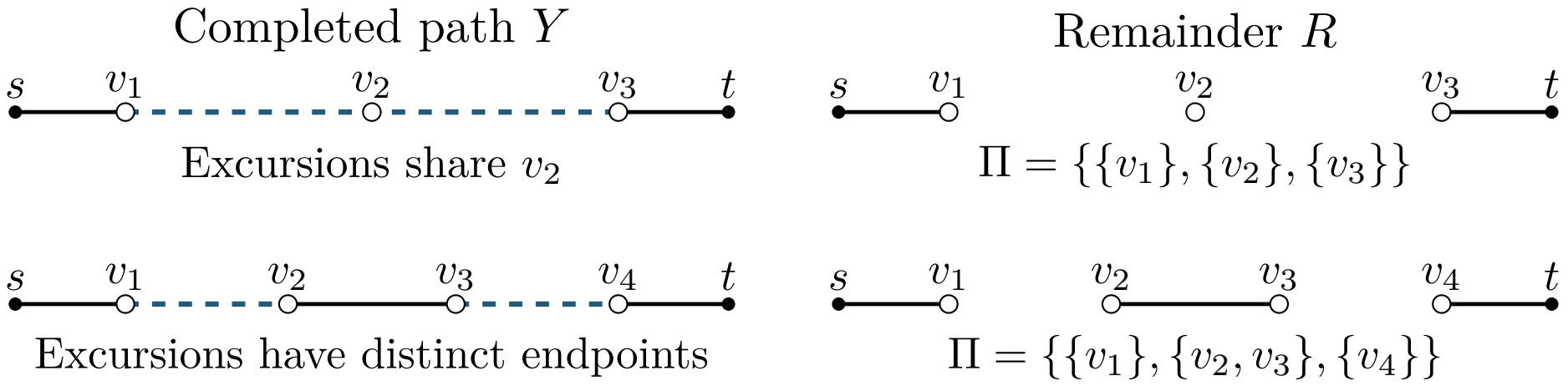

Figure~\ref{fig:remainder} shows how to read $\Pi$ from the remaining subpaths. In the first row, $v_2$ is isolated in $R$. In the second row, the kept path from $v_2$ to $v_3$ puts them in the same class. A replacement joining $v_1$ to $v_3$ and $v_2$ to $v_4$ would connect all three kept subpaths, traversing the middle one from $v_3$ to $v_2$. Joining $v_1$ to $v_4$ and $v_2$ to $v_3$ would leave the middle subpath in a separate component.

\begin{lemma}\label{lem:collection-replacement}
Let $\mathcal B,R,\Theta,\Pi$ be as above, and let $\mathcal B'\subseteq\mathcal A$ satisfy the following conditions.
\begin{enumerate}
\item Its excursions have pairwise disjoint interiors and pairwise disjoint edge sets. Their internal vertices avoid $V(R)\cup Z$.
\item At each core vertex, $\mathcal B'$ contributes the same number of incident edges as $\mathcal B$.
\item The excursions in $\mathcal B'$ have the same total number of internal vertices as those in $\mathcal B$.
\end{enumerate}
The endpoint set of $\mathcal B'$ is then $\Theta$. Let $\Pi'$ be the partition of $\Theta$ induced by the components of the union of the excursions in $\mathcal B'$. Replacing $\mathcal B$ by $\mathcal B'$ gives a completion of $(F,Z,\delta)$ if and only if $\Pi\vee\Pi'=\{\Theta\}$.
\end{lemma}

\begin{proof}
Let $Y'$ be the multigraph obtained by adding the excursions of $\mathcal B'$ to $R$, retaining both copies of any edge used twice. The first and third conditions give $|V(Y')|=k$, and $Y'$ avoids $Z$. The second condition restores the degree of every core vertex to its degree in $Y$. Every vertex of $R$ outside the core keeps its degree, and each new internal vertex has degree two. Hence $s$ and $t$ have degree one, and every other vertex of $Y'$ has degree two.

Every component of $R$ meets $\Theta$. Indeed, a component is a remaining interval of $Y$, possibly a single vertex, and an end adjacent along $Y$ to a removed excursion belongs to $\Theta$. Every component contributed by $\mathcal B'$ also meets $\Theta$, and the two graphs intersect precisely on $\Theta$. Thus the partition of $\Theta$ induced by $Y'$ is $\Pi\vee\Pi'$, and $Y'$ is connected exactly when this join has one class.

If $Y'$ is connected, a doubled edge is impossible. Its two copies would use both degrees at each endpoint and form a component containing neither $s$ nor $t$. Hence $Y'$ is a simple $s$-$t$ path. It contains $F$, its excursions share no edge with the remainder, and their degrees on $S$ still realize $\delta$. This gives the required completion. Conversely, a valid replacement produces a connected path, so its two partitions have one-class join.
\end{proof}

The Hamiltonian sparsification argument~\cite{ham-working} orders the local choices and retains edges according to their frequency. For excursions, preserving connectivity leaves a second condition to check. The new internal vertices must avoid the fixed remainder and the forbidden vertices. We enforce this condition before computing the representative family.

We next select replacements before the remainder partition is known. We order compatible collections by the incidence vector of their edge union. Each collection can be recovered from its edge union. Starting along a used edge at a core vertex, there is a unique continuation through the degree-two internal vertices up to the next core vertex. A \defn{candidate} is a nonempty collection of at most $r$ excursions from $\mathcal A$ with pairwise disjoint interiors, pairwise disjoint edge sets, and degree at most two at each core vertex.

Fix a coloring of $V(H)\setminus S$ with colors blue and red. Among candidates whose internal vertices are all blue, we group together those with the same degree at each core vertex and the same total number of internal vertices. For a remainder $R$ and forbidden set $Z$, if the vertices of $(V(R)\cup Z)\cap (V(H)\setminus S)$ are red, the interior of every candidate in the group avoids $V(R)\cup Z$. Lemma~\ref{lem:collection-replacement} then tests a candidate of the required degrees and size by its partition of the core endpoints.

\begin{lemma}\label{lem:ordered-graphic-representatives}
Let $\mathcal G$ be one such group, with common nonempty endpoint set $\Theta$. For a candidate $\mathcal B\in\mathcal G$, let $\Pi_{\mathcal B}$ denote the partition of $\Theta$ induced by its excursions. Given the ordered list $\mathcal G$, we can deterministically retain at most $2^{|\Theta|-1}\le 4^r$ candidates with the following property. For every partition $\Pi$ of $\Theta$, if any candidate satisfies $\Pi\vee\Pi_{\mathcal B}=\{\Theta\}$, then the first such candidate is retained.
\end{lemma}

\begin{proof}
We use the graphic matroid of the complete graph on $\Theta$ with two copies of each edge. Its independent sets are the forests, and its rank is $\kappa\coloneqq |\Theta|-1$. We use first copies to represent candidates and second copies to represent connections in a remainder. For each candidate $\mathcal B$, let $T_{\mathcal B}$ be the forest formed by a star on each class of $\Pi_{\mathcal B}$, centered at the least vertex of the class in a fixed order on $\Theta$. A singleton contributes no edge. We give the forest the position of $\mathcal B$ in the ordered list as its weight and store the candidate with it. If several candidates give the same forest, we keep its earliest occurrence.

For each $0\le i\le \kappa$, we compute a minimum-weight $(\kappa-i)$-representative subfamily of the $i$-edge forests using the linear-matroid algorithm of Fomin et al.~\cite{flps}. The binary incidence matrix of the doubled graph with one vertex row omitted represents the matroid. Thus the computation is deterministic. For any set $E^+$ of at most $\kappa-i$ edges, if an $i$-edge forest extends disjointly by $E^+$ to a forest, then some retained $i$-edge forest of no greater weight also extends disjointly by $E^+$. We keep at most $\binom \kappa i$ candidates in this class. Summing over $i$ gives $2^\kappa$ candidates, and $|\Theta|\le 2r$.

Fix a partition $\Pi$ and let $\mathcal B$ be the first candidate with $\Pi\vee\Pi_{\mathcal B}=\{\Theta\}$. Write $i\coloneqq |E(T_{\mathcal B})|$. Adding second-copy edges within the classes of $\Pi$ connects the components of $T_{\mathcal B}$, since their vertex sets are the classes of $\Pi_{\mathcal B}$. Hence there is a set $E^+$ of $\kappa-i$ such edges extending $T_{\mathcal B}$ to a spanning tree. Representativity gives a retained candidate $\mathcal B'$ of no greater weight whose forest also extends by $E^+$ to a spanning tree. Every edge of $E^+$ lies within a class of $\Pi$, so $\Pi\vee\Pi_{\mathcal B'}=\{\Theta\}$. By the choice of $\mathcal B$ and the distinct position weights, $\mathcal B'=\mathcal B$.
\end{proof}

The coloring must serve every possible remainder. It suffices to color the vertices in
$U_{\mathcal A}\coloneqq\bigcup_{Q\in\mathcal A} I(Q)$, since every candidate has its interior in this set. We color all other non-core vertices red.

A family $\mathcal K$ of subsets of an $n'$-element universe is an \defn{$(n',\pin,\pout)$-separating collection} if, for every two disjoint subsets $X_{\rm in},X_{\rm out}$ of the universe with $|X_{\rm in}|\le \pin$ and $|X_{\rm out}|\le \pout$, some $K\in\mathcal K$ contains $X_{\rm in}$ and is disjoint from $X_{\rm out}$. The elements of $K$ are the blue vertices.

\begin{lemma}\label{lem:random-separating}
Let $n'\ge 0$, let $\pin,\pout\ge 1$ be integers, and let $0<\varepsilon<1$. Write $\theta\coloneqq \pin/(\pin+\pout)$ and $\rho\coloneqq \theta^{\pin}(1-\theta)^{\pout}$. We obtain an $(n',\pin,\pout)$-separating collection with probability at least $1-\varepsilon$ by sampling
\[
\chi\coloneqq\left\lceil\frac{(\pin+\pout)\ln(n'+1)+\ln(1/\varepsilon)}{\rho}\right\rceil
\]
independent sets, each containing every element independently with probability $\theta$.
\end{lemma}

\begin{proof}
A sampled set separates a fixed pair $(X_{\rm in},X_{\rm out})$ with probability $\theta^{|X_{\rm in}|}(1-\theta)^{|X_{\rm out}|}\ge\rho$. The probability that all $\chi$ sets miss this pair is at most $(1-\rho)^\chi\le\exp(-\chi\rho)$. There are at most $(n'+1)^{\pin+\pout}$ pairs. Indeed, in a fixed order on the universe, we can list the elements of each set and pad its list to length $\pin$ or $\pout$ with a symbol outside the universe. The union bound gives failure probability at most $(n'+1)^{\pin+\pout}\exp(-\chi\rho)\le\varepsilon$.
\end{proof}

We now construct a family $\mathcal M$ of candidates, also including the empty collection. The interiors of at most $r$ excursions contain at most $br$ vertices. The remainder of a path on $k$ vertices and the forbidden set $Z$ together contain at most $2k$ vertices. Thus we sample the collection $\mathcal K$ of Lemma~\ref{lem:random-separating} on the universe $U_{\mathcal A}$ with $\pin\coloneqq br$ and $\pout\coloneqq 2k$. When $b=0$, all interiors are empty and we take $\mathcal K\coloneqq\{\varnothing\}$.

For each $K\in\mathcal K$, we enumerate the candidates with all internal vertices in $K$. We group them by their degree function on $S$ and their total number of internal vertices. Within each group we use the order on subcollections of $\mathcal A$ fixed above and retain the candidates given by Lemma~\ref{lem:ordered-graphic-representatives}. Their union over all groups and all $K$, together with the empty collection, is $\mathcal M$.

\paragraph{Size of the family.}
Write $\chi$ for the number of colorings sampled, with $\chi=1$ when $b=0$. Then
\begin{equation}\label{eq:exc-family-size}
 |\mathcal M|\le 1+\chi(br+1)\binom{|S|+2r}{2r}4^r.
\end{equation}
Indeed, each excursion contributes two core endpoints counted with multiplicity. A degree function therefore specifies a multiset of at most $2r$ elements of $S$. Padding with a dummy element to size $2r$ gives at most $\binom{|S|+2r}{2r}$ possibilities. There are $br+1$ possible totals for the internal vertices. Lemma~\ref{lem:ordered-graphic-representatives} retains at most $4^r$ candidates for each pair of choices and each coloring. The empty collection accounts for the additional one.

\subsection{Sparse subgraphs containing a canonical completion}\label{subsec:canonical-subcollections}

For each feasible $(F,Z,\delta)$, its \defn{canonical completion} $\mathcal Q^\star$ is the first completion contained in $\mathcal A$ in the fixed order on subcollections of $\mathcal A$. Corollary~\ref{cor:excursion-replacement} ensures that it exists.

\begin{lemma}\label{lem:canonical-subcollections}
With probability at least $1-\varepsilon$, the following holds simultaneously for every feasible $(F,Z,\delta)$. Every subcollection of at most $r$ excursions of its canonical completion belongs to $\mathcal M$.
\end{lemma}

\begin{proof}
Suppose that $\mathcal K$ separates all disjoint pairs of the prescribed sizes. Fix $(F,Z,\delta)$ and a subcollection $\mathcal B\subseteq\mathcal Q^\star$ of size at most $r$. The empty collection belongs to $\mathcal M$ by construction, so assume $\mathcal B\ne\varnothing$. Removing $\mathcal B$ from the completed path gives a remainder $R$ and a partition $\Pi$ of its set $\Theta$ of exposed core endpoints, as in Section~\ref{subsec:collection-replacement}.

Let $X_{\rm in}\coloneqq\bigcup_{Q\in\mathcal B}I(Q)$ and $X_{\rm out}\coloneqq(V(R)\cup Z)\cap U_{\mathcal A}$. The two sets are disjoint, $|X_{\rm in}|\le br$, and $|X_{\rm out}|\le 2k$. Hence some $K\in\mathcal K$ contains $X_{\rm in}$ and avoids $X_{\rm out}$. In this coloring, $\mathcal B$ belongs to one of the groups, and every candidate in that group has its internal vertices outside $V(R)\cup Z$. Since $\mathcal B$ restores the original path, $\Pi\vee\Pi_{\mathcal B}=\{\Theta\}$.

Suppose that an earlier candidate $\mathcal B'$ in the same group also satisfies $\Pi\vee\Pi_{\mathcal B'}=\{\Theta\}$. By Lemma~\ref{lem:collection-replacement}, replacing $\mathcal B$ by $\mathcal B'$ gives another completion of $(F,Z,\delta)$ contained in $\mathcal A$. Let $\mathcal Q^{-}\coloneqq\mathcal Q^\star\setminus\mathcal B$. Both $\mathcal B$ and $\mathcal B'$ are disjoint from $\mathcal Q^{-}$, since the replacement shares no edge with the remainder. The two replacement edge sets are therefore both disjoint from $E(\mathcal Q^{-})$, where $E(\mathcal Q^{-})$ denotes the union of the edges in its excursions. By~\eqref{eq:order-shift}, adding $E(\mathcal Q^{-})$ preserves their order. This gives a completion earlier than $\mathcal Q^\star$, a contradiction.

Hence $\mathcal B$ is the first candidate in its group whose partition completes $\Pi$. Lemma~\ref{lem:ordered-graphic-representatives} retains it, so $\mathcal B\in\mathcal M$. The separating event holds for all pairs at once and has probability at least $1-\varepsilon$ by Lemma~\ref{lem:random-separating}, or probability one when $b=0$.
\end{proof}

For a collection $\mathcal B$ of excursions, write $E(\mathcal B)\coloneqq\bigcup_{Q\in\mathcal B}E(Q)$. Lemma~\ref{lem:canonical-subcollections} has the following consequence for edges. If $\Lambda\subseteq E(\mathcal Q^\star)$ and $|\Lambda|\le r$, then $\Lambda\subseteq E(\mathcal B)$ for some $\mathcal B\in\mathcal M$. Indeed, the excursions of $\mathcal Q^\star$ containing edges of $\Lambda$ form a subcollection of size at most $|\Lambda|$.

\paragraph{Construction of the subgraphs.}
Let $d\coloneqq\lceil |\mathcal M|^{1/r}\rceil$. For $\Lambda\subseteq E(H)$ let $\mathcal M_\Lambda\coloneqq\{\mathcal B\in\mathcal M:\Lambda\subseteq E(\mathcal B)\}$. Whenever $\mathcal M_\Lambda$ is nonempty, let $J_\Lambda$ be the subgraph of $H$ whose edges are those appearing in at least a $1/d$ fraction of $\mathcal M_\Lambda$. Thus
\[
 E(J_\Lambda)\coloneqq\{e\in E(H):d\cdot|\mathcal M_{\Lambda\cup\{e\}}|\ge |\mathcal M_\Lambda|\}.
\]
For each $\mathcal B\in\mathcal M$, we enumerate all subsets $\Lambda\subseteq E(\mathcal B)$ of size less than $r$. For each distinct $\Lambda$ so obtained we output $J_\Lambda$. In particular, we output $J_{\varnothing}$.

\begin{lemma}\label{lem:exc-frequent}
Every output graph has maximum degree at most $2d$ and at most $r(b+1)d$ edges. The number of output graphs is at most
\[
 |\mathcal M|\sum_{i=0}^{r-1}\binom{r(b+1)}{i}.
\]
On the event of Lemma~\ref{lem:canonical-subcollections}, for each feasible $(F,Z,\delta)$ one output graph contains every edge of its canonical completion.
\end{lemma}

\begin{proof}
Fix an enumerated set $\Lambda$ and a vertex $v$. In each member of $\mathcal M_\Lambda$, the union of the excursions has degree at most two at $v$. For a core vertex this is the candidate degree condition, and outside the core it follows from disjointness of interiors. Hence the sum, over edges incident to $v$, of the number of members containing the edge is at most $2|\mathcal M_\Lambda|$. Each edge of $J_\Lambda$ incident to $v$ contributes at least $|\mathcal M_\Lambda|/d$ to this sum. This gives the degree bound. Each member has at most $r(b+1)$ edges, so summing over all edges gives the edge bound by the same calculation. Enumerating the subsets of each member gives the stated list size.

Now fix a feasible triple and its canonical completion $\mathcal Q^\star$. Starting with $\Lambda=\varnothing$, suppose some $e\in E(\mathcal Q^\star)$ is missing from $J_\Lambda$. Every edge of $\Lambda$ belongs to $J_\Lambda$, so $e\notin \Lambda$. Passing to $\Lambda\cup\{e\}$ reduces the family size to strictly less than $|\mathcal M_\Lambda|/d$. If this happened $r$ times, the resulting $r$-element set $\Lambda$ would satisfy $|\mathcal M_\Lambda|<|\mathcal M|/d^r\le 1$. Yet every set of at most $r$ edges of $\mathcal Q^\star$ is contained in some member of $\mathcal M$, as shown above. Thus after fewer than $r$ additions we have $E(\mathcal Q^\star)\subseteq E(J_\Lambda)$. Since $\mathcal M_\Lambda$ is nonempty and $|\Lambda|<r$, the algorithm lists this $\Lambda$.
\end{proof}

\begin{theorem}[Sparsifier, general form]\label{thm:exc-sparsifiers}
Let $k\ge2$, $0\le b\le k$, and $1\le r\le k$, and let $h\coloneqq(b+1)r\log_2(2+k/r)$. Given a host $H$ and core $S$, a randomized algorithm running in time $2^{O((b+1)r\log k)}|V(G)|^{O(1)}$ produces a list of at most $2^{O(h)}$ subgraphs of $H$, each of maximum degree at most $2d$ and with at most $r(b+1)d$ edges, where $d\le 2^{O(h/r)}$. With probability at least $1-2^{-k}$, the list works simultaneously for every feasible $(F,Z,\delta)$. For each such triple, some subgraph contains every edge of its canonical completion. The constants in these bounds are absolute.
\end{theorem}

\begin{proof}
We use failure probability $2^{-k}$ in Lemma~\ref{lem:random-separating}. Lemma~\ref{lem:individual-excursions} gives $|\mathcal A|\le k^2(b+1)(2k)^b$. Since $|U_{\mathcal A}|\le b|\mathcal A|$, the factor $(br+2k)\ln(|U_{\mathcal A}|+1)+k\ln 2$ in the sample count is polynomial in $k$. For $b\ge1$, substituting $\pin=br$ and $\pout=2k$ gives
\[
 \rho^{-1}=(1+2k/(br))^{br}(1+br/(2k))^{2k}
 \le \bigl(e(1+2k/(br))\bigr)^{br}.
\]
For a bounded-time implementation with fair random bits, let $\theta'$ be the largest power of two at most $\theta=\pin/(\pin+\pout)$. Then $\theta/2<\theta'\le \theta$, so the separation probability for a disjoint pair is at least $2^{-\pin}\rho$. Using $\theta'$ and $\lceil 2^{\pin} \chi\rceil$ samples in this implementation adds at most $\pin+1=O(h)$ to the logarithm of the sample count. Membership uses at most $\lceil\log_2((\pin+\pout)/\pin)\rceil$ independent bits. In the following bounds $\chi$ denotes the implemented sample count.

Thus $\log_2(\chi+1)=O(h+\log k)=O(h)$, where the last equality follows from $(2+k/r)^r\ge 1+k$. For $b=0$ one coloring suffices. The degree functions in~\eqref{eq:exc-family-size} contribute a factor of at most $(e(1+k/(2r)))^{2r}$, since $|S|<k$. Taking logarithms in~\eqref{eq:exc-family-size} now gives $\log_2(|\mathcal M|+1)=O(h)$. Consequently $d=\lceil|\mathcal M|^{1/r}\rceil\le 2^{O(h/r)}$. The sum in Lemma~\ref{lem:exc-frequent} is at most $2^{r(b+1)}$, so the algorithm lists at most $2^{O(h)}$ graphs. That lemma also gives the degree and edge bounds and, together with Lemma~\ref{lem:canonical-subcollections}, the simultaneous preservation guarantee.

We compute $\mathcal A$ by Lemma~\ref{lem:individual-excursions} and enumerate at most $(|\mathcal A|+1)^r$ candidates per coloring. We test compatibility and assign each candidate to its group in polynomial time in the input and candidate sizes. Lemma~\ref{lem:ordered-graphic-representatives} takes time polynomial in the group size and $4^r$. For each enumerated $\Lambda$, a scan of $\mathcal M$ counts the occurrences of every edge among members containing $\Lambda$. Counting repeated occurrences of $\Lambda$ during enumeration also gives at most $|\mathcal M|2^{r(b+1)}$ iterations. Since $h=O((b+1)r\log k)$ and $\log_2(|\mathcal A|+2)=O((b+1)\log k)$, these steps take the stated time.
\end{proof}

\begin{remark}[Constant threshold]\label{rem:constant-b}
For every fixed $b\ge 0$ and every $\varepsilon>0$ there are constants $C_{b,\varepsilon}$ and $k_0(b,\varepsilon)$ such that for $k\ge k_0(b,\varepsilon)$ the list of Theorem~\ref{thm:exc-sparsifiers} can be taken to have at most $2^{\varepsilon k}$ subgraphs, each of maximum degree at most $C_{b,\varepsilon}$ and with at most $C_{b,\varepsilon}k$ edges. Indeed, let $c_0$ be the absolute constant in the list bound $2^{c_0h}$. We choose an integer $z\ge2$ large enough that $2c_0(b+1)\log_2(2+z)/z\le\varepsilon$, and put $r\coloneqq\lceil k/z\rceil$. For $k\ge\max\{z,b,2\}$ we have $r\le 2k/z$ and $k/r\le z$. Hence $c_0h\le\varepsilon k$ and $h/r\le(b+1)\log_2(2+z)$. The degree bound is therefore a constant depending only on $b,\varepsilon$. The edge bound follows from $r\le k$. We do not use this form.
\end{remark}

\begin{proof}[Proof of Theorem~\ref{thm:sparsifier}]
We run the algorithm of Theorem~\ref{thm:exc-sparsifiers} with $b=\lceil(\log_2 k)^{1/4}\rceil$ and $r=\lceil k/b^6\rceil$.

\emph{Bounds.} Since $k/r\le b^6$, we have $h=O(br\log(b+2))$ and maximum degree $2^{O(b\log(b+2))}=k^{o(1)}$. Also $br\le k/b^5+b$, so $br\log(b+2)=o(k)$. Finally, $\log_2 k\le b^4$ implies $br\log_2 k\le k/b+b\log_2 k=o(k)$, which bounds the running time.

\emph{Preservation.} Assume the success event of Theorem~\ref{thm:exc-sparsifiers} and that $\Pst$ exists. Let $\mathcal X$ consist of the short excursions that are subpaths of $\Pst$ in $H$. Consider $Q\in \mathcal X$ with ends $u,v$ and $p$ internal vertices. We forbid the vertices of $\Pst$ outside $I(Q)$ that lie in $V(H)\setminus S$. There are at most $k-p$ such vertices. Any $u$-$v$ excursion with $p$ internal vertices avoiding these vertices can replace $Q$ in $\Pst$. Its interior avoids the rest of the path. When the interior is empty, the edge $uv$ is its only realization. By~\eqref{eq:order-shift}, an earlier excursion would give an earlier $s$-$t$ path on $k$ vertices. Hence Lemma~\ref{lem:individual-excursions} keeps $Q$ itself, and $\mathcal X\subseteq\mathcal A$.

Let $F$ consist of the rest of $\Pst$ after removing the edges and interiors of the excursions in $\mathcal X$, retaining their core endpoints. Take $Z=\varnothing$ and prescribe the core degrees contributed by $\mathcal X$. Then $\mathcal X$ is a completion of this triple contained in $\mathcal A$. By~\eqref{eq:order-shift}, an earlier completion of this triple would give an earlier full path after adjoining the fixed edges of $F$. Thus $\mathcal X$ is the canonical completion, and some output graph contains all its edges. When $\mathcal X$ is empty any output graph suffices.
\end{proof}

\begin{remark}
The randomized step in this section is the construction of the separating collection. To obtain the same bounds deterministically by this proof, one must bound both its construction time and its contribution to $d=\lceil|\mathcal M|^{1/r}\rceil$ in Theorem~\ref{thm:exc-sparsifiers}.
\end{remark}

\section{The algorithm for \texorpdfstring{$k$}{k}-Path}\label{sec:algorithm}
In this section we give a dynamic program over the decomposition. The sparsifier preserves the short excursions needed by a canonical path, and tensor contraction evaluates the searches used to fill the witness tables. Throughout this section $G$ is connected, $k\ge64$, and we fix the decomposition $(\cT,\beta)$ of Lemma~\ref{lem:decomposition} with its hosts $H_u$, local edges $\Eloc u$, spines $P_u$ and thin remainders. We also fix distinct terminals $s,t$ and the edge order of Section~\ref{sec:order}. If an $s$-$t$ path on $k$ vertices exists, $\Pst$ is the canonical one.

We begin with the usual Boolean table for paths. We then show which witnesses suffice to recover $\Pst$ at the root. Section~\ref{sec:warmup} first fills the witness table at a leaf in single-exponential time. Sections~\ref{sec:fast-leaf} and~\ref{sec:normal-internal} use the sparsifier and tensor contraction to perform the search in subexponential time at leaves and internal nodes.

\subsection{The ordinary table and the exchange lemma}\label{sec:exchange}

The \defn{boundary} of a node $u$ is $\bdry u\coloneqq\sigma(u)\cup(\{s,t\}\cap V(H_u))$.

\begin{definition}\label{def:boundary-forest}
A \defn{boundary forest} at $u$ is a set $L\subseteq E(H_u)$ that forms a linear forest in which every used vertex outside $\bdry u$ has degree two and every terminal has degree at most one. Its \defn{index} is the triple $\idx(L)\coloneqq(\delta_L,\pi_L,|L|)$, where $\delta_L\colon\bdry u\to\{0,1,2\}$ gives the degree in $L$ of each boundary vertex, and $\pi_L$ is the partition of $\{v\in\bdry u:\delta_L(v)>0\}$ in which two vertices are in the same class exactly when they lie on the same path of $L$.
\end{definition}

Both ends of every path of a boundary forest lie in $\bdry u$, so every class of $\pi_L$ contains exactly two vertices of degree one. The empty forest has the \emph{zero index} $(0,\varnothing,0)$, and it is the only boundary forest with that index. These are the usual degree and connectivity data for Hamiltonian Path. For {\sc $k$-Path} interior vertices may stay unused, and we record the number of edges.

\paragraph{The ordinary Boolean table.}
Fix boundary degrees $\delta\colon\bdry u\to\{0,1,2\}$, with degree at most one at each terminal, a partition $\pi$ of the boundary vertices of positive degree, and an integer $0\le\ell\le k-1$. The entry $T_u[\delta,\pi,\ell]$ is true exactly when $H_u$ contains a boundary forest $L$ with these degrees, this inside partition, and exactly $\ell$ edges. In particular, prescribing $\pi$ specifies which used boundary vertices must lie on the same path inside $H_u$. The ordinary recurrence combines local edges with one true entry per child, as detailed in Appendix~\ref{sec:exact-table}.

\begin{observation}\label{obs:restriction}
For every $s$-$t$ path $Y$ in $G$ and every node $u$, the set $E(Y)\cap E(H_u)$ is a boundary forest at $u$. In particular $\Lst u\coloneqq E(\Pst)\cap E(H_u)$ is one.
\end{observation}

\begin{proof}
The set is a linear forest, and $s,t$ have degree at most one in it. Let $v\notin\bdry u$ be one of its used vertices. Then $v$ is not a terminal, so it has degree two in $Y$. By \ref{D:host}, a vertex of $H_u$ outside $\sigma(u)$ is incident with no edge of $E(G)\setminus E(H_u)$. Hence both edges of $Y$ at $v$ lie in $H_u$.
\end{proof}

\begin{observation}\label{obs:root}
At the root $r$ we have $\bdry r=\{s,t\}$ and $H_r=G$. A set $L\subseteq E(G)$ is the edge set of an $s$-$t$ path on $k$ vertices if and only if it is a boundary forest at $r$ with index $\tau_r\coloneqq(\delta,\{\{s,t\}\},k-1)$, where $\delta(s)=\delta(t)=1$.
\end{observation}

\begin{proof}
Every path of a boundary forest at $r$ has its two ends in $\{s,t\}$, so a nonempty one is a single $s$-$t$ path. It has $k-1$ edges exactly when it has $k$ vertices.
\end{proof}

\paragraph{Which witnesses suffice?}
By Observation~\ref{obs:root}, the final decision uses only $T_r[\tau_r]$. Suppose $\Pst$ exists. If at each node $u$ we keep the forest $\Lst u$ formed by its edges in $H_u$, then at the root we keep $\Pst$ itself. We can therefore leave some feasible indices unmarked, provided that the entry at $\idx(\Lst u)$ stores $\Lst u$. Every marked entry must still contain a forest realizing its index. To find the required forests without knowing $\Pst$, we consider how each forest could join the rest of a path outside its host.

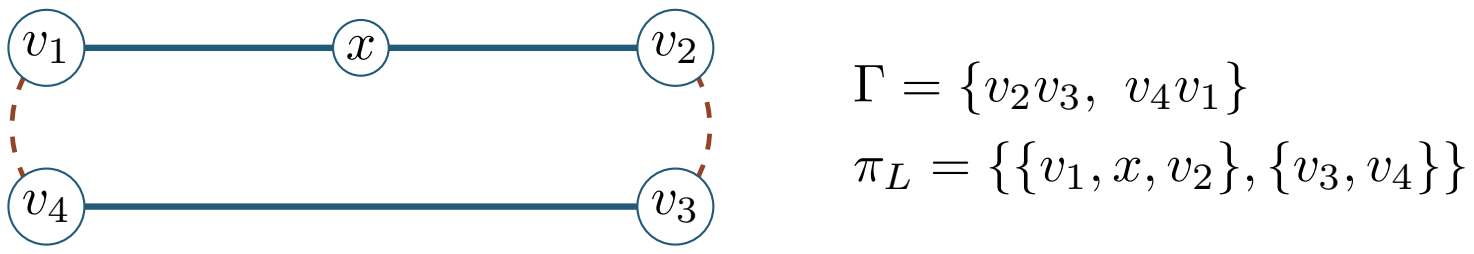
\begin{figure}[htbp]
\centering
\begin{tikzpicture}[x=1.04cm,y=1cm,font=\small,
 boundary/.style={circle,draw=inkblue,fill=white,inner sep=1.2pt},
 outside/.style={draw=inkred,dashed,line width=.9pt}]
\draw[inkblue,line width=1.2pt] (0,0)--(2,0)--(4,0) (0,-1.05)--(4,-1.05);
\draw[outside] (4,0) to[bend left=48] (4,-1.05);
\draw[outside] (0,-1.05) to[bend left=48] (0,0);
\foreach \x/\y/\n in {0/0/v_1,2/0/x,4/0/v_2,4/-1.05/v_3,0/-1.05/v_4}{
 \node[boundary] at (\x,\y) {$\n$};
}
\node[anchor=west,align=left] at (5,-.53)
 {$\Gamma=\{v_2v_3,\ v_4v_1\}$\\[3pt]$\pi_L=\{\{v_1,x,v_2\},\{v_3,v_4\}\}$};
\end{tikzpicture}
\caption{The dashed connectors close the two solid host paths into one cycle. Only the solid paths are stored. Their components determine the two classes of $\pi_L$, including the degree-two boundary vertex $x$.}
\label{fig:normal-partition}
\end{figure}

\paragraph{Closing a forest from outside.}
Let $\delta\colon\bdry u\to\{0,1,2\}$ and $B_\delta\coloneqq\{v\in\bdry u:\delta(v)=1\}$. An \defn{outside matching} for $\delta$ is a perfect matching $\Gamma$ on $B_\delta$. Its pairs are \defn{connectors}. We think of a connector $\{v,v'\}$ as a path of length two from $v$ to $v'$ through a new private vertex. A boundary forest $L$ with $\delta_L=\delta$ \defn{closes} $\Gamma$ if the graph $L\cup\Gamma$ is a single cycle. The connectors describe how the paths of $L$ are joined outside the host. Whether $L$ closes $\Gamma$ depends only on which pairs of $B_\delta$ are the two ends of a path of $L$. Hence
\begin{equation}\label{eq:close-index}
 \text{whether $L$ closes $\Gamma$ is determined by $\Gamma$ and $\idx(L)$.}
\end{equation}
In Figure~\ref{fig:normal-partition} the forest consists of a $v_1$-$v_2$ path through a boundary vertex $x$ and a $v_3$-$v_4$ path. The connectors $v_2v_3$ and $v_4v_1$ close it into a cycle, whereas the matching $\{v_1v_2,v_3v_4\}$ would give two cycles.

\paragraph{The outside matching of the canonical path.}
Suppose $\Pst$ exists and $\Lst u\ne\varnothing$. Let $C^\star$ be the cycle obtained from $\Pst$ by adding a private $s$-$t$ connector, and let $O^\star_u\coloneqq E(C^\star)\setminus\Lst u$ be its \defn{outside edges}. The components of the graph formed by $O^\star_u$ are paths, the \defn{outside paths}. Let $\Gamma^\star_u$ pair the two ends of each outside path.

\begin{lemma}[Exchange]\label{lem:exchange}
Suppose $\Pst$ exists, and let $u$ be a node with $\Lst u\ne\varnothing$. Write $\delta^\star\coloneqq\delta_{\Lst u}$ and $\ell^\star\coloneqq|\Lst u|$.
\begin{enumerate}[label=\textup{(\alph*)}]
\item $\Gamma^\star_u$ is an outside matching for $\delta^\star$, and $\Lst u$ closes it.
\item If a boundary forest $L$ at $u$ has $\delta_L=\delta^\star$ and $|L|=\ell^\star$ and closes $\Gamma^\star_u$, then $L$ is not earlier than $\Lst u$.
\item If a boundary forest $L$ at $u$ has $\idx(L)=\idx(\Lst u)$, then $L$ is not earlier than $\Lst u$.
\end{enumerate}
Statement \textup{(c)} also holds when $\Lst u=\varnothing$.
\end{lemma}

\begin{proof}
Write $L^\star\coloneqq\Lst u$ and $O\coloneqq O^\star_u$. No edge of $O$ lies in $H_u$. By \ref{D:host}, and since the private connector meets $G$ only at the terminals,
\begin{equation}\label{eq:contacts}
 \text{every vertex of $H_u$ incident with an edge of $O$ lies in $\bdry u$.}
\end{equation}

\emph{(a)} A vertex $v\in B_{\delta^\star}$ has degree two in $C^\star$ and degree one in $L^\star$, so it has degree one in $O$ and is an end of exactly one outside path. Conversely, an end of an outside path has degree one in $O$ and hence degree one in $L^\star$; it lies in $H_u$, so by~\eqref{eq:contacts} it lies in $\bdry u$ and thus in $B_{\delta^\star}$. So $\Gamma^\star_u$ is a perfect matching on $B_{\delta^\star}$. Replacing each outside path of $C^\star$ by its connector gives $L^\star\cup\Gamma^\star_u$, which is therefore a single cycle.

\emph{(b)} Consider the graph $Y'$ formed by the edge set $O\cup L$. These two sets are disjoint, because $L\subseteq E(H_u)$. We compute degrees in $Y'$. A vertex outside $H_u$ meets only edges of $O$ and has degree two, as in $C^\star$. A vertex of $H_u$ outside $\bdry u$ meets no edge of $O$ by~\eqref{eq:contacts} and has degree zero or two in $L$. A vertex $v\in\bdry u$ has degree $\deg_{C^\star}(v)-\delta^\star(v)$ in $O$ and degree $\delta_L(v)=\delta^\star(v)$ in $L$, so its degree in $Y'$ is $\deg_{C^\star}(v)\in\{0,2\}$. In particular an internal vertex of an outside path is not used by $L$. Hence $Y'$ is obtained from $L\cup\Gamma^\star_u$ by replacing every connector by the corresponding outside path. Since $L$ closes $\Gamma^\star_u$, the graph $Y'$ is a single cycle. It contains the private $s$-$t$ connector. Removing that connector leaves a simple $s$-$t$ path $Y$ in $G$ with
\[
 E(Y)=\bigl(E(\Pst)\setminus L^\star\bigr)\cup L .
\]
It has $(k-1)-\ell^\star+|L|=k-1$ edges and therefore $k$ vertices. The set $E(\Pst)\setminus L^\star$ is disjoint from $L^\star\cup L$. If $L$ were earlier than $L^\star$, then by~\eqref{eq:order-shift} $E(Y)$ would be earlier than $E(\Pst)$, contradicting the choice of $\Pst$.

\emph{(c)} If $L^\star=\varnothing$, its index is zero and $L=\varnothing$. Otherwise $L^\star$ closes $\Gamma^\star_u$ by (a), so $L$ closes it by~\eqref{eq:close-index}, and (b) applies.
\end{proof}

\subsection{The search at a node and the invariant}\label{sec:invariant}

Node $u$ keeps a \defn{witness table} $\Wit_u$. It assigns to some indices $\tau$, the \emph{marked} ones, a boundary forest $\Wit_u[\tau]$ at $u$ with index $\tau$. The zero index is always marked with the empty forest. A feasible index may remain unmarked. For a child $c$ let $\Opt_c\coloneqq\{\Wit_c[\tau]:\tau\text{ marked}\}$ be its set of \defn{options}.

\begin{definition}\label{def:available}
The family $\mathcal L_u$ of \defn{available forests} at $u$ consists of the boundary forests $L$ at $u$ with $L\cap E(H_c)\in\Opt_c$ for every child $c\in\ch(u)$. By \ref{D:edges}, an available forest is the union of a set of local edges and one option of each child. At a leaf every boundary forest is available.
\end{definition}

\begin{definition}\label{def:first}
A \defn{query} at $u$ is a triple $(\delta,\ell,\Gamma)$, where $\delta\colon\bdry u\to\{0,1,2\}$ is at most one on terminals and $B_\delta\ne\varnothing$, where $1\le\ell\le k-1$, and where $\Gamma$ is an outside matching for $\delta$. For a family $\mathcal F\subseteq\mathcal L_u$, let $\First_u(\delta,\ell,\Gamma;\mathcal F)$ be the earliest $L\in\mathcal F$ with $\delta_L=\delta$ and $|L|=\ell$ that closes $\Gamma$, or $\bot$ if there is none.
\end{definition}

\paragraph{Filling the table.}
Given families $\mathcal F_1,\ldots,\mathcal F_p\subseteq\mathcal L_u$, which we call \emph{filters}, node $u$ marks the zero index with the empty forest. The search fixes the degrees, length, and outside matching. The returned forest determines the inside partition under which we store it. For every query $(\delta,\ell,\Gamma)$ and every $j$, the node computes $L\coloneqq\First_u(\delta,\ell,\Gamma;\mathcal F_j)$. If $L\ne\bot$, it writes $L$ at $\Wit_u[\idx(L)]$, unless that entry already holds an earlier forest. The algorithms below verify every forest before returning it, so only boundary forests are ever written, even when a randomized search errs.

\begin{proposition}[Invariant]\label{prop:invariant}
Let $u$ be a node whose table is filled as above.
\begin{enumerate}[label=\textup{(\alph*)}]
\item Every marked entry $\Wit_u[\tau]$ is a boundary forest at $u$ with index $\tau$.
\item Suppose $\Pst$ exists and $\Wit_c[\idx(\Lst c)]=\Lst c$ for every child $c$ of $u$. Then $\Lst u\in\mathcal L_u$. If moreover $\Lst u\in\mathcal F_j$ for some $j$ and every value of\/ $\First_u$ is computed correctly, then $\Wit_u[\idx(\Lst u)]=\Lst u$.
\end{enumerate}
\end{proposition}

\begin{proof}
Statement (a) holds by construction. For (b), $\Lst u$ is a boundary forest by Observation~\ref{obs:restriction}, and by \ref{D:edges} we have $\Lst u\cap E(H_c)=\Lst c\in\Opt_c$ for every child $c$. So $\Lst u\in\mathcal L_u$. If $\Lst u=\varnothing$, it is stored at the zero index. Otherwise, let $\delta^\star\coloneqq\delta_{\Lst u}$ and $\ell^\star\coloneqq|\Lst u|$. Then $(\delta^\star,\ell^\star,\Gamma^\star_u)$ is a query by Lemma~\ref{lem:exchange}(a), and $\Lst u$ is a candidate for $\First_u(\delta^\star,\ell^\star,\Gamma^\star_u;\mathcal F_j)$. By Lemma~\ref{lem:exchange}(b) no candidate is earlier, so this search returns $\Lst u$. By Lemma~\ref{lem:exchange}(c) no boundary forest with the same index is earlier than $\Lst u$, so nothing found by another search is kept in its place.
\end{proof}

Applying the proposition from the leaves to the root, and reading the entry $\tau_r$ of Observation~\ref{obs:root}, decides whether an $s$-$t$ path on $k$ vertices exists and returns one. It remains to choose the filters and to compute $\First_u$. Table~\ref{tab:three-searches} summarizes the three versions that follow.

\begin{table}[htbp]
\centering\small
\begin{tabular}{@{}llll@{}}
\toprule
Section & Node & Filters & Spine incidences are\\
\midrule
\ref{sec:warmup} & leaf & $\mathcal L_u$ itself & all slots\\
\ref{sec:fast-leaf} & leaf & $\mathcal L_u^J$ for $J\in\mathcal J_u$ & wires inside $J$, slots outside\\
\ref{sec:normal-internal} & any & $\mathcal L_u^J$ for $J\in\mathcal J_u$ & as above; children contribute options\\
\bottomrule
\end{tabular}
\caption{The three implementations of the search $\First_u$.}
\label{tab:three-searches}
\end{table}

\subsection{Warm-up: a leaf in single-exponential time}\label{sec:warmup}

Fix a leaf $u$, so that every edge of $H_u$ is local and $\mathcal L_u$ is the set of all boundary forests. This subsection computes $\First_u(\delta,\ell,\Gamma;\mathcal L_u)$ in $2^{O(k)}n^{O(1)}$ time. It does not use the contraction theorem (Lemma~\ref{lem:interface}) or the sparsifier. Its lemmas are reused unchanged in the faster algorithm.

\paragraph{The spine core and the auxiliary decomposition.}
Let $S_u\coloneqq V(P_u)\setminus\bdry u$ be the \defn{spine core}; it has fewer than $k$ vertices. The vertices of $\beta(u)\cup\bdry u$ outside $S_u$ are \defn{ordinary}. At a leaf these are all vertices of $H_u$ outside $S_u$. A \defn{spine incidence} of an edge set $L$ is a pair $(e,v)$ with $e\in L$ and $v\in S_u$ an end of $e$.

Take the tree decomposition of $\torso(u)-V(P_u)$ from \ref{D:thin} and add $\bdry u$ to every bag. We call the result the \defn{auxiliary decomposition}. Its bags consist of ordinary vertices. Let $w=O(k^{2/3})$ be a common upper bound, over all nodes, on the size of the boundary and on the size of the auxiliary bags. Every ordinary vertex lies in some bag, and for every local edge some bag contains all its ordinary ends: an edge with both ends outside $V(P_u)$ is an edge of $\torso(u)-V(P_u)$, and an end in $V(P_u)\cap\bdry u$ lies in every bag. We assign each local edge to one such bag, its \defn{owner}. For an edge with both ends in $S_u$ any bag will do.

\paragraph{Oriented selections.}
Fix a query $(\delta,\ell,\Gamma)$. We \emph{open} the connector of $\Gamma$ that contains the least vertex of $B_\delta$ in a fixed order. We call that vertex $i$ and the other end of the connector $j$. An \defn{orientation} $\vG$ of $\Gamma$ orients every other connector. It determines for every $v\in\bdry u$ a \defn{requirement} $\operatorname{req}(v)$, a pair (in-degree, out-degree) that the host edges at $v$ must have:
\[
\operatorname{req}(v)\coloneqq
\begin{cases}
(0,0) & \text{if }\delta(v)=0,\\
(1,1) & \text{if }\delta(v)=2,\\
(0,1) & \text{if } v=i \text{, or $v\in B_\delta\setminus\{i,j\}$ and its connector is oriented towards $v$},\\
(1,0) & \text{if } v=j \text{, or $v\in B_\delta\setminus\{i,j\}$ and its connector is oriented away from $v$}.
\end{cases}
\]
An \defn{oriented selection} is a set $L\subseteq E(H_u)$ with an orientation of each of its edges. It is \emph{balanced} at a vertex if the in-degree and the out-degree there are both zero or both one. It is \defn{consistent with $\vG$} if it is balanced at every vertex outside $\bdry u$ and has in- and out-degree $\operatorname{req}(v)$ at every $v\in\bdry u$.

\begin{lemma}[Orientation parity]\label{lem:orientation}
Let $L\subseteq E(H_u)$. The number of pairs consisting of an orientation $\vG$ of\/ $\Gamma$ and an orientation of $L$ that is consistent with $\vG$ is one if $L$ is a boundary forest with $\delta_L=\delta$ that closes $\Gamma$, and is even otherwise.
\end{lemma}

\begin{proof}
If there is no such pair the number is zero. Otherwise the requirements show that $L$ has degree $\delta(v)$ at every $v\in\bdry u$ and degree zero or two at every other vertex. Then $L\cup\Gamma$ has all degrees equal to two, so it is a disjoint union of $c\ge1$ cycles. Delete the private vertex of the opened connector. What remains is a path from $i$ to $j$ and $c-1$ cycles, and the pairs we are counting are exactly the orientations of this graph in which the path is directed from $i$ to $j$ and every cycle is a directed cycle. There are $2^{c-1}$ of them. This number is odd only if $c=1$. In that case $L$ contains no cycle, so it is a linear forest with the degrees above, that is, a boundary forest with $\delta_L=\delta$ that closes $\Gamma$, and the number is one. Conversely, such a forest has $c=1$.
\end{proof}

\paragraph{Slots.}
A \defn{slot} is a pair $(v,\mathrm{in})$ or $(v,\mathrm{out})$ with $v\in S_u$. In an oriented selection, a spine incidence $(e,v)$ \emph{occupies} the slot $(v,\mathrm{in})$ if $e$ is directed into $v$ and the slot $(v,\mathrm{out})$ otherwise. The dynamic program below cannot afford to remember the degrees of spine vertices. Instead we guess the set $\eta$ of slots that will be occupied, let every edge test its own spine incidences against the guess, and use the following sieve to make sure that every guessed slot is occupied exactly once.

\begin{lemma}[Slot sieve]\label{lem:slot-sieve}
Let $\eta$ be a finite set and let $\mathcal S$ be a finite collection of objects, each of which comes with a finite list of incidences. For $\zeta\subseteq\eta$ let $n_\zeta$ be the number of objects in $\mathcal S$ that have exactly $|\eta|$ incidences, all of them in $\eta\setminus\zeta$. Then $\sum_{\zeta\subseteq\eta}n_\zeta$ has the same parity as the number of objects whose list of incidences consists of every element of $\eta$ exactly once.
\end{lemma}

\begin{proof}
Fix an object with exactly $|\eta|$ incidences and let $\eta_0$ be the set of distinct elements among them. The object is counted in $n_\zeta$ exactly when $\eta_0\subseteq\eta\setminus\zeta$. If $\eta_0\not\subseteq\eta$ this never happens. Otherwise it happens for the $2^{|\eta\setminus\eta_0|}$ sets $\zeta\subseteq\eta\setminus\eta_0$. This number is odd exactly when $\eta_0=\eta$, and then the $|\eta|$ incidences are the elements of $\eta$, each once.
\end{proof}

\paragraph{The count.}
Give every edge $e$ of $H_u$ a weight $\operatorname{wt}(e)\in\{0,\ldots,M-1\}$, and write $\operatorname{wt}(L)$ for the total weight of a set $L$. We use three formal variables: $\xlen$ counts edges, $\xoff$ counts spine incidences, and $\xwt$ counts weight. For an orientation $\vG$, a set $\eta$ of slots and $\zeta\subseteq\eta$, let
\[
 Z_{\vG,\eta,\zeta}\coloneqq\sum_{(L,o)}\xlen^{|L|}\,\xoff^{\operatorname{inc}(L)}\,\xwt^{\operatorname{wt}(L)}\ \in\ \FF_2[\xlen,\xoff,\xwt],
\]
where $\operatorname{inc}(L)$ is the number of spine incidences of $L$, and the sum is over the oriented selections $(L,o)$ that
\begin{enumerate}[label=\textup{(\roman*)}]
\item have in- and out-degree $\operatorname{req}(v)$ at every $v\in\bdry u$ and are balanced at every other ordinary vertex, and
\item have all their spine incidences in slots of $\eta\setminus\zeta$.
\end{enumerate}
Nothing is required at the vertices of $S_u$. Call $\eta$ \emph{balanced} if for every $v\in S_u$ it contains both slots at $v$ or neither.

\begin{lemma}\label{lem:warmup-count}
For all $\ell$ and $j$, the sum
\[
 \sum_{\vG}\ \sum_{\eta\text{ balanced}}\ \sum_{\zeta\subseteq\eta}\ [\xlen^{\ell}\,\xoff^{|\eta|}\,\xwt^{j}]\ Z_{\vG,\eta,\zeta}
\]
is the parity of the number of boundary forests $L$ at $u$ with $\delta_L=\delta$, $|L|=\ell$ and $\operatorname{wt}(L)=j$ that close $\Gamma$. The sum has at most $2^{w}5^{k}$ terms.
\end{lemma}

\begin{proof}
Fix $\vG$ and a balanced $\eta$. By Lemma~\ref{lem:slot-sieve}, applied to the oriented selections satisfying (i) with their spine incidences, the inner sum over $\zeta$ counts modulo two the oriented selections with $|L|=\ell$ and $\operatorname{wt}(L)=j$ that satisfy (i) and whose spine incidences occupy every slot of $\eta$ exactly once. Since $\eta$ is balanced, such a selection is balanced at every vertex of $S_u$, so it is consistent with $\vG$. Conversely, an oriented selection consistent with $\vG$ is counted for exactly one balanced $\eta$, namely the set of slots it occupies. The whole sum therefore counts, modulo two, the pairs of Lemma~\ref{lem:orientation} over all $L$ with $|L|=\ell$ and $\operatorname{wt}(L)=j$, and that lemma gives the claim. There are at most $2^{|B_\delta|/2}\le 2^{w}$ orientations, and the number of pairs $(\eta,\zeta)$ with $\eta$ balanced is $\sum_{S'\subseteq S_u}4^{|S'|}=5^{|S_u|}<5^k$.
\end{proof}

\begin{lemma}[Degree dynamic program]\label{lem:degree-dp}
Suppose $M=O(k)$. For given $\vG,\eta,\zeta$, all coefficients of $Z_{\vG,\eta,\zeta}$ of degree at most $k-1$ in $\xlen$ can be computed in time $4^{O(w)}n^{O(1)}$. The same holds if some edges are required to be selected and some are forbidden.
\end{lemma}

\begin{proof}
We run a dynamic program over the auxiliary decomposition, rooted anywhere. A state at a bag records, for every vertex of the bag, a partial in-degree and a partial out-degree in $\{0,1\}$, together with the three exponents. Each edge is processed at its owner. There it is left unselected, unless it is required, or selected with one of its two orientations, unless it is forbidden. A selected edge adds one to the length and its weight to the weight. At an ordinary end it increases the corresponding partial degree, and the state is discarded if this exceeds one. At an end $v\in S_u$ it must occupy a slot of $\eta\setminus\zeta$, otherwise the state is discarded, and it adds one to the exponent of $\xoff$. Partial degrees and exponents add at a join. When a vertex leaves the bags we check condition (i) for it; vertices of $\bdry u$ are checked at the root. Counts are kept modulo two. We discard lengths above $k-1$, incidence counts above $2(k-1)$, and weights above $(k-1)(M-1)$. All contributions are nonnegative, so discarded states cannot contribute to a coefficient of degree at most $k-1$ in $\xlen$. There are $4^{w}$ degree states per bag and polynomially many exponents.
\end{proof}

\paragraph{From parity to a feasibility test.}
Different forests of the same weight can cancel in the count. Random weights prevent this with constant probability.

\begin{lemma}[Isolation modulo two]\label{lem:isolation}
Let $\mathcal S$ be a nonempty family of distinct subsets of a finite ground set, each of size at most $\nu$. Give every element of the ground set an independent uniform weight from $\{0,\ldots,M-1\}$. With probability at least $1-\nu/M$, some weight class contains an odd number of members of $\mathcal S$.
\end{lemma}

\begin{proof}
Consider the generating polynomial $\sum_{A\in\mathcal S}t^{\operatorname{wt}(A)}$ over $\FF_2$. We show by induction on $\nu$ that it is nonzero with the stated probability. It equals $1$ if the only member is empty. Otherwise we choose an element $e$ of a nonempty member and write the polynomial as $t^{\operatorname{wt}(e)}A(t)+B(t)$, where $A$ collects the members containing $e$, with $e$ removed, and $B$ the others. The sets contributing to $A$ remain distinct and have size at most $\nu-1$, so $A\ne0$ except with probability at most $(\nu-1)/M$. Conditional on the other weights and $A\ne0$, at most one of the $M$ shifts of $A$ equals $B$.
\end{proof}

Let $M$ be the least power of two that is at least $64k$. For disjoint sets $R^+,R^-\subseteq E(H_u)$, the \defn{feasibility test} draws fresh independent weights, computes the sum of Lemma~\ref{lem:warmup-count} for every $j\le(k-1)(M-1)$ with the edges of $R^+$ required and those of $R^-$ forbidden, and answers \emph{yes} if some value is one. The values are the weight-class parities of the family of boundary forests $L$ with $\delta_L=\delta$ and $|L|=\ell$ that close $\Gamma$, contain $R^+$ and avoid $R^-$. If this family is empty the answer is \emph{no}. If it is nonempty, Lemma~\ref{lem:isolation} with $\nu=\ell\le k-1$ shows that the answer is \emph{yes} with probability at least $63/64$.

\begin{lemma}[Recovering the first member]\label{lem:recovery}
Let $\mathcal S$ be a family of subsets of an ordered set $e_1,\ldots,e_{m}$. Suppose that for disjoint $R^+,R^-$ we can decide whether some member of $\mathcal S$ contains $R^+$ and avoids $R^-$. Then $m+1$ such decisions determine whether $\mathcal S$ is empty and, if not, its earliest member.
\end{lemma}

\begin{proof}
The first decision, with $R^+=R^-=\varnothing$, tells whether $\mathcal S$ is empty. If not, we scan the elements in order. With all earlier decisions fixed, we ask whether a member still exists if $e_i$ is added to $R^-$. If yes, we add it to $R^-$. Otherwise we add it to $R^+$. A member consistent with the current sets exists at every step, so the final $R^+$ is a member. At the first coordinate where it differs from another member we have preferred zero whenever possible, so it is the earliest one.
\end{proof}

\begin{proposition}[Warm-up]\label{prop:warmup}
Let $u$ be a leaf, $(\delta,\ell,\Gamma)$ a query, and $T\ge1$. Without using Lemma~\ref{lem:interface}, a randomized algorithm running in time $2^{O(k)}n^{O(1)}T$ returns either $\bot$ or a boundary forest $L$ with $\delta_L=\delta$ and $|L|=\ell$ that closes $\Gamma$. With probability at least $1-(|E(H_u)|+1)\cdot64^{-T}$ its output is $\First_u(\delta,\ell,\Gamma;\mathcal L_u)$.
\end{proposition}

\begin{proof}
We run the scan of Lemma~\ref{lem:recovery} on the family of boundary forests $L$ with $\delta_L=\delta$ and $|L|=\ell$ that close $\Gamma$. Each decision repeats the feasibility test $T$ times and answers \emph{yes} if any repetition does. A \emph{no} instance is never answered \emph{yes}, and a \emph{yes} instance is answered \emph{no} with probability at most $64^{-T}$. There are $|E(H_u)|+1$ decisions. Before returning the final set we check directly that it is a boundary forest with the required degrees and length that closes $\Gamma$, and return $\bot$ if it is not. One feasibility test evaluates $O(k^2)$ sums, each with at most $2^w5^k$ terms by Lemma~\ref{lem:warmup-count}, and each term costs $4^{O(w)}n^{O(1)}$ by Lemma~\ref{lem:degree-dp}.
\end{proof}

A leaf has $2^{O(w\log w)}$ queries. With the single filter $\mathcal L_u$, Propositions~\ref{prop:invariant} and~\ref{prop:warmup} fill its table in $2^{O(k)}n^{O(1)}$ time so that the entry of $\Lst u$ is correct with high probability. The only step that costs $2^{\Omega(k)}$ is the sum over $\eta$ and $\zeta$.

\subsection{A leaf in subexponential time}\label{sec:fast-leaf}

We keep the leaf $u$ and everything from Section~\ref{sec:warmup}. Two things change. Spine incidences on edges of a sparse subgraph $J$ are no longer slots; they become shared variables of a tensor network. And the search is restricted to forests with few spine incidences outside $J$, so that few slots remain.

\subsubsection{One sparsifier and a budget for slots}

Let $b\coloneqq\lceil(\log_2 k)^{1/4}\rceil$ and $r\coloneqq\lceil k/b^6\rceil$. We construct the list $\mathcal J_u$ of Theorem~\ref{thm:sparsifier} for the host $H_u$ and the core $S_u$, and put $\Delta\coloneqq\max(2,\max_{J\in\mathcal J_u}\Delta(J))$, so that $\log(2+\Delta)=O(b\log(b+2))$. The spine $P_u$ comes from the decomposition. The solution $\Pst$ may visit $S_u$ in a different order.

For $J\subseteq H_u$ and an edge set $L$, let $\off_J(L)$ be the number of spine incidences $(e,v)$ of $L$ with $e\notin E(J)$. For a degree function $\delta$ and a length $\ell$ let
\begin{equation}\label{eq:normal-budget}
 q(\delta,\ell)\coloneqq 2\lfloor\ell/(b+2)\rfloor+|B_\delta| .
\end{equation}

\begin{lemma}[Budget]\label{lem:budget}
Let $u$ be any node. Suppose $\Pst$ exists and $J\subseteq H_u$ contains every edge of every short excursion, for host $H_u$, core $S_u$ and threshold $b$, that is a subpath of $\Pst$. Then $\off_J(\Lst u)\le q(\delta_{\Lst u},|\Lst u|)$.
\end{lemma}

\begin{proof}
On each path of $\Lst u$, consider consecutive visits to $S_u$. The segment between them is a subpath of $\Pst$ in $H_u$ with ends in $S_u$ and no internal vertex in $S_u$. If it has at most $b$ internal vertices it is a short excursion and all its edges are in $J$. Otherwise it uses at least $b+2$ edges. Such long segments are edge-disjoint, so there are at most $\lfloor|\Lst u|/(b+2)\rfloor$ of them, and each has two spine incidences. Before the first or after the last visit to $S_u$ there is at most one further spine incidence per end of the path. All ends lie in $B_\delta$ for $\delta=\delta_{\Lst u}$. A path missing $S_u$ contributes nothing.
\end{proof}

For $J\in\mathcal J_u$ we use the filter
\[
 \mathcal L_u^J\coloneqq\{L\in\mathcal L_u:\ \off_J(L)\le q(\delta_L,|L|)\}.
\]
On the success event of Theorem~\ref{thm:sparsifier}, Lemma~\ref{lem:budget} gives $\Lst u\in\mathcal L_u^J$ for some $J\in\mathcal J_u$ whenever $\Lst u\in\mathcal L_u$. This is what Proposition~\ref{prop:invariant} needs.

\subsubsection{The network}\label{sec:network}

A \defn{tensor network} $\mathcal N$ has a table $f_z$ at every node $z$ of a finite multigraph. An edge of the multigraph is a \defn{wire}. It carries a symbol from a finite alphabet, shared by its two ends; one symbol of each alphabet is called \emph{zero}. The wires at $z$ form its \defn{scope} $\operatorname{sc}(z)$, and $f_z$ assigns a value to every assignment of symbols to $\operatorname{sc}(z)$. The network computes
\[
 \val(\mathcal N)\coloneqq \sum_x\ \prod_{z\in V(\mathcal N)}f_z\bigl(x|_{\operatorname{sc}(z)}\bigr),
\]
where $x$ ranges over all assignments of symbols to the wires. Our values lie in $\FF_2[\xlen,\xoff,\xwt]$. The value of a wire is its \defn{report}. The Boolean tensor networks of Section~\ref{sec:interface} are the bipartite networks whose wires carry one bit and whose values lie in $\FF_2$; Lemma~\ref{lem:evaluate} reduces our networks to that case.

Fix a query $(\delta,\ell,\Gamma)$, a sparsifier $J\in\mathcal J_u$, weights, and sets $R^+,R^-$ of required and forbidden edges. Fix also an orientation $\vG$, a set $\eta$ of at most $q(\delta,\ell)$ slots, and $\zeta\subseteq\eta$. Here $\eta$ is an arbitrary set of slots; it need not be balanced, because edges of $J$ may supply the other direction at a spine vertex.

\begin{figure}[htbp]
\centering
\begin{tikzpicture}[font=\small,
 box/.style={draw=inkblue,fill=inkblue!6,rounded corners,minimum width=23mm,minimum height=8mm},
 check/.style={draw=inkred,fill=inkred!5,rounded corners,minimum width=27mm,minimum height=8mm}]
\node[box] (a) at (0,1.25) {Cluster $C_1$};
\node[box] (b) at (0,-.8) {Cluster $C_2$};
\node[check] (v) at (8,1.85) {Spine vertex $v$};
\node[check] (x) at (8,-.8) {Shared vertex $x$};
\draw (a.east)--node[above,sloped]{status of $vx$ at $v$} (v.west);
\draw (a.east)--node[above,sloped,pos=.62]{degrees at $x$ from $C_1$} (x.west);
\draw (b.east)--node[below]{degrees at $x$ from $C_2$} (x.west);
\end{tikzpicture}
\caption{Part of the network at a leaf. Suppose $C_1$ owns the edge $vx\in E(J)$. Orienting it from $v$ to $x$ sends the report \emph{outgoing} on the spine wire at the top and contributes one incoming edge to the vertex wire in the middle. The check at $x$ adds the reports of the two clusters.}\label{fig:normal-leaf}
\end{figure}
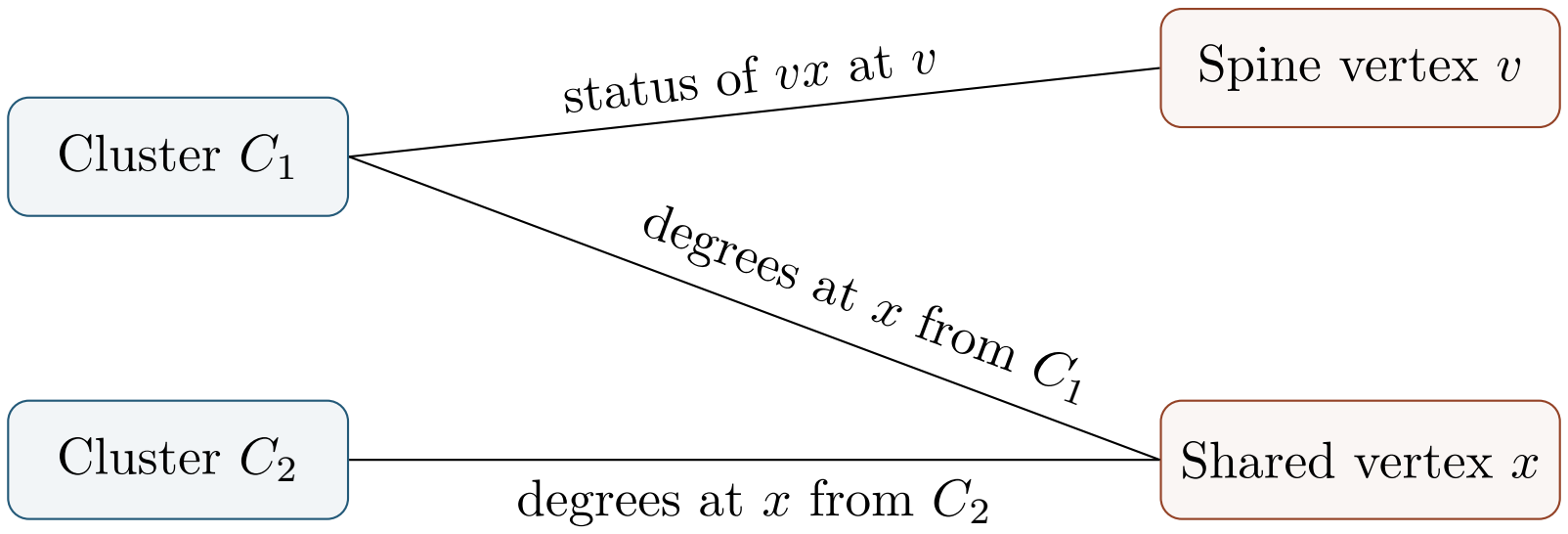

The \defn{items} are the local edges. Suppose the bags of the auxiliary decomposition have been grouped into connected \defn{clusters}; Section~\ref{sec:normal-bits} chooses the grouping. Every item belongs to the cluster of its owner bag. The network $\mathcal N_{\vG,\eta,\zeta}$ is bipartite. Its left nodes are the clusters. Its right nodes are \defn{checks}: one at every vertex of $S_u$, and one at every ordinary vertex that lies in $\bdry u$ or in bags of at least two clusters. The remaining ordinary vertices are checked inside their clusters. There are two kinds of wires.
\begin{description}[leftmargin=1.3em,itemsep=2pt]
\item[Spine wires.] For each edge $e\in E(J)$ and each end $v\in S_u$ of $e$, a wire joins the cluster of $e$ to the check at $v$. Its report says whether $e$ is unused (zero), incoming at $v$, or outgoing at $v$.
\item[Vertex wires.] For each ordinary vertex $x$ with a check and each cluster with a bag containing $x$, a wire joins that cluster to the check at $x$. Its report is the pair of in-degree and out-degree, each at most one, that the items of this cluster contribute at $x$; the pair $(0,0)$ is zero.
\end{description}
The tables are as follows.
\begin{itemize}
\item The check at $v\in S_u$ accepts, that is, has value one, if the number of incoming reports at $v$ plus $[(v,\mathrm{in})\in\eta]$ and the number of outgoing reports plus $[(v,\mathrm{out})\in\eta]$ are both zero or both one. Otherwise its value is zero.
\item The check at an ordinary vertex $x$ adds the reported pairs. It accepts if the sum is $\operatorname{req}(x)$ when $x\in\bdry u$, and if the sum is $(0,0)$ or $(1,1)$ otherwise.
\item For fixed reports on its wires, the table of a cluster is the sum of $\xlen^{|L'|}\xoff^{\off_J(L')}\xwt^{\operatorname{wt}(L')}$ over the oriented selections $L'$ of its items that contain its required edges and avoid its forbidden ones, agree with every report on its wires, are balanced at every ordinary vertex of its bags that has no check, and have every spine incidence of an edge outside $J$ in a slot of $\eta\setminus\zeta$.
\end{itemize}
Figure~\ref{fig:normal-leaf} follows the choice of one edge through the network.

\begin{lemma}[What the network computes]\label{lem:network}
For every grouping into clusters and all $\ell,j$, the sum
\[
 \sum_{\vG}\ \sum_{\eta:\,|\eta|\le q(\delta,\ell)}\ \sum_{\zeta\subseteq\eta}\ [\xlen^{\ell}\,\xoff^{|\eta|}\,\xwt^{j}]\ \val(\mathcal N_{\vG,\eta,\zeta})
\]
is the parity of the number of forests $L\in\mathcal L_u^J$ with $\delta_L=\delta$, $|L|=\ell$ and $\operatorname{wt}(L)=j$ that close $\Gamma$, contain $R^+$ and avoid $R^-$.
\end{lemma}

\begin{proof}
Consider an oriented selection of all items. If the items of some cluster contribute in- or out-degree more than one at an ordinary vertex, the selection violates condition (i) of Section~\ref{sec:warmup} and has no valid reports, so it contributes to neither side of the claim. Every other oriented selection determines exactly one report on every wire. Since every ordinary vertex without a check lies in bags of a single cluster, which owns all items at that vertex, $\val(\mathcal N_{\vG,\eta,\zeta})$ is the sum of $\xlen^{|L|}\xoff^{\off_J(L)}\xwt^{\operatorname{wt}(L)}$ over the oriented selections $(L,o)$, respecting $R^+$ and $R^-$, that satisfy condition (i) of Section~\ref{sec:warmup}, have every spine incidence outside $J$ in a slot of $\eta\setminus\zeta$, and pass the check at every $v\in S_u$.

Fix $\vG$ and $\eta$ and take the coefficient of $\xoff^{|\eta|}$. By Lemma~\ref{lem:slot-sieve}, applied with the spine incidences outside $J$ as incidences, the sum over $\zeta$ leaves modulo two the selections whose spine incidences outside $J$ occupy every slot of $\eta$ exactly once. For these, the quantities compared by the check at $v$ are the true in- and out-degree at $v$, so passing the checks means being balanced on $S_u$. Hence the selections left are those consistent with $\vG$ that occupy exactly the slots of $\eta$ outside $J$; in particular $\off_J(L)=|\eta|\le q(\delta,\ell)$. Conversely, every oriented selection consistent with $\vG$ and with $\off_J(L)\le q(\delta,\ell)$ arises for exactly one $\eta$. Lemma~\ref{lem:orientation} now gives the claim, since for $\delta_L=\delta$ and $|L|=\ell$ the condition $\off_J(L)\le q(\delta,\ell)$ is membership in $\mathcal L_u^J$.
\end{proof}

A cluster table is computed by the dynamic program of Lemma~\ref{lem:degree-dp} restricted to the bags of the cluster. A selected edge of $J$ must agree with its spine wires instead of being tested against slots, and a vertex with a vertex wire must end with the reported degrees. Let $T_{\rm cl}$ be the time to compute, for fixed reports, all coefficients of one cluster table. At a leaf $T_{\rm cl}=4^{O(w)}n^{O(1)}$.

\subsubsection{Evaluating the network within the time bound}\label{sec:normal-bits}

We evaluate one network at a time. The network $\mathcal N_{\vG,\eta,\zeta}$ has $O(k\Delta)$ wires, and contracting it at that size would lose the running time. The saving is that at most $2\ell$ reports are nonzero. We therefore choose the clusters, bound the number of wires and the scopes, and encode the nonzero reports by $O(k\log(2+\Delta))$ bits. These bits are the wires of a Boolean tensor network on $k^{1/8+o(1)}$ vertices, and this is the network to which Lemma~\ref{lem:interface} is applied. Let $\cl\coloneqq\lceil k^{7/8}\rceil$.

\paragraph{Marks.}
By copying bags we make the tree of the auxiliary decomposition binary and provide one copy for each item and one for each vertex of $\bdry u$. The copy of an edge $e\in E(J)$ receives one \defn{mark} for each end of $e$ in $S_u$, and the copy of a boundary vertex receives one mark. Thus the total number of marks is $\mu\le k\Delta+w$, and a bag carries at most $\mu_0\coloneqq2$ of them.

\begin{lemma}[Clusters]\label{lem:clusters}
Let a rooted binary tree decomposition with bags of size at most $w$ carry $\mu$ marks, at most $\mu_0$ per bag, and let $\cl\ge1$. In polynomial time its bags can be grouped into connected clusters such that
\begin{enumerate}[label=\textup{(\roman*)}]
\item every cluster carries at most $2\cl+\mu_0$ marks,
\item at most $\mu/\cl$ tree edges join different clusters, and
\item summing, over the vertices that occur in at least two clusters, the number of clusters in which they occur gives at most $2w\mu/\cl$.
\end{enumerate}
\end{lemma}

\begin{proof}
In postorder we detach the connected residual below a nonroot bag once it has at least $\cl$ marks. Each of its two residual children has fewer than $\cl$ marks. Every cluster, including the residual at the root, therefore has at most $2\cl+\mu_0$ marks. Each detached cluster has at least $\cl$ marks, so at most $\mu/\cl$ tree edges are cut. A vertex that occurs in $j\ge2$ clusters lies in both end bags of at least $j-1$ cut edges, by connectedness of its bags. Since $j\le2(j-1)$ and every cut edge has at most $w$ vertices in both its end bags, (iii) follows.
\end{proof}

\begin{lemma}[Wires and scopes]\label{lem:wires}
With the clusters of Lemma~\ref{lem:clusters}, and assuming $\mu_0\le w\Delta$, the network has $m=O(k\Delta)$ wires, and for $k$ large enough every node has scope $O(\cl)$. In every assignment of reports for which the product of the tables has a nonzero coefficient at $\xlen^{\ell}$, at most $2\ell$ wires carry a nonzero report.
\end{lemma}

\begin{proof}
There are at most $k\Delta$ spine wires. By Lemma~\ref{lem:clusters}(iii) the number of vertex wires at vertices occurring in at least two clusters is at most
\[
 2w\mu/\cl=O(k^{19/24}\Delta)\le k^{19/24+o(1)},
\]
and a boundary vertex occurring in only one cluster adds one wire. So $m=O(k\Delta)$. A cluster reads at most $2\cl+\mu_0$ spine wires by Lemma~\ref{lem:clusters}(i), and all vertex wires together number $o(\cl)$, as does $\mu_0\le w\Delta$. A check at a spine vertex reads at most $\Delta$ wires, and a check at an ordinary vertex reads one wire from each cluster containing it, of which there are at most $\mu/\cl+1$.

For the last statement, consider a selection that contributes to the coefficient. It has $\ell$ edges. A nonzero report on a spine wire identifies an end of a selected edge at a spine vertex. For a nonzero report on a vertex wire we choose a selected edge incidence at that vertex in the reporting cluster. These incidences are distinct because every edge belongs to one cluster and a cluster has only one vertex wire per vertex. This bound holds before the sum over $\zeta$.
\end{proof}

\begin{lemma}[Evaluation]\label{lem:evaluate}
Let $\mathcal N$ be a network as in Lemma~\ref{lem:wires}, with $M=O(k)$. For integers $0\le\ell\le k-1$, $0\le h\le2(k-1)$ and $0\le j\le(k-1)(M-1)$, the coefficient $[\xlen^{\ell}\xoff^{h}\xwt^{j}]\val(\mathcal N)\in\FF_2$ can be computed in time
\[
 2^{O(\cl+g^2\log k)}\cdot(1+T_{\rm cl})\cdot n^{O(1)}\cdot 2^{O(k\log(2+\Delta)/\sqrt{\log k})},
 \qquad\text{where } g=O(1+k\Delta/\cl)\le k^{1/8+o(1)} .
\]
\end{lemma}

\begin{proof}
\emph{Clusters and bins.} We keep one left node for each cluster $C$. By Lemma~\ref{lem:clusters}, at most $\mu/\cl$ tree edges separate clusters, so there are at most $1+\mu/\cl$ clusters. On the right we group whole checks into \emph{bins}. We close the current bin when its total scope reaches $\cl$. Each check has scope $O(\cl)$ by Lemma~\ref{lem:wires}, so each bin has scope $O(\cl)$. There are at most $1+m/\cl$ bins, since the sum of the scopes on the right is $m$. Let $g$ be the larger of the number of clusters and the number of bins. As $\mu\le k\Delta+w$ and $m=O(k\Delta)$, we have $g=O(1+k\Delta/\cl)$. For a cluster $C$ and a bin $D$, write $m_{CD}$ for the number of wires from $C$ to checks in $D$.

\emph{Guesses.} For each cluster $C$ we guess its three exponent totals and require that they sum over the clusters to $(\ell,h,j)$. For each pair $C,D$ we guess how many of its $m_{CD}$ wires carry a nonzero report. Denote this \emph{active count} by $\alpha_{CD}$. We require $0\le\alpha_{CD}\le m_{CD}$ and $\alpha\coloneqq\sum_{C,D}\alpha_{CD}\le2\ell$. Lemma~\ref{lem:wires} gives the latter bound because each active report accounts for a distinct selected edge end. There are at most $g^2$ pairs and at most $g$ exponent triples, each with polynomially many choices in $k$. Thus we try $2^{O((g+1)^2\log k)}$ guesses.

\emph{Encoding.} Fix $C,D$ and their active count. Both nodes use the same ordering of the $m_{CD}$ wires and hence the same lexicographic ordering of their $\alpha_{CD}$-element subsets. They share $\lceil\log_2\binom{m_{CD}}{\alpha_{CD}}\rceil$ bits specifying the rank of the active subset, starting at zero. In the induced wire order they share two more bits per active wire for its nonzero report. All other reports are zero. We reject unused ranks and symbol codes. Each assignment of reports with the guessed count has a unique code. When $\alpha_{CD}=0$, the pair uses no bits.

The total number $N_0$ of shared bits satisfies
\[
 N_0\le g^2+\sum_{C,D}\log_2\binom{m_{CD}}{\alpha_{CD}}+2\alpha
 \le g^2+\log_2\binom{m}{\alpha}+2\alpha
 =O\bigl(k\log(2+\Delta)\bigr).
\]
The first inequality allows one rounding bit per pair. The second holds because the union of the active subsets determines each subset. The last bound follows from $\alpha\le2k$, $m=O(k\Delta)$ and $\binom{m}{\alpha}\le(em/\alpha)^\alpha$ for $\alpha>0$. Each node reads $O(\cl+g)$ bits because it has original scope $O(\cl)$, and a pair with $m_{CD}$ wires contributes at most $3m_{CD}+1$ bits.

\emph{The Boolean network.} Fix the active counts and a triple $(\ell_C,h_C,j_C)$ for each cluster $C$, with $\sum_C(\ell_C,h_C,j_C)=(\ell,h,j)$. The network $\mathcal B$ has one left node per cluster and one right node per bin. Each of its $N_0$ wires carries one shared bit between the two nodes that read it. A node's table takes as input the bits on its incident wires and returns an element of $\FF_2$. Both ends decode the same reports on their original wires. If a subset rank or symbol code is invalid, the node returns zero.

For a left cluster $C$, let $x$ be an assignment to its incident bits and let $r_C(x)$ be its decoded reports. Write $f_C(r_C(x))$ for the polynomial table defined in Section~\ref{sec:network}. Its Boolean table is
\[
 A_C(x)\coloneqq
 [\xlen^{\ell_C}\xoff^{h_C}\xwt^{j_C}]\,f_C(r_C(x)).
\]
Thus $A_C(x)$ is the parity of the oriented selections of items owned in $C$ that agree with the reports and have the three guessed totals. They must also pass the internal vertex checks, respect the required and forbidden edges, and put every off-$J$ spine incidence in a slot of $\eta\setminus\zeta$. An even number of compatible selections gives value zero.

For a right bin $D$, the decoded reports supply the inputs to every vertex check in the bin. Its Boolean table is
\[
 A_D(x)\coloneqq
 \prod_{\text{checks }v\text{ in }D}
 [\text{the decoded reports pass the check at }v].
\]
The checks are those of Section~\ref{sec:network}. In particular, a spine check adds the incidences prescribed by $\eta$ to its incoming and outgoing reports, and an ordinary boundary check tests its prescribed requirement. Therefore $A_D(x)=1$ exactly when all the checks in $D$ pass. These definitions also apply to a node of empty scope, whose table consists of one scalar.

\emph{Computing the local tables.} For one input $x$, a right bin decodes the reports, adds the incoming and outgoing contributions at each of its vertices, and tests the required sums. This takes polynomial time. For a left cluster, we use Lemma~\ref{lem:degree-dp} on its auxiliary bags with the decoded reports fixed. At a leaf of the main decomposition, its items are local edges. At each auxiliary bag the state records a partial in-degree and out-degree in $\{0,1\}$ for every bag vertex, giving $4^{O(w)}$ degree states. It also records the length, off-$J$ incidence count, and weight. Their ranges are polynomial in $k$. Each edge is processed at its owner, and the reports prescribe the contributions to checked vertices. The remaining vertex conditions are enforced inside the cluster. Consequently, one input at a left node takes $T_{\rm cl}=4^{O(w)}n^{O(1)}=2^{O(k^{2/3})}n^{O(1)}$ time at a leaf.

Every node reads $O(\cl+g)$ bits, so its Boolean table has at most $2^{O(\cl+g)}$ entries. Tabulating all inputs at all nodes takes $2^{O(\cl+g)}(1+T_{\rm cl})n^{O(1)}$ time. At a leaf this is $2^{O(k^{7/8})}n^{O(1)}$. For the general statement of the lemma we retain the parameter $T_{\rm cl}$, which also accounts for processing child options at an internal node. The resulting Boolean network has description length $L=2^{O(\cl+g)}$.

\emph{Contraction.} By uniqueness of the code, $Z(\mathcal B)$ is the parity of the report assignments with the guessed active counts for which every local value is one. For fixed reports, summing over all splits of $(\ell,h,j)$ among the clusters gives the desired coefficient of the product of their tables, multiplied by the check values. Each report assignment determines its active counts, so summing the contractions over all guesses gives the required coefficient. Let $N$ be a sufficiently large constant multiple of $\max\{N_0,k\}$. There are at most $N$ wires and at most $2g\le N$ vertices. Each node reads $O(\cl+g)=O(k^{7/8})$ bits, hence at most $\lceil N^{9/10}\rceil$ bits. Lemma~\ref{lem:interface} computes $Z(\mathcal B)$ in time $(N+L)^{O(1)}2^{O(N/\sqrt{\log N})}$. Since $k\le N=O(k\log(2+\Delta))$, the contraction exponent is $O(k\log(2+\Delta)/\sqrt{\log k})$.
\end{proof}

\subsubsection{The search at a leaf}

\begin{lemma}\label{lem:normal-leaf}
Let $u$ be a leaf, $(\delta,\ell,\Gamma)$ a query, $J\in\mathcal J_u$, and $T\ge1$. A randomized algorithm running in time
\[
 2^{O(k\log\log k/(\log k)^{1/4})}n^{O(1)}\,T
\]
returns either $\bot$ or a forest in $\mathcal L_u^J$ with degrees $\delta$ and length $\ell$ that closes $\Gamma$. With probability at least $1-(|E(H_u)|+1)\cdot64^{-T}$ its output is $\First_u(\delta,\ell,\Gamma;\mathcal L_u^J)$.
\end{lemma}

\begin{proof}
The algorithm is that of Proposition~\ref{prop:warmup}, with the sum of Lemma~\ref{lem:network} in place of the sum of Lemma~\ref{lem:warmup-count}. Weights, the feasibility test, Lemma~\ref{lem:isolation} and Lemma~\ref{lem:recovery} are used as before, now for the family of forests in $\mathcal L_u^J$ with degrees $\delta$ and length $\ell$ that close $\Gamma$. Each test uses fresh random weights. Restrictions on edges are imposed at the owner, and both orientations of a required edge remain available. Before returning a forest we check directly that it has degrees $\delta$ and length $\ell$, closes $\Gamma$, and satisfies $\off_J(L)\le q(\delta,\ell)$.

It remains to bound the time of one feasibility test. There are at most $2^w$ orientations $\vG$ and $O(k^2)$ weights $j$. For sufficiently large $k$ we have $b\ge4$ and $w\le k/b$, so $q(\delta,\ell)\le 3k/b$. Let $q_0\coloneqq\lfloor 4k/b\rfloor$. Then $q(\delta,\ell)\le q_0\le k$ and $q_0\ge2k/b$. Since $\binom{2k}{i}$ is nondecreasing for $0\le i\le k$, the number of pairs $(\eta,\zeta)$ is at most $(q_0+1)2^{q_0}\binom{2k}{q_0}$. Also $\binom{2k}{q_0}\le(2ek/q_0)^{q_0}\le(eb)^{q_0}$. This is $2^{O((k/b)\log(b+2))}$. Each network is evaluated by Lemma~\ref{lem:evaluate} with $T_{\rm cl}=4^{O(w)}n^{O(1)}$ and $\log(2+\Delta)=O(b\log(b+2))$, in time
\[
 2^{O(k^{7/8}+k^{1/4+o(1)})}\cdot n^{O(1)}\cdot 2^{O(kb\log(b+2)/\sqrt{\log k})} .
\]
With $b=\lceil(\log_2k)^{1/4}\rceil$ all exponents are $O(k\log\log k/(\log k)^{1/4})$.
\end{proof}

\subsection{A general node}\label{sec:normal-internal}

We now assume that every child of $u$ has filled its witness table. An available forest has the form
\[
 L=L_0\cup\bigcup_{c\in\ch(u)}L_c,
 \qquad L_0\subseteq\Eloc u,\quad L_c\in\Opt_c.
\]
The edge sets of the items are disjoint by \ref{D:edges}. Two children can share vertices only in their adhesions, which lie in $\beta(u)$. We use the filters $\mathcal L_u^J$ and the queries from the leaf algorithm. The additional task is to process a stored child forest as one item of a cluster.

\paragraph{Owner bags and the network.}
An item is a local edge or a child. Selecting a child $c$ means choosing exactly one option $L_c\in\Opt_c$, including the empty option. We assign $c$ to an auxiliary bag containing $\bdry c\setminus S_u$. Such a bag exists because $\sigma(c)\setminus V(P_u)$ is a clique in $\torso(u)-V(P_u)$ and hence is contained in a bag of its tree decomposition. The remaining vertices of $\bdry c\setminus S_u$ belong to $\bdry u$, which we added to every auxiliary bag. A vertex of $S_u$ in $H_c$ belongs to $\sigma(c)$ by connectedness of its bags in $(\cT,\beta)$.

The left network nodes are still clusters, and each child is processed in the cluster containing its owner bag. Several children may have the same owner bag or belong to the same cluster. The right nodes are the vertex checks, subsequently grouped into bins. For $e\in E(J)\cap E(H_c)$ and an end $v\in S_u$, the spine wire for $(e,v)$ joins the child's cluster to the check at $v$. At an ordinary shared vertex, the cluster reports the combined degrees contributed by all its items. Thus each child edge is processed only through its child option.

\paragraph{Reading a child option.}
At its owner bag, the local computation considers each stored forest $L_c$ and the two orientations of each of its path components. We use its actual edges to determine all spine reports, all spine incidences outside $J$, and the degree contributions on $\bdry c\setminus S_u$. The length contribution is $|L_c|$. Every used vertex in the child outside its boundary already has one incoming and one outgoing edge, and it meets no other item.

For isolation, we give each local edge and each nonempty option of each child an independent uniform weight in $\{0,\ldots,M-1\}$, with $M$ as in Section~\ref{sec:warmup}. The empty option has weight zero. An available forest with $\ell$ edges selects at most $\ell$ of these identifiers. Its restrictions to the child edge sets determine its options uniquely, so distinct available forests determine distinct sets of identifiers. Lemma~\ref{lem:isolation} applies with $\nu=\ell$. The weight of an option is independent of its orientation.

\paragraph{Computing one cluster-table entry.}
Fix the reports on the wires incident to a cluster $C$, as well as $\vG,\eta,\zeta,R^+,R^-$. The local dynamic program uses the auxiliary bags in $C$. At a current bag $B$, its state consists of
\[
 (\mathbf d^-,\mathbf d^+,a,h,j),
 \qquad \mathbf d^-,\mathbf d^+\colon B\to\{0,1\}.
\]
The functions record the partial incoming and outgoing degrees contributed by processed items. The counters $a,h,j$ record the number of selected edges, the number of spine incidences outside $J$, and the isolation weight, respectively. The table stores the parity of the processed choices with these data. We truncate the counters at $k-1$, $2(k-1)$, and $(k-1)(M-1)$, as in Lemma~\ref{lem:degree-dp}.

Local edges are processed as at a leaf. At the owner of a child $c$, we scan its options and their orientations. An oriented option is eligible only if it contains $R^+\cap E(H_c)$, avoids $R^-\cap E(H_c)$, agrees with its prescribed spine reports, and puts every spine incidence outside $J$ in $\eta\setminus\zeta$. An eligible option adds its ordinary degrees and its three counter contributions to the current state. We discard a transition that makes an incoming or outgoing degree exceed one or a counter exceed its range. Counts of transitions to the same state are added modulo two. Children owned at the same bag are processed one at a time. At joins, partial degrees and counters add, as in Lemma~\ref{lem:degree-dp}.

When an ordinary vertex leaves the local decomposition, every item of $C$ that can meet it has been processed. We check its accumulated degrees against its fixed vertex report, if it has one, and otherwise require $(0,0)$ or $(1,1)$. At the root of the cluster we check any remaining vertices in the same way. The owner property and connectedness of the bags justify these checks. The resulting coefficient is exactly the cluster-table value defined in Section~\ref{sec:network}.

No connectivity partition occurs in this local state. It counts oriented selections that may contain cycles. Once we combine the clusters and sum over $\vG,\eta,\zeta$, Lemmas~\ref{lem:slot-sieve} and~\ref{lem:orientation} retain the required forests modulo two. The orientation argument still applies because every consistently oriented union restricts to one of the two orientations of each child path, and conversely. The inside partition $\pi$ is computed from a recovered forest and is part of its index in the witness table.

A child has at most $k3^w(w+1)^w$ options, and each option has at most $w/2$ path components. There are $4^w$ degree states and polynomially many counter values. Processing one child scans at most $k3^w(w+1)^w2^{w/2}$ oriented options per state. The number of children and auxiliary bags contributes a polynomial factor in $n$. Consequently,
\[
 T_{\rm cl}\le 2^{O(w\log(w+2))}n^{O(1)}
 =2^{O(k^{2/3}\log k)}n^{O(1)}.
\]
In particular, this computation does not enumerate a Cartesian product of the child tables.

\paragraph{Wires, scopes, and shared bits.}
The bag copy owning a child $c$ receives one mark for every pair $(e,v)$ with $e\in E(J)\cap E(H_c)$ and $v\in S_u$ an end of $e$. Such vertices belong to $\bdry c$, so a child item receives at most $w\Delta$ marks. We use $\mu_0\coloneqq\max\{2,w\Delta\}$. Each edge has exactly one item, and hence these marks do not duplicate the spine incidences counted at a leaf. The total remains $\mu\le k\Delta+w$.

Lemma~\ref{lem:clusters} gives at most $2\cl+\mu_0$ spine wires at each cluster. Across the entire network the ordinary vertex wires number at most $2w\mu/\cl+w=O(k^{19/24}\Delta+w)$. This is $o(\cl)$, and $\mu_0=o(\cl)$ as well. Therefore every cluster has scope $O(\cl)$, while the total number of report wires is $m=O(k\Delta)$. The same bounds on right checks apply as at a leaf.

Every selection contributing at length $\ell$ uses exactly $\ell$ original edges, including the edges in the child options. A nonzero spine report identifies a selected edge end. A nonzero ordinary report uses a selected edge end at that ordinary vertex in its reporting cluster. These choices can be made disjoint, so at most $2\ell$ reports are active. Lemma~\ref{lem:evaluate} therefore applies with the same right bins and unique rank codes. With $g=O(1+k\Delta/\cl)$, the Boolean network has $O(k\log(2+\Delta))$ shared bits and each node reads $O(\cl+g)$ bits.

The local-table construction time is $2^{O(\cl+g)}(1+T_{\rm cl})n^{O(1)}=2^{O(k^{7/8})}n^{O(1)}$. The active-count and exponent guesses contribute $2^{O((g+1)^2\log k)}$. Including contraction, one fixed choice of $J,\vG,\eta,\zeta$ and target exponents can be evaluated within
\[
 2^{O\!\left(k^{7/8}+
       k\log(2+\Delta)/\sqrt{\log k}\right)}n^{O(1)}.
\]
The orientation and slot sums have the same ranges as in Lemma~\ref{lem:normal-leaf}, so the full feasibility test has that lemma's running-time bound.

\paragraph{Recovering and storing a forest.}
We use Lemma~\ref{lem:recovery} in the fixed order on $E(H_u)$ inherited from $E(G)$. Starting with $R^+=R^-=\varnothing$, we first test feasibility and return $\bot$ if the test answers no. Otherwise, at each subsequent edge $e$, we test feasibility with $e$ also forbidden. A successful test puts $e$ in $R^-$, and an unsuccessful test puts it in $R^+$. For an edge in a child host, these restrictions are implemented by filtering that child's options at its owner bag. The restrictions only remove choices, so they preserve all size bounds.

Each feasibility decision repeats the parity test $T$ times with fresh weights. Conditional on the previous decisions and the stored child tables, an incorrect answer has probability at most $64^{-T}$. If all $|E(H_u)|+1$ decisions are correct, recovery returns the earliest available forest in the filter with the prescribed degrees and length that closes $\Gamma$. We check the recovered edge set directly, including its availability, its membership in $\mathcal L_u^J$, and whether it closes $\Gamma$. An invalid set is rejected. For a valid forest $L$ we compute its actual partition $\pi_L$ and store it at $\Wit_u[\delta_L,\pi_L,|L|]$, retaining the earlier forest if this entry was already marked.

\begin{lemma}\label{lem:normal-internal}
Let $u$ be any node whose children have filled their tables, and let $(\delta,\ell,\Gamma)$, $J\in\mathcal J_u$ and $T$ be as in Lemma~\ref{lem:normal-leaf}. Within the time bound of that lemma, a randomized algorithm returns either $\bot$ or a forest in $\mathcal L_u^J$ with degrees $\delta$ and length $\ell$ that closes $\Gamma$, and with probability at least $1-(|E(H_u)|+1)\cdot64^{-T}$ its output is $\First_u(\delta,\ell,\Gamma;\mathcal L_u^J)$.
\end{lemma}

\begin{lemma}\label{lem:normal-induction}
Suppose that at every node the list $\mathcal J_u$ has the property of Theorem~\ref{thm:sparsifier} and every value of\/ $\First_u$ is computed correctly. Then every marked entry of every table contains a boundary forest with its index. If $\Pst$ exists, then $\Wit_u[\idx(\Lst u)]=\Lst u$ for every node $u$.
\end{lemma}

\begin{proof}
Every marked entry contains a directly checked forest with its stated index, proving the first assertion. For the second we use induction from the leaves to the root. Fix a node $u$ and assume the claim for its children. Choosing $\Lst c$ at every child and the local edges of $\Pst$ makes $\Lst u$ available. At a leaf this statement requires only the local edges. If $\Lst u$ is empty, it is stored at the zero index.

Suppose $\Lst u$ is nonempty. The sparsifier guarantee and Lemma~\ref{lem:budget} give a $J\in\mathcal J_u$ with $\Lst u\in\mathcal L_u^J$. The algorithm enumerates the query $(\delta_{\Lst u},|\Lst u|,\Gamma_u^\star)$, although it does not know which query this is. The forest $\Lst u$ is feasible for that query and filter. If its search returned an earlier forest $L$, Lemma~\ref{lem:exchange}(b) would allow us to replace $\Lst u$ by $L$ in $\Pst$, obtaining an earlier $s$-$t$ path on $k$ vertices. Thus the correct search returns $\Lst u$ and stores it under its actual inside partition. By Lemma~\ref{lem:exchange}(c), no forest at the same index can be earlier, so the rule retaining the earliest forest keeps $\Lst u$ in that entry.
\end{proof}

\subsection{Proof of Theorem~\ref{thm:normal-kpath}}\label{sec:proof-main}

\begin{proof}
If $k>n$, we return no. Otherwise we apply Lemma~\ref{lem:decomposition} in each connected component. If no path is returned directly, we fill the witness tables for each pair of terminals $s,t$ in the component, from the leaves to the root, with the filters $\mathcal L_u^J$, $J\in\mathcal J_u$. At the root we read the entry $\tau_r$ of Observation~\ref{obs:root}. By Lemma~\ref{lem:normal-induction} and Observation~\ref{obs:root}, on the success events this entry is marked, and holds $\Pst$, exactly when an $s$-$t$ path on $k$ vertices exists. The path returned at the root is checked directly.

\emph{Time.} Table~\ref{tab:exponents} lists the contributions. We use $b=\lceil(\log_2k)^{1/4}\rceil$, $r=\lceil k/b^6\rceil$, $w=O(k^{2/3})$, and $\log(2+\Delta)=O(b\log(b+2))$. Constructing a sparsifier list takes $2^{O(k/b+b\log k)}n^{O(1)}$ time, and the list has at most $2^{O(br\log(b+2))}$ members. There are $2^{O(w\log(w+2)+\log k)}$ queries at each node. Lemmas~\ref{lem:normal-leaf} and~\ref{lem:normal-internal} bound each search, including the slot choices, local tables, coefficient guesses, contraction, and edge-by-edge recovery.

For completeness, the exponent obtained by combining these bounds, apart from polynomial factors, is at most a constant multiple of
\[
 \frac{k}{b}+b\log k+br\log(b+2)
 +w\log(w+2)+\frac{k}{b}\log(b+2)
 +k^{7/8}+\frac{kb\log(b+2)}{\sqrt{\log k}}.
\]
Here $br\le k/b^5+b$. At the chosen value of $b$, the displayed sum is $O(k\log\log k/(\log k)^{1/4})$. The nodes, terminal pairs, and recovery steps contribute polynomial factors in $n$. Each child table is computed once and reused in its parent's searches. The repetitions specified below contribute a polynomial factor in $k+\log(n+2)$, which is absorbed in $n^{O(1)}$ after rejecting $k>n$. The finitely many small values of $k$ excluded by the asymptotic estimates are handled by a fixed-parameter exhaustive search and absorbed in the constants. The total running time is therefore $2^{O(k\log\log k/(\log k)^{1/4})}n^{O(1)}$.

\emph{Probability.} Let $N_{\rm list}\ge1$ be a deterministic upper bound on the number of node and terminal-pair combinations for which we construct a sparsifier list. This bound is polynomial in $n$. At each such combination we take the union of
\[
 R\coloneqq\max\left\{1,
   \left\lceil\frac{\log_2(6N_{\rm list})}{k}\right\rceil\right\}
\]
independent lists, all using the fixed edge order. All $R$ lists fail to preserve the required canonical excursions with probability at most $2^{-kR}\le1/(6N_{\rm list})$. A union bound makes the probability of any such failure at most $1/6$.

Let $D\ge1$ be a deterministic upper bound on the total number of feasibility decisions, including all recovery steps and repeated lists. The preceding bounds give $D\le n^{O(1)}2^{O(k)}$. We use $T\coloneqq\lceil\log_{64}(6D)\rceil$ independent trials per decision. Conditional on any preceding history, the current child tables and restrictions define a fixed family, and fresh weights give an error probability at most $64^{-T}\le1/(6D)$. The union bound therefore applies also to the adaptive recovery queries and bounds the probability of any incorrect decision by $1/6$. With probability at least $2/3$, both success events hold. Lemma~\ref{lem:normal-induction} then supplies $\Pst$ at the root whenever it exists. Every returned path is checked directly, so the algorithm never returns an invalid witness.
\end{proof}

\begin{table}[htbp]
\centering\small
\renewcommand{\arraystretch}{1.15}
\begin{tabular}{@{}lll@{}}
\toprule
Step & Exponent & Source\\
\midrule
Constructing the lists $\mathcal J_u$ & $O(k/b+b\log k)$ & Theorem~\ref{thm:sparsifier}\\
Choosing $J\in\mathcal J_u$ & $O(br\log(b+2))$, where $br\le k/b^5+b$ & Theorem~\ref{thm:sparsifier}\\
Queries $(\delta,\ell,\Gamma)$ and orientations $\vG$ & $O(k^{2/3}\log k)$ & $w=O(k^{2/3})$\\
Slots $(\eta,\zeta)$ & $O((k/b)\log(b+2))$ & Lemmas~\ref{lem:budget},~\ref{lem:normal-leaf}\\
Local tables and active counts & $O(k^{7/8})$ & Lemma~\ref{lem:evaluate}\\
Cluster tables, including child options & $O(k^{2/3}\log k)$ & Section~\ref{sec:normal-internal}\\
Contraction with $N=O(kb\log(b+2))$ bits & $O(kb\log(b+2)/\sqrt{\log k})$ & Lemmas~\ref{lem:interface},~\ref{lem:evaluate}\\
Isolation, recovery, repetitions & $O(\log n+\log k)$ & Lemmas~\ref{lem:isolation},~\ref{lem:recovery}\\
\midrule
Total at $b=\lceil(\log_2k)^{1/4}\rceil$ & $O(k\log\log k/(\log k)^{1/4})$, times $n^{O(1)}$ & \\
\bottomrule
\end{tabular}
\caption{Exponents of the running time of Theorem~\ref{thm:normal-kpath}. The slot and counting rows are the two that determine the bound.}
\label{tab:exponents}
\end{table}

\section{Cycles of length at least \texorpdfstring{$k$}{k}}\label{sec:long-cycles}
We measure the length of a simple cycle by its number of edges. Fix $k\ge64$. We work in each connected component separately and discard components with fewer than $k$ vertices. The algorithm of Section~\ref{sec:algorithm} already lets us prescribe the endpoints and the exact length of a path once a decomposition is available. We need a decomposition algorithm whose early return also answers the cycle problem.

\subsection{A bounded witness and a cyclic spine}

\begin{lemma}\label{lem:cycle-window}
Let $T$ be a spanning tree of a connected undirected graph $G$. If $G$ has a cycle of length at least $k$, then either a fundamental cycle of $T$ has length at least $k$, or $G$ has a cycle of length between $k$ and $2k-4$, inclusive.
\end{lemma}
\begin{proof}
Gabow and Nie~\cite{gn} give the bounded-witness argument for long cycles. Fomin and Golovach~\cite[Theorem~4.5]{fgcycles} state the DFS version. Suppose all fundamental cycles have length less than $k$. Among cycles of length at least $k$, choose $C$ minimizing the number of edges outside $T$. Suppose $|E(C)|\ge 2k-3$. Let $uv$ be an edge of $C$ outside $T$. We consider the tree path between its ends. This tree path has an edge outside $C$, since otherwise it would equal $C-uv$ and $C$ would be fundamental. Between consecutive contacts with $C$ the tree path therefore has a subpath $Q$ with distinct ends on $C$, interior disjoint from $C$, and all edges outside $C$. A chord is allowed.

The longer of the two paths on $C$ between the ends of $Q$ has at least $\lceil(2k-3)/2\rceil=k-1$ edges. Joining it to $Q$ produces a simple cycle of length at least $k$. The discarded path on $C$ contains an edge outside $T$. Otherwise it and $Q$ would be distinct tree paths with the same ends. Since every edge of $Q$ lies in $T$, the new cycle has fewer edges outside $T$, contradicting the choice of $C$.
\end{proof}

\begin{lemma}\label{lem:cycle-decomp}
Let $G$ be a connected undirected graph and $k\ge64$. In polynomial time one can find a simple cycle of length at least $k$, or construct a tree decomposition of $G$ with the objects \ref{D:adhesion}--\ref{D:thin} of Lemma~\ref{lem:decomposition}.
\end{lemma}
\begin{proof}
We run the recursion of Section~\ref{sec:dec-proof} and change only how a call on $(H,W)$ with at least one edge obtains its settled frame. Lemmas~\ref{lem:improve} and~\ref{lem:pieces} and Corollary~\ref{cor:settle} are used as stated.

\emph{A balancing cycle.} Let $T$ be a DFS tree of $H$ and let $z$ be a centroid for weight one on $W$ and zero elsewhere. Thus each component of $T-z$ contains at most $|W|/2$ vertices of $W$. Let $T_z$ denote the subtree below $z$, including $z$, and let $B_z$ consist of $z$ and every strict ancestor with a neighbor in $T_z$. Removing $B_z$ balances $W$ in $H$. Indeed, distinct child subtrees of $z$ have no edges between them, and any edge from such a subtree to the ancestor side has its upper end in $B_z$.

If $|B_z|\le2$, we take a path $P$ on two vertices containing $B_z$. For a nonroot $z$, its parent belongs to $B_z$. At the root we may take any incident tree edge. The frame $(P,\varnothing)$ balances $W$, and it is settled, because $A_B\coloneqq V(P)$ and $X_B\coloneqq\varnothing$ form a cover of every block.

Otherwise let $x$ be the highest strict ancestor in $B_z$ and let $y\in V(T_z)$ be its neighbor. The tree path from $x$ to $y$ contains $B_z$, and $x$ is strictly above the parent of $z$. Thus the tree path and $xy$ form a simple cycle $P^\circ$ whose vertices balance $W$.

\emph{Keeping a cycle through every replacement.} We apply Corollary~\ref{cor:settle} to the frame $(P^\circ,\varnothing)$ with the cycle $P^\circ$ as its spine. If it returns a cycle on at least $k$ vertices, the algorithm returns that cycle. Otherwise we obtain a settled frame $(P^\circ,D)$ that balances $W$, with $P^\circ$ a cycle on fewer than $k$ vertices and $|D|\le4\lam$. We take $P$ to be $P^\circ$ with one edge omitted. The omitted edge stays in $H$. Since $V(P)=V(P^\circ)$, and since being settled and balancing $W$ depend only on $V(P)$ and $D$, the frame $(P,D)$ is settled and balances $W$.

\emph{The rest of the call.} In both cases $(P,D)$ is a settled frame that balances $W$, in which $P$ is a path with at least one edge and fewer than $k$ vertices, and $|D|\le4\lam$. This is all that the proof in Section~\ref{sec:dec-proof} uses after its first step. We form the child hosts by Lemma~\ref{lem:pieces}, use this same cycle rule in every child call, return any cycle found by a child, and otherwise assemble the node as before. Each call on a graph with an edge keeps an edge of its own spine, giving the same polynomial bound on the recursion.
\end{proof}

\subsection{Closing a path at the root}

\begin{proof}[Proof of Theorem~\ref{thm:normal-longcycle}]
We inspect the fundamental cycles of a DFS spanning tree in each component, returning any of length at least $k$. We then apply Lemma~\ref{lem:cycle-decomp}. Its first outcome is already a witness. In the second outcome we keep this one decomposition for all queries in the component.

For each edge $uv$ and each $k\le k'\le\min\{2k-4,n\}$ we use $u,v$ as the terminals and $k'$ as the target number of path vertices in Section~\ref{sec:algorithm}. The spine in each decomposition bag has fewer than $k\le k'$ vertices, and the adhesion and remaining torso width are $O(k^{2/3})=O(k'^{2/3})$. The results of Section~\ref{sec:algorithm} apply to these hosts and this target. At the root $r$ we seek the witness entry
\[
 \Wit_r[(\delta,\{\{u,v\}\},k'-1)],
 \qquad \delta(u)=\delta(v)=1 .
\]
A simple $u$-$v$ path on $k'\ge3$ vertices cannot use $uv$, since $u$ and $v$ occur only at its two ends. Adding $uv$ therefore gives a simple cycle of length exactly $k'$. Conversely, removing any edge of a cycle of length $k'$ supplies a path feasible for the corresponding query. The canonical path for that query may be different, but has the same endpoints and length, so it closes as well.

If a qualifying cycle exists and the algorithm reaches the queries, Lemma~\ref{lem:cycle-window} ensures at least one feasible query. The witness guarantee of Section~\ref{sec:proof-main} for this one query suffices for success probability $2/3$. There are at most $k|E(G)|$ queries and each target is at most $2k-4$. Substitution in the bound of Theorem~\ref{thm:normal-kpath} proves the running time.
\end{proof}

% \paragraph{A cycle of exactly $k$ edges.}
% On a supplied decomposition with the properties of Lemma~\ref{lem:decomposition}, the same edge queries with $k'=k$ decide the exact-length question with the same one-sided guarantee. The obstacle on arbitrary graphs is the first outcome of Lemma~\ref{lem:cycle-decomp}. For example, $C_{k+1}$ has a cycle longer than $k$ and no cycle of length $k$. The same returned cycle can occur in a graph with a $k$-cycle as well, for instance when a $k$-cycle is attached at one of its vertices.

% \begin{proof}[Proof of Corollary~\ref{cor:normal-bounded-exactcycle}]
% Let $\hat k\coloneqq\lfloor ck\rfloor+1$. For each edge $uv$, we attach at $u$ a pendant path of $\hat k-k$ edges, ending at a new terminal $s$. Its edges are bridges. Every cycle of the augmented graph still belongs to the original graph and hence has length less than $\hat k$. Lemma~\ref{lem:cycle-decomp} with threshold $\hat k$ must therefore supply a decomposition. On it we run Section~\ref{sec:algorithm} with terminals $s,v$ and target $\hat k$ vertices. Every such path begins with the full pendant path. Removing those $\hat k-k$ edges leaves a $u$-$v$ path on exactly $k$ vertices, which closes with $uv$. Conversely any $k$-cycle through $uv$ gives the required $s$-$v$ path. We check the recovered cycle and use the success guarantee for any one feasible edge. Since $\hat k=O_c(k)$, the polynomial number of augmented instances gives the stated bound.
% \end{proof}

\section{Hardness of Directed \texorpdfstring{$k$}{k}-Path}\label{sec:hardness}
% Hardness of Directed k-Path, taken from k-Path/hardness.tex.
% Theorem~\ref{thm:main} is stated in 1_Introduction_AI.tex and restated here before its proof.
% That file also defines \FPT, \Wone, \dpath, \mcclique and \MainThmStatement, so it has to be included first.
% To include this section, add to main.tex:
%
%   \section{Hardness of Directed \texorpdfstring{$k$}{k}-Path}\label{sec:hardness}
%   \input{7_Hardness}

\newcommand{\bits}{\{0,1\}}

In this section, we prove Theorem~\ref{thm:main}. Since \dpath{} can be solved in time \(2^{O(k)}n^{O(1)}\) by color coding~\cite{AlonYusterZwick1995}, this is tight up to the constant in the exponent.

Digraphs have no loops and no parallel arcs, but may contain both arcs \(uv\) and \(vu\). For a digraph \(D\) we write \(V(D)\) and \(E(D)\) for its vertex and arc sets. A \emph{path} in a digraph is always a directed path with no repeated vertices, and \(|P|\) denotes the number of vertices of a path \(P\).

We consider the following two problems.

\begin{tcolorbox}[colback=gray!5!white,colframe=gray!75!black]
    \mcclique{} \hfill \textbf{Parameter:} \(k\)
    \vspace{0.2cm} \\
    \textbf{Input:} A graph \(G\), a positive integer \(k\), and a partition \((V_1,\ldots,V_k)\) of \(V(G)\)
    \vspace{0.1cm} \\
    \textbf{Question:} Does \(G\) contain a clique with exactly one vertex in each \(V_i\)?
\end{tcolorbox}

\begin{tcolorbox}[colback=gray!5!white,colframe=gray!75!black]
    \dpath{} \hfill \textbf{Parameter:} \(k\)
    \vspace{0.2cm} \\
    \textbf{Input:} A digraph \(D\) and a positive integer \(k\)
    \vspace{0.1cm} \\
    \textbf{Question:} Does \(D\) contain a \(k\)-path?
\end{tcolorbox}

We call a clique with exactly one vertex in each \(V_i\) a \emph{multicolored clique}. We may assume that every \(V_i\) is nonempty, since otherwise the answer is trivially no; in particular, \(k\le n\).

We show Theorem~\ref{thm:main} via a reduction from \mcclique{} with the following properties.

\newcommand{\ReductionThmStatement}{%
    There is a polynomial-time algorithm that, given an instance \((G,k,(V_1,\ldots,V_k))\) of \mcclique{} where \(G\) has \(n\) vertices, outputs a digraph \(D\) and the integer
    \[
        k'\ \ =\ \ k(k+1)(5b+1),
        \qquad\text{where}\quad b\ =\ \max\{1,\lceil\log n\rceil\},
    \]
    with the following properties.
    \begin{enumerate}[label=(\roman*)]
        \item Every path in \(D\) has at most \(k'\) vertices.
        \item \(D\) contains a \(k'\)-path if and only if \(G\) contains a multicolored clique.
        \item \(|V(D)|=O(k^2n)\) and \(|E(D)|=O(k^2n^2)\).
    \end{enumerate}%
}

\begin{theorem}\label{thm:reduction}
    \ReductionThmStatement
\end{theorem}

\medskip
% TODO: The overview probably needs work
\noindent\textbf{Overview.} Let \(E_{i,j}\) be the set of edges between \(V_i\) and \(V_j\). A \(k'\)-path in \(D\) visits the pairs \((i,j)\) with \(1\le i\le j\le k\) one by one. To pass through the pair \((i,j)\), it walks down a binary tree of depth \(b\) to a leaf that represents a vertex \(x\in V_i\), takes an arc that represents an edge \(xy\in E_{i,j}\), and walks up a second binary tree from a leaf that represents a vertex \(y\in V_j\). For \(i=j\), the only arcs join \(x\) to \(x\), so this pass checks that two selections of a vertex of \(V_i\) agree. Every class \(V_i\) is selected several times, each time in a different copy of its binary tree, and the main ingredient is a \emph{consistency gadget} that glues consecutive copies so that root-to-leaf paths in consecutive copies are vertex-disjoint exactly when they select the same leaf.

To force the path to walk every copy from root to leaf, we choose \(k'\) to be the largest number of vertices of any path in \(D\). A path gains nothing by switching between glued copies, since glued arcs are traversed in opposite directions, so it collects at most \(5b+1\) vertices each time it enters a consistency gadget. Moreover, a path can enter a left gadget or leave a right gadget only through a root, so altogether it makes at most one visit per copy. Hence a \(k'\)-path must walk every copy from root to leaf exactly once.

\subsection{The consistency gadget}\label{subsec:gadget}

Throughout this subsection, \(b\ge1\) and \(d\ge1\) are integers. All strings are binary, and we think of strings of length at most \(b\) as the nodes of the complete binary tree of depth \(b\): the empty string is the root, and \(w0\) and \(w1\) are the two children of \(w\). For a string \(x\in\bits^b\) and \(\ell\in[b]\), we write \(x[1..\ell]\) for the prefix of \(x\) of length \(\ell\); thus \(x[1..1],\ldots,x[1..b]\) are the nodes on the path from the root to the leaf \(x\). For a nonempty string \(w\), we write \(\overline w\) for the \emph{sibling} of \(w\), that is, the string obtained from \(w\) by flipping its last bit.

\medskip
\noindent\textbf{One copy of the tree.} The gadget consists of \(d\) copies of a subdivided and oriented binary tree, indexed by \(a\in[d]\). Copy \(a\) is the complete binary tree of depth \(b\), with every edge subdivided by four new vertices and directed away from the root. 
% The four internal vertices of an edge form two arcs, which will be shared with the copy before and with the copy after; the vertices of the tree itself are never shared. 
Formally, copy \(a\) is built as follows.
\begin{enumerate}[label=(\roman*)]
    \item For every node \(w\) of the tree, that is, every string of length at most \(b\), introduce a vertex \(z_{a,w}\), which represents \(w\) in copy \(a\). We call these vertices the \emph{node vertices} of copy \(a\). The node vertex of the empty string is the \emph{root} \(\rho_a\), and for \(x\in\bits^b\), the node vertex \(z_{a,x}\) is the \emph{leaf} of \(x\).
    \item For every string \(w\) of length less than \(b\) and every \(\beta\in\{0,1\}\), we subdivide the edge from \(w\) to its child \(w'=w\beta\): we introduce four new vertices, the \emph{internal vertices} of the edge into \(w'\), and the directed path
    \[
        z_{a,w}\ \to\ u^1_{a,w'}\ \to\ v^1_{a,w'}\ \to\ u^2_{a,w'}\ \to\ v^2_{a,w'}\ \to\ z_{a,w'}.
    \]
    For \(j\in\{1,2\}\), we call the arc \(e^j_{a,w'}=u^j_{a,w'}v^j_{a,w'}\) the \emph{\(j\)-th arc} of the edge into \(w'\). 
    % Thus every edge of the tree carries a first arc \(e^1_{a,w'}\) and a second arc \(e^2_{a,w'}\).
\end{enumerate}
For \(x\in\bits^b\), the \emph{root-to-leaf path} \(P_a(x)\) starts at \(\rho_a\), follows the subdivided edges into \(x[1..1]\), \(x[1..2]\), \ldots, \(x[1..b]\), and ends at the leaf \(z_{a,x}\). It has \((b+1)+4b=5b+1\) vertices, and we say that it \emph{selects} \(x\).

\medskip
\noindent\textbf{Gluing consecutive copies.} 
% Every copy is glued to the copy before it using its first arcs, and to the copy after it using its second arcs, or the other way around; we alternate so that each arc is used at most once. Moreover, we glue the edge into every node \(w\) to the edge into its \emph{sibling} \(\overline w\) in the next copy, and we glue the two arcs \emph{antiparallel}, so that they form a directed 2-cycle.
% 
Let \(a\in[d-1]\), and let \(j=1\) if \(a\) is odd and \(j=2\) if \(a\) is even. For every nonempty string \(w\) of length at most \(b\), we glue the \(j\)-th arc of the edge into \(w\) in copy \(a\) and the \(j\)-th arc of the edge into \(\overline w\) in copy \(a+1\) by identifying
\begin{equation}\label{eq:gluing}
    u^j_{a,w}\ =\ v^j_{a+1,\overline w}
    \quad\text{and}\quad
    v^j_{a,w}\ =\ u^j_{a+1,\overline w}.
\end{equation}
Copy \(a\) is glued to copy \(a-1\) using one of the two arcs of each edge, and to copy \(a+1\) using the other. Hence every vertex is glued to at most one other vertex, copies that are not consecutive share no vertices, and node vertices are never glued. In particular, every root and every leaf belongs to a single copy. We denote the resulting digraph, that is, the union of the \(d\) copies after the gluing in~\eqref{eq:gluing}, by \(\mathcal C^\downarrow_d\) and call it the \emph{downward consistency gadget} with \(d\) copies. The \emph{upward consistency gadget} \(\mathcal C^\uparrow_d\) is the digraph obtained from \(\mathcal C^\downarrow_d\) by reversing every arc. In the upward gadget, the root-to-leaf path \(P_a(x)\) is traversed in the reverse direction, from the leaf \(z_{a,x}\) up to \(\rho_a\).

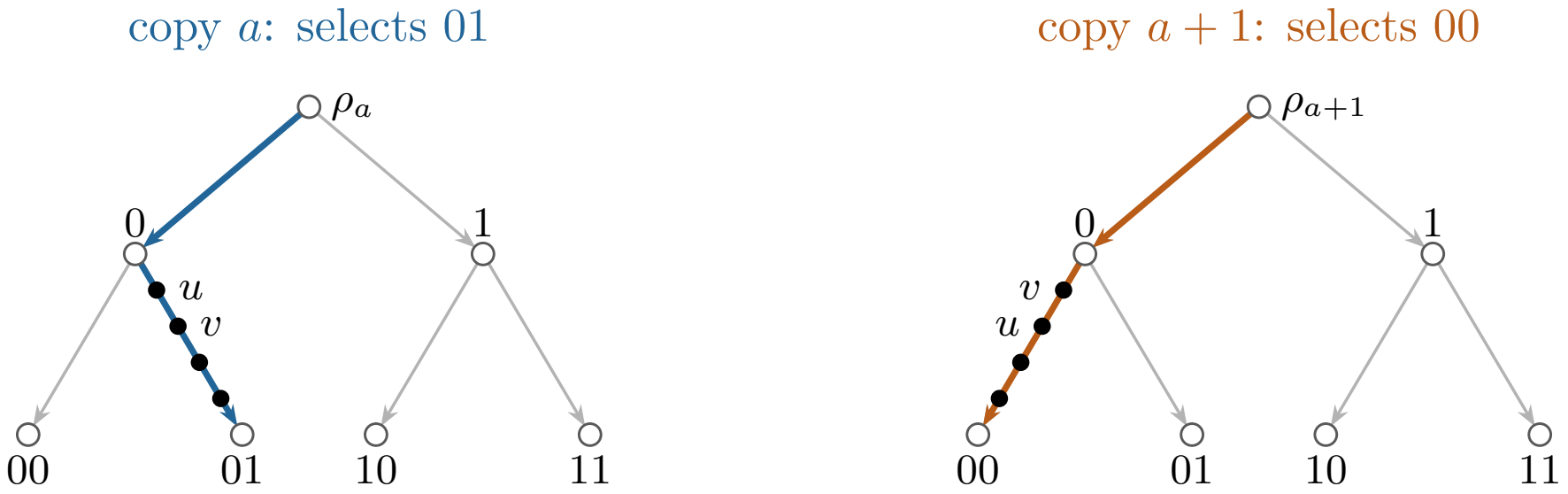
\begin{figure}[htbp]
    \centering
    \begingroup
    \definecolor{routeA}{HTML}{226699}
    \definecolor{routeB}{HTML}{B85C18}
    \begin{tikzpicture}[
        >={Stealth[length=1.6mm,width=1.15mm]},
        every node/.style={font=\small},
        vertex/.style={circle,draw=black!65,fill=white,line width=.55pt,inner sep=1.65pt},
        dot/.style={circle,fill=black,inner sep=1.3pt},
        edge/.style={draw=black!30,line width=.65pt,->},
        route a/.style={draw=routeA,line width=1.35pt,->},
        route b/.style={draw=routeB,line width=1.35pt,->},
        lab/.style={font=\footnotesize,inner sep=1.5pt}
        ]
        \node[text=routeA] at (3,.58) {copy \(a\): selects \(01\)};
        \node[text=routeB] at (10.1,.58) {copy \(a+1\): selects \(00\)};
        % Binary trees; internal vertices are suppressed except on the two relevant edges.
        \foreach \c/\X in {A/3,B/10.1}{
        \coordinate (\c r) at (\X,0);
        \coordinate (\c 0) at (\X-1.3,-1.1);
        \coordinate (\c 1) at (\X+1.3,-1.1);
        \coordinate (\c 00) at (\X-2.1,-2.45);
        \coordinate (\c 01) at (\X-.5,-2.45);
        \coordinate (\c 10) at (\X+.5,-2.45);
        \coordinate (\c 11) at (\X+2.1,-2.45);
        \foreach \u/\v in {r/0,r/1,0/00,0/01,1/10,1/11}
        \draw[edge,shorten <=2pt,shorten >=2pt] (\c\u)--(\c\v);
        }
        % The selected root-to-leaf paths.
        \foreach \u/\v in {r/0,0/01}
        \draw[route a,shorten <=2pt,shorten >=2pt] (A\u)--(A\v);
        \foreach \u/\v in {r/0,0/00}
        \draw[route b,shorten <=2pt,shorten >=2pt] (B\u)--(B\v);
        % Node vertices and labels.
        \foreach \c in {A,B}{
        \foreach \w in {r,0,1,00,01,10,11}
        \node[vertex] at (\c\w) {};
        \foreach \w in {0,1}
        \node[lab,above=2pt] at (\c\w) {\(\w\)};
        \foreach \w in {00,01,10,11}
        \node[lab,below=3pt] at (\c\w) {\(\w\)};
        }
        \node[lab,right=3pt] at (Ar) {\(\rho_a\)};
        \node[lab,right=3pt] at (Br) {\(\rho_{a+1}\)};
        % The four internal vertices of the edges into 01 (copy a) and 00 (copy a+1).
        \foreach \f in {.2,.4,.6,.8}{
        \node[dot] at ($(A0)!\f!(A01)$) {};
        \node[dot] at ($(B0)!\f!(B00)$) {};
        }
        % Equal letters indicate glued vertices.
        \node[lab,right=3pt] at ($(A0)!.2!(A01)$) {\(u\)};
        \node[lab,right=3pt] at ($(A0)!.4!(A01)$) {\(v\)};
        \node[lab,left=3pt] at ($(B0)!.2!(B00)$) {\(v\)};
        \node[lab,left=3pt] at ($(B0)!.4!(B00)$) {\(u\)};
    \end{tikzpicture}
    \endgroup
    \caption{Two consecutive copies for \(b=2\) before gluing, with glued first arcs. Equal labels mark glued vertices, so the paths selecting \(01\) and \(00\) traverse the glued arc in opposite directions.}
    \label{fig:gadget}
\end{figure}

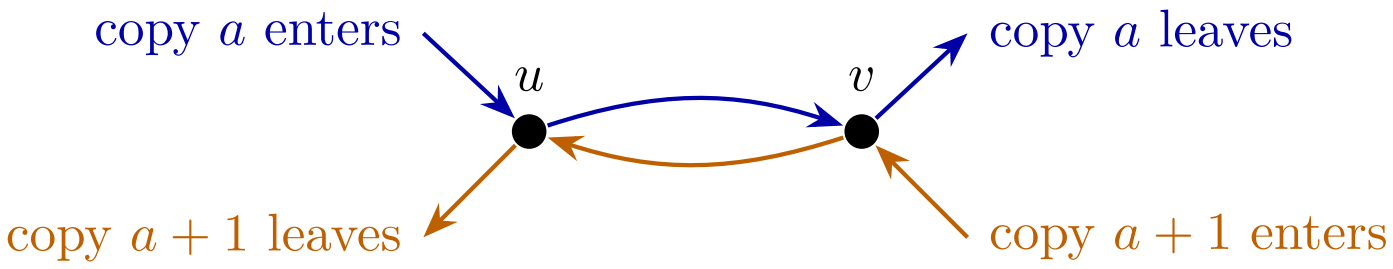
\begin{figure}[ht]
    \centering
    \begin{tikzpicture}[>=Stealth,thick,
        dot/.style={circle,fill=black,inner sep=2.3pt},
        every node/.style={font=\small}]
        \node[dot,label=above:\(u\)] (u) at (0,0) {};
        \node[dot,label=above:\(v\)] (v) at (2.2,0) {};
        \node[anchor=east,text=blue!65!black] (ain) at (-.7,.65) {copy \(a\) enters};
        \node[anchor=west,text=blue!65!black] (aout) at (2.9,.65) {copy \(a\) leaves};
        \node[anchor=west,text=orange!75!black] (bin) at (2.9,-.7) {copy \(a+1\) enters};
        \node[anchor=east,text=orange!75!black] (bout) at (-.7,-.7) {copy \(a+1\) leaves};
        \draw[->,blue!65!black] (ain.east)--(u);
        \draw[->,blue!65!black] (u) to[bend left=18] (v);
        \draw[->,blue!65!black] (v)--(aout.west);
        \draw[->,orange!75!black] (bin.west)--(v);
        \draw[->,orange!75!black] (v) to[bend left=18] (u);
        \draw[->,orange!75!black] (u)--(bout.east);
    \end{tikzpicture}
    \caption{Two glued arcs, with \(u=u^j_{a,w}=v^j_{a+1,\overline w}\) and \(v=v^j_{a,w}=u^j_{a+1,\overline w}\). A path that visits both \(u\) and \(v\) leaves along the copy it entered on.}
    \label{fig:pair}
\end{figure}

Before stating the properties of the gadget, let us explain why we glue the edges into siblings. If the root-to-leaf paths in copies \(a\) and \(a+1\) select the same leaf \(x\), then they use the edges into exactly the same nodes, and no node on one of them is the sibling of a node on the other, so they are disjoint (see Figure~\ref{fig:gadget}). If they select different leaves \(x\neq y\), and \(\ell\) is the first position in which \(x\) and \(y\) differ, then \(x[1..\ell]\) and \(y[1..\ell]\) are siblings, so the edges into them are glued and the two paths meet at depth \(\ell\).
The following lemma states the properties of the gadget that we need.

\begin{lemma}\label{lem:gadget}
    Let \(d\ge1\), and let \(\mathcal C\) be either \(\mathcal C^\downarrow_d\) or \(\mathcal C^\uparrow_d\).
    \begin{enumerate}[label=(\roman*)]
        \item\label{itm:length} Every path in \(\mathcal C\) has at most \(5b+1\) vertices.
        \item\label{itm:tight} Every path in \(\mathcal C\) with exactly \(5b+1\) vertices is a root-to-leaf path \(P_a(x)\) for some \(a\in[d]\) and \(x\in\bits^b\).
        \item\label{itm:meet} Let \(a\neq a'\) and \(x,y\in\bits^b\). Then \(V(P_a(x))\cap V(P_{a'}(y))\ne\varnothing\) if and only if \(|a-a'|=1\) and \(x\neq y\).
    \end{enumerate}
\end{lemma}

\begin{proof}
    We prove the lemma for \(\mathcal C=\mathcal C^\downarrow_d\). Since \(\mathcal C^\uparrow_d\) is obtained by reversing every arc, its paths are exactly the reverses of the paths of \(\mathcal C^\downarrow_d\), so the lemma holds for \(\mathcal C^\uparrow_d\) as well.

    We partition \(V(\mathcal C)\) into \emph{levels}. For \(\ell\in\{0,\ldots,b\}\) and for \(\ell\in[b]\) and \(j\in\{1,2\}\), respectively, let
    \[
        N_\ell\ =\ \{z_{a,w}: a\in[d],\ |w|=\ell\}
        \quad\text{and}\quad
        A_{\ell,j}\ =\ \{u^j_{a,w},\,v^j_{a,w}: a\in[d],\ |w|=\ell\}.
    \]
    The gluing in~\eqref{eq:gluing} only merges vertices within the same set \(A_{\ell,j}\), so these \(3b+1\) sets partition \(V(\mathcal C)\). We order them as
    \[
        N_0,\ A_{1,1},\ A_{1,2},\ N_1,\ A_{2,1},\ A_{2,2},\ N_2,\ \ldots,\ A_{b,1},\ A_{b,2},\ N_b.
    \]
    Every set \(A_{\ell,j}\) is partitioned into the \emph{blocks} \(\{u^j_{a,w},v^j_{a,w}\}\), where two blocks that were glued by~\eqref{eq:gluing} are the same block. By construction, every arc \(xy\in E(\mathcal C)\) is of one of two kinds. Either \(y\) lies in the level immediately after the level of \(x\), and we call \(xy\) a \emph{forward arc}; or \(x\) and \(y\) lie in the same block, that is, \(xy\) is a \(j\)-th arc \(e^j_{a,w}\), and we call \(xy\) a \emph{block arc}.

    \begin{claim}\label{clm:gadget-length}
        Every path in \(\mathcal C\) has at most \(5b+1\) vertices.
    \end{claim}

    \begin{claimproof}
        Let \(P\) be a path in \(\mathcal C\). Since every arc is a forward arc or a block arc, the levels of the vertices along \(P\) never decrease, and they increase by at most one in each step. Hence, for every level \(\Lambda\), the vertices of \(P\) in \(\Lambda\) form a subpath of \(P\), all of whose arcs are block arcs. If \(\Lambda=N_\ell\), there are no such arcs, so \(|V(P)\cap N_\ell|\le1\). If \(\Lambda=A_{\ell,j}\), the subpath lies within a single block, so \(|V(P)\cap A_{\ell,j}|\le2\). Summing over the \(b+1\) node levels and the \(2b\) arc levels,
        \[
            |P|\ \ =\ \ \sum_{\ell=0}^{b}|V(P)\cap N_\ell|\ +\ \sum_{\ell=1}^{b}\sum_{j=1}^{2}|V(P)\cap A_{\ell,j}|\ \ \le\ \ (b+1)\ +\ 4b\ \ =\ \ 5b+1.
        \]
        \\[-20pt]\qedhere
    \end{claimproof}

    \begin{claim}\label{clm:gadget-tight}
        Every path in \(\mathcal C\) with exactly \(5b+1\) vertices is a root-to-leaf path \(P_a(x)\) for some \(a\in[d]\) and \(x\in\bits^b\).
    \end{claim}

    \begin{claimproof}
        Let \(P=(p_0,p_1,\ldots,p_{5b})\) be a path with \(5b+1\) vertices. Then every inequality in the proof of Claim~\ref{clm:gadget-length} is an equality, so for every \(\ell\in[b]\),
        \[
            p_{5\ell-5}\in N_{\ell-1},\qquad p_{5\ell-4},p_{5\ell-3}\in A_{\ell,1},\qquad p_{5\ell-2},p_{5\ell-1}\in A_{\ell,2},\qquad p_{5\ell}\in N_\ell.
        \]
        In particular, \(p_0=\rho_a\) for some \(a\in[d]\). We show by induction on \(\ell\) that there is a string \(w_\ell\) of length \(\ell\) with \(p_{5\ell}=z_{a,w_\ell}\), where \(w_\ell\) is a child of \(w_{\ell-1}\) and
        \[
            (p_{5\ell-4},p_{5\ell-3},p_{5\ell-2},p_{5\ell-1},p_{5\ell})\ \ =\ \ (u^1_{a,w_\ell},\,v^1_{a,w_\ell},\,u^2_{a,w_\ell},\,v^2_{a,w_\ell},\,z_{a,w_\ell}).
        \]
        Let \(w_0\) be the empty string, so that \(p_0=z_{a,w_0}\). Let \(\ell\in[b]\) and assume that \(p_{5\ell-5}=z_{a,w_{\ell-1}}\); we follow \(P\) one step at a time. Node vertices are never glued, so the out-neighbors of \(z_{a,w_{\ell-1}}\) are \(u^1_{a,w_{\ell-1}0}\) and \(u^1_{a,w_{\ell-1}1}\), and hence \(p_{5\ell-4}=u^1_{a,w_\ell}\) for a child \(w_\ell\) of \(w_{\ell-1}\). Now let \(j\in\{1,2\}\) and suppose that \(p_{5\ell-6+2j}=u^j_{a,w_\ell}\). The next vertex \(p_{5\ell-5+2j}\) lies in the same level \(A_{\ell,j}\), so the arc between them is a block arc, and \(p_{5\ell-5+2j}\) lies in the block \(\{u^j_{a,w_\ell},v^j_{a,w_\ell}\}\) of \(u^j_{a,w_\ell}\); hence \(p_{5\ell-5+2j}=v^j_{a,w_\ell}\). The vertex after it, \(p_{5\ell-4+2j}\), lies in the next level. If \(v^j_{a,w_\ell}\) is not glued to another vertex, its only out-neighbor in the next level is its successor on the path
        \[
            z_{a,w_{\ell-1}}\ \to\ u^1_{a,w_\ell}\ \to\ v^1_{a,w_\ell}\ \to\ u^2_{a,w_\ell}\ \to\ v^2_{a,w_\ell}\ \to\ z_{a,w_\ell}.
        \]
        Otherwise \(v^j_{a,w_\ell}=u^j_{a',\overline{w_\ell}}\) for some \(a'\in\{a-1,a+1\}\), and as a vertex of copy \(a'\) its only out-neighbor is \(v^j_{a',\overline{w_\ell}}=u^j_{a,w_\ell}\), which lies in the same level. In both cases, \(p_{5\ell-4+2j}\) is the successor of \(v^j_{a,w_\ell}\) on this path, that is, \(u^2_{a,w_\ell}\) for \(j=1\) and \(z_{a,w_\ell}\) for \(j=2\).
        This completes the induction. For \(\ell=b\), we obtain \(P=P_a(x)\) with \(x=w_b\).
    \end{claimproof}

    \begin{claim}\label{clm:gadget-meet}
        Let \(a\neq a'\) and \(x,y\in\bits^b\). Then \(V(P_a(x))\cap V(P_{a'}(y))\ne\varnothing\) if and only if \(|a-a'|=1\) and \(x\neq y\).
    \end{claim}

    \begin{claimproof}
        By definition,
        \[
            V(P_a(x))\ \ =\ \ \bigl\{z_{a,x[1..\ell]}:0\le\ell\le b\bigr\}\ \cup\ \bigl\{u^j_{a,x[1..\ell]},\,v^j_{a,x[1..\ell]}:\ell\in[b],\ j\in\{1,2\}\bigr\},
        \]
        where \(x[1..0]\) denotes the empty string. Node vertices are never glued, and by~\eqref{eq:gluing}, a vertex of copy \(a\) is glued to a vertex of copy \(a'\ne a\) only if \(|a-a'|=1\). So if \(|a-a'|\ge2\), the two paths are disjoint. Now let \(a'=a+1\) (the case \(a'=a-1\) is symmetric), and let \(j\) be the index used in~\eqref{eq:gluing} for the copies \(a\) and \(a+1\). Then the vertices of copy \(a\) that also belong to copy \(a+1\) are exactly the vertices \(u^j_{a,w}=v^j_{a+1,\overline w}\) and \(v^j_{a,w}=u^j_{a+1,\overline w}\), for nonempty strings \(w\) of length at most \(b\). Therefore,
        \[
            V(P_a(x))\cap V(P_{a+1}(y))\ne\varnothing
            \ \ \iff\ \
            \overline{x[1..\ell]}=y[1..\ell]\ \text{for some}\ \ell\in[b].
        \]
        The right-hand side says that \(x\) and \(y\) agree in the first \(\ell-1\) positions and differ in position \(\ell\). Such an \(\ell\) exists if and only if \(x\neq y\), namely the first position in which \(x\) and \(y\) differ.
    \end{claimproof}

    This concludes the proof of the lemma, as Claims~\ref{clm:gadget-length}, \ref{clm:gadget-tight}, and~\ref{clm:gadget-meet} are exactly parts~\ref{itm:length}, \ref{itm:tight}, and~\ref{itm:meet} of the lemma.
\end{proof}

\subsection{The reduction}\label{subsec:reduction}

Let \((G,k,(V_1,\ldots,V_k))\) be an instance of \mcclique{}, where \(G\) has \(n\) vertices and every \(V_i\) is nonempty. Let \(b=\max\{1,\lceil\log n\rceil\}\). Since \(2^b\ge n\), we may associate every vertex of \(G\) with a distinct string of length \(b\); from now on, \(V(G)\subseteq\bits^b\), so every vertex of \(G\) can be considered a leaf of the binary tree of depth \(b\).

For \(1\le i<j\le k\), let \(E_{i,j}\) be the set of edges of \(G\) between \(V_i\) and \(V_j\). We always write an edge of \(E_{i,j}\) as \(xy\) with \(x\in V_i\) and \(y\in V_j\). It is convenient to also define \(E_{i,i}=\{xx: x\in V_i\}\), which contains one ``loop'' for every vertex of \(V_i\). We call the pairs \((i,j)\) with \(1\le i\le j\le k\) the \emph{pairs}. There are
\[
    p\ \ :=\ \ k\ +\ \binom k2\ \ =\ \ \frac{k(k+1)}2
\]
pairs, and we list them in lexicographic order as \((i_1,j_1),(i_2,j_2),\ldots,(i_p,j_p)\).

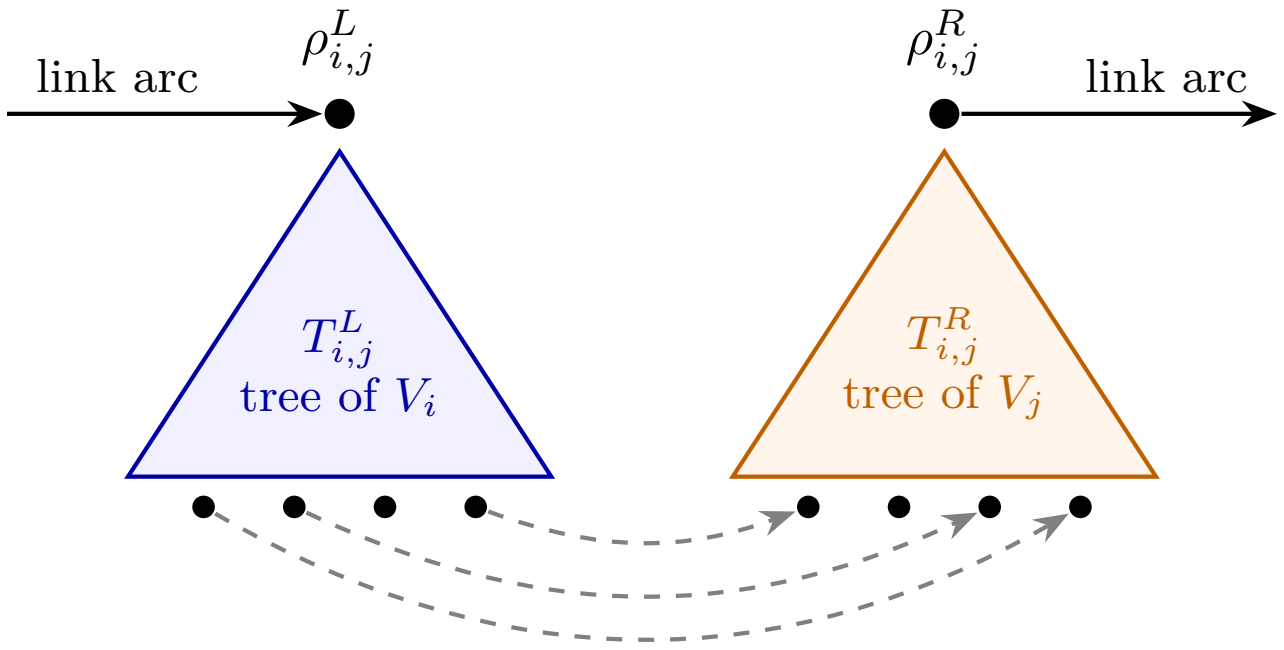
\begin{figure}[ht]
    \centering
    \begin{tikzpicture}[>=Stealth,thick,
        dot/.style={circle,fill=black,inner sep=2pt},
        every node/.style={font=\small}]
        \node[dot,label=above:\(\rho^L_{i,j}\)] (rl) at (0,0) {};
        \node[dot,label=above:\(\rho^R_{i,j}\)] (rr) at (4,0) {};
        \draw[blue!65!black,fill=blue!6] (0,-.25)--(-1.4,-2.4)--(1.4,-2.4)--cycle;
        \draw[orange!75!black,fill=orange!8] (4,-.25)--(2.6,-2.4)--(5.4,-2.4)--cycle;
        \node[text=blue!65!black,font=\footnotesize,align=center] at (0,-1.65) {\(T^L_{i,j}\)\\tree of \(V_i\)};
        \node[text=orange!75!black,font=\footnotesize,align=center] at (4,-1.65) {\(T^R_{i,j}\)\\tree of \(V_j\)};
        \foreach \i in {0,1,2,3}{
        \node[dot,inner sep=1.5pt] (tl\i) at (-0.9+0.6*\i,-2.6) {};
        \node[dot,inner sep=1.5pt] (tr\i) at (3.1+0.6*\i,-2.6) {};
        }
        \draw[->,dashed,gray] (tl1) to[bend right=25] (tr2);
        \draw[->,dashed,gray] (tl3) to[bend right=20] (tr0);
        \draw[->,dashed,gray] (tl0) to[bend right=30] (tr3);
        \draw[->] (-2.2,0)--(rl) node[pos=.35,above,font=\footnotesize] {link arc};
        \draw[->] (rr)--(6.2,0) node[pos=.65,above,font=\footnotesize] {link arc};
    \end{tikzpicture}
    \caption{The pair \((i,j)=(i_t,j_t)\). Dashed edge arcs represent the edges in \(E_{i,j}\), and link arcs lead to the previous and the next pair.}
    \label{fig:overview}
\end{figure}

\medskip
\noindent\textbf{Construction.} We construct an instance \((D,k')\) of \dpath{} as follows; see Figure~\ref{fig:overview}.
\begin{enumerate}[label=(\roman*)]
    \item For every \(i\in[k]\), introduce a \emph{left gadget} \(\mathcal L_i\), which is a downward consistency gadget \(\mathcal C^\downarrow_{k-i+1}\), and a \emph{right gadget} \(\mathcal R_i\), which is an upward consistency gadget \(\mathcal C^\uparrow_{i}\), both of depth \(b\). We name the copies of the tree in these gadgets after the pairs that will use them: the copies in \(\mathcal L_i\) are \(T^L_{i,i},T^L_{i,i+1},\ldots,T^L_{i,k}\), in this order, and the copies in \(\mathcal R_i\) are \(T^R_{1,i},T^R_{2,i},\ldots,T^R_{i,i}\), in this order. These \(2k\) gadgets are pairwise vertex-disjoint.
    \item Thus every pair \((i,j)\) has a \emph{left copy} \(T^L_{i,j}\) of the tree of \(V_i\) and a \emph{right copy} \(T^R_{i,j}\) of the tree of \(V_j\). We write \(\rho^L_{i,j}\) and \(P^L_{i,j}(x)\) for the root and the root-to-leaf paths of \(T^L_{i,j}\), and \(\rho^R_{i,j}\) and \(P^R_{i,j}(y)\) for those of \(T^R_{i,j}\).
    \item For every pair \((i,j)\) and every \(xy\in E_{i,j}\), add an \emph{edge arc} from the leaf of \(x\) in \(T^L_{i,j}\) to the leaf of \(y\) in \(T^R_{i,j}\).
    \item For every \(t\in[p-1]\), add a \emph{link arc} from \(\rho^R_{i_t,j_t}\) to \(\rho^L_{i_{t+1},j_{t+1}}\), which connects the pair \((i_t,j_t)\) to the next pair.
    \item Let \(k'=2p(5b+1)\), which is the value in Theorem~\ref{thm:reduction}.
\end{enumerate}

For a pair \((i,j)\) and an edge \(xy\in E_{i,j}\), the \emph{pass} \(Q_{i,j}(xy)\) through \((i,j)\) is the path that walks down \(P^L_{i,j}(x)\), takes the edge arc, and walks up \(P^R_{i,j}(y)\) to \(\rho^R_{i,j}\). It has \(10b+2\) vertices. Note that a pass through \((i,j)\) with \(i<j\) selects an edge \(xy\) of \(E_{i,j}\), while a pass through \((i,i)\) selects the same vertex \(x\in V_i\) in a left and in a right copy. The intended solution is the path
\[
    Q_{i_1,j_1}(e_1),\ Q_{i_2,j_2}(e_2),\ \ldots,\ Q_{i_p,j_p}(e_p),
\]
where consecutive passes are joined by link arcs, for some choice of edges \(e_t\in E_{i_t,j_t}\). It has \(p(10b+2)=k'\) vertices.

We are now ready to prove Theorem~\ref{thm:reduction}, which we restate for convenience.

\begin{restatement}{thm:reduction}
    \ReductionThmStatement
\end{restatement}

% Number the claims below after Theorem~\ref{thm:reduction}; undone after the proof.
\addtocounter{lemma}{-1}\setcounter{claim}{0}

\begin{proof}
    The construction is clearly computable in time polynomial in \(n\). To analyze paths in \(D\), we split them according to the gadgets. For a path \(P\) in \(D\), a \emph{visit} of \(P\) to a gadget is a maximal subpath of \(P\) all of whose vertices lie in that gadget. Since the gadgets partition \(V(D)\), every vertex of \(P\) lies in exactly one visit. The only arcs of \(D\) between two vertices of a gadget are the arcs of the gadget itself, so every visit is a path in its gadget. Hence, by Lemma~\ref{lem:gadget}\ref{itm:length} and~\ref{itm:tight}, every visit has at most \(5b+1\) vertices, and a visit with exactly \(5b+1\) vertices is a root-to-leaf path of one of the copies of its gadget, traversed upward if the gadget is a right gadget.

    \begin{claim}\label{clm:length}
        Every path in \(D\) has at most \(k'\) vertices.
    \end{claim}

    \begin{claimproof}
        Let \(P\) be a path in \(D\). The only arcs entering a left gadget \(\mathcal L_i\) from outside are link arcs, each ending at one of the \(k-i+1\) roots of \(\mathcal L_i\). Hence every visit to \(\mathcal L_i\), except possibly a visit at the beginning of \(P\), is entered along a link arc, and different visits are entered along different link arcs. Since there are only \(p-1\) link arcs, \(P\) makes at most \((p-1)+1=p\) visits to left gadgets. Symmetrically, the only arcs leaving a right gadget \(\mathcal R_i\) are link arcs, each starting at one of the \(i\) roots of \(\mathcal R_i\). So every visit to \(\mathcal R_i\), except possibly a visit at the end of \(P\), is left along a link arc, and \(P\) makes at most \(p\) visits to right gadgets. Since every visit has at most \(5b+1\) vertices,
        \[
            |P|\ \ \le\ \ 2p(5b+1)\ \ =\ \ k'.
        \]
        \\[-20pt]\qedhere
    \end{claimproof}

    \begin{claim}\label{clm:clique-to-path}
        If \(G\) contains a multicolored clique, then \(D\) contains a \(k'\)-path.
    \end{claim}

    \begin{claimproof}
        Let \(v_1\in V_1,\ldots,v_k\in V_k\) be a multicolored clique in \(G\). In every copy of the tree of \(V_i\), left or right, we select \(v_i\). That is, for every pair \((i,j)\) we take the pass \(Q_{i,j}(v_iv_j)\). This pass exists, since \(v_iv_j\in E_{i,j}\): for \(i<j\) because \(v_i\) and \(v_j\) are adjacent, and for \(i=j\) by the definition of \(E_{i,i}\). Consider
        \[
            P\ \ =\ \ Q_{i_1,j_1}(v_{i_1}v_{j_1}),\ Q_{i_2,j_2}(v_{i_2}v_{j_2}),\ \ldots,\ Q_{i_p,j_p}(v_{i_p}v_{j_p}).
        \]
        Consecutive passes are joined by link arcs, so consecutive vertices of \(P\) are joined by arcs. To see that \(P\) has no repeated vertices, note that all root-to-leaf paths used in the same gadget select the same vertex, and are therefore pairwise disjoint by Lemma~\ref{lem:gadget}\ref{itm:meet}. Moreover, distinct gadgets are disjoint. Hence \(P\) is a path, and it has \(p(10b+2)=k'\) vertices.
    \end{claimproof}

    \begin{claim}\label{clm:path-to-clique}
        If \(D\) contains a \(k'\)-path, then \(G\) contains a multicolored clique.
    \end{claim}

    \begin{claimproof}
        Let \(P\) be a \(k'\)-path in \(D\). Then all bounds in the proof of Claim~\ref{clm:length} are tight, so \(P\) makes exactly \(p\) visits to left gadgets and exactly \(p\) visits to right gadgets, each with exactly \(5b+1\) vertices. Hence every visit to a left gadget is a root-to-leaf path of a left copy, and different visits start at different roots. Since there are exactly \(p\) left copies, every left copy \(T^L_{i,j}\) contains exactly one visit, which we write as \(P^L_{i,j}(x_{i,j})\). In the same way, every right copy \(T^R_{i,j}\) contains exactly one visit \(P^R_{i,j}(y_{i,j})\), which starts at the leaf of \(y_{i,j}\) and ends at \(\rho^R_{i,j}\).

        Next, we show that \(x_{i,j}y_{i,j}\in E_{i,j}\) for every pair \((i,j)\). The arcs between different gadgets are the edge arcs, which go from left gadgets to right gadgets, and the link arcs, which go from right gadgets to left gadgets. Hence the visits of \(P\) alternate between left and right gadgets. The visit \(P^R_{i_p,j_p}(y_{i_p,j_p})\) ends at \(\rho^R_{i_p,j_p}\), which has no out-neighbor outside its gadget, so it is the last visit of \(P\). As there are \(p\) visits of each kind, \(P\) starts with a visit to a left gadget, and every visit to a left gadget is followed by a visit to a right gadget. Now fix a pair \((i,j)\). The visit \(P^L_{i,j}(x_{i,j})\) ends at the leaf of \(x_{i,j}\) in \(T^L_{i,j}\), and \(P\) continues along an edge arc to the leaf of some \(y\) in \(T^R_{i,j}\) with \(x_{i,j}y\in E_{i,j}\). The next visit starts at this leaf, and leaves belong to a single copy, so this visit is the visit \(P^R_{i,j}(y_{i,j})\) of \(T^R_{i,j}\). Hence \(y=y_{i,j}\), and \(x_{i,j}y_{i,j}\in E_{i,j}\).

        Finally, fix \(i\in[k]\). The visits of \(P\) in consecutive copies in \(\mathcal L_i\) are disjoint, since \(P\) has no repeated vertices, so by Lemma~\ref{lem:gadget}\ref{itm:meet} they select the same vertex. Hence all visits of \(P\) in \(\mathcal L_i\) select the same vertex, which we denote by \(v^L_i\). In the same way, all visits of \(P\) in \(\mathcal R_i\) select the same vertex \(v^R_i\). Consequently, \(v^L_iv^R_j\in E_{i,j}\) for every pair \((i,j)\). For \(i=j\), this means that \(v^L_i=v^R_i\), and we denote this vertex of \(V_i\) by \(v_i\). For \(i<j\), it means that \(v_iv_j\) is an edge of \(G\). Hence \(v_1\in V_1,\ldots,v_k\in V_k\) is a multicolored clique in \(G\).
    \end{claimproof}

    \begin{claim}\label{clm:size}
        \(|V(D)|=O(k^2n)\) and \(|E(D)|=O(k^2n^2)\).
    \end{claim}

    \begin{claimproof}
        Note that \(2^b\le2n\). Each copy of the tree has \((2^{b+1}-1)+4(2^{b+1}-2)=O(n)\) vertices and \(O(n)\) arcs, and gluing does not increase these numbers. There are \(2p=O(k^2)\) copies, two for every pair, and \(p-1\) link arcs. Finally, each pair has at most \(n^2\) edge arcs. Altogether, \(|V(D)|=O(k^2n)\) and \(|E(D)|=O(k^2n^2)\). Gluing creates neither loops nor parallel arcs: two glued arcs point in opposite directions, and every other arc of a copy has at most one endpoint in any other copy.
    \end{claimproof}

    This concludes the proof of the theorem, as Claim~\ref{clm:length} is part~(i), Claims~\ref{clm:clique-to-path} and~\ref{clm:path-to-clique} together give part~(ii), and Claim~\ref{clm:size} is part~(iii).
\end{proof}
\addtocounter{lemma}{1}

\subsection{The subexponential-time consequence}\label{subsec:consequence}

We now prove Theorem~\ref{thm:main}, which we restate for convenience.

\begin{restatement}{thm:main}
    \MainThmStatement
\end{restatement}

\begin{proof}
    Let \(\mathcal A\) be an algorithm for \dpath{} with running time at most \(2^{k/s(k)}N^c\) for a constant \(c\). We use it to solve \mcclique{}. Given an instance \((G,k,(V_1,\ldots,V_k))\) where \(G\) has \(n\) vertices and every \(V_i\) is nonempty, we compute the instance \((D,k')\) of Theorem~\ref{thm:reduction}, run \(\mathcal A\) on it, and return its answer. This is correct by Theorem~\ref{thm:reduction}(ii). It remains to bound the running time.

    The reduction takes polynomial time, and by Theorem~\ref{thm:reduction}(iii), the size of \((D,k')\) is \(N=(nk)^{O(1)}\). Since \(k+1\le2k\) and \(1\le b\le\log(2n)\), we have \(5b+1\le6b\le6\log(2n)\), and hence
    \[
        k'\ \ =\ \ k(k+1)(5b+1)\ \ \le\ \ 12k^2\log(2n).
    \]
    Let \(m_k\) be the smallest integer \(m\) with \(s(m)\ge12k^2\). It exists because \(s\) is unbounded, and it is computable from \(k\) because \(s\) is computable. If \(k'\ge m_k\), then \(s(k')\ge12k^2\), since \(s\) is nondecreasing, and so \(k'/s(k')\le k'/(12k^2)\le\log(2n)\). Otherwise \(k'<m_k\), and \(k'/s(k')\le k'<m_k\), since \(s\) has positive values. In both cases,
    \[
        2^{k'/s(k')}\ \ \le\ \ 2n\ \cdot\ 2^{m_k}.
    \]
    Hence \(\mathcal A\) runs on \((D,k')\) in time \(2^{m_k}\cdot(nk)^{O(1)}\). So \mcclique{} is fixed-parameter tractable. Since \mcclique{} is \(\Wone\)-complete~\cite[Theorem~13.25]{CyganFKLMPPS15}, this implies \(\FPT=\Wone\).
\end{proof}

\section{AI Disclaimer}
We use the categories proposed by the Simons Institute AI and TCS Working Group~\cite{simons-ai}. AI was used in the following capacity:
\begin{itemize}[nosep]
\item Asking the research question: no.
\item Coming up with the approach: yes.
\item Proof development: yes.
\item Writing and exposition: yes.
\item Checking for bugs: yes.
\item Other supporting tasks: yes.
\end{itemize}

\paragraph{Details.}
The algorithm of Theorem~\ref{thm:normal-kpath} and its proof were found by ChatGPT Pro and Astra~6.2 with Ultra reasoning effort, on November~21, 2026. Since then, we have worked on simplifying the proof and extracting its main ideas. This paper presents our first attempt at presenting the proof in a simplified form that is accessible to human readers. We had help from Claude Opus~5.5, with high reasoning effort, in writing it. We take full responsibility for the contents of the paper.

\phantomsection
\addcontentsline{toc}{section}{References}
\bibliographystyle{alphaurl}
\bibliography{ref}

\appendix
\section{Additional details of the dynamic program}
This appendix keeps two statements from earlier versions that the proofs of the main results do not use. The first is the exact Boolean table over the same indices as the witness table, with its recurrence and a deterministic single-exponential algorithm at a leaf. The second bounds how much of a parent's sparsifier lies inside a child. Notation is as in Section~\ref{sec:algorithm}.

\subsection{The exact table}\label{sec:exact-table}

Recall from Section~\ref{sec:exchange} that $T_u[\delta,\pi,\ell]$ records whether the host realizes this exact index. We give the recurrence and its compatibility test here.

\paragraph{The recurrence.}
To obtain a target index $\tau=(\delta,\pi,\ell)$ at a node $u$, we choose a set $L_0\subseteq \Eloc u$ and one index $\tau_c=(\delta_c,\pi_c,\ell_c)$ for each child $c$. Then
\begin{equation}\label{eq:ordinary-path-recurrence}
 T_u[\tau]=
 \bigvee_{\substack{L_0\subseteq \Eloc u,\;(\tau_c)_{c\in \ch(u)}\\
 L_0\ \text{and the child indices combine to give }\tau}}
 \ \bigwedge_{c\in \ch(u)} T_c[\tau_c].
\end{equation}

We test whether the choices combine as follows.
\begin{enumerate}
\item We add the edge counts, requiring $|L_0|+\sum_{c\in \ch(u)}\ell_c=\ell$. At each vertex $v$ that occurs in $\bdry u$, in a child boundary $\bdry c$, or as an endpoint of $L_0$, we compute $g(v)\coloneqq\deg_{L_0}(v)+\sum_{c\in \ch(u)}\delta_c(v)$, extending each $\delta_c$ by zero outside $\bdry c$. We require $g(v)=\delta(v)$ on $\bdry u$ and $g(v)\in\{0,2\}$ elsewhere.
\item On the vertices with $g(v)>0$, we put the ends of each edge of $L_0$ in the same class and the vertices of each class of each $\pi_c$ in the same class. We take the equivalence relation generated by these identifications. Every resulting class must contain exactly two vertices with $g(v)=1$. Restricting the classes to the used vertices of $\bdry u$ must give $\pi$, with empty intersections omitted.
\end{enumerate}

To see why the test suffices, choose any realization of each true child entry. A vertex at which two child realizations meet, or one meets an edge of $L_0$, belongs to the boundary of each child involved. Thus the degree sums give the degrees of their union at every possible meeting point. Each child path has both endpoints in its reported boundary, so the classes in the second test correspond exactly to the nonempty components of the union. Once all degrees are at most two, a component is a path if it has two degree-one vertices and a cycle if it has none. This proves that every accepted choice realizes $\tau$. Conversely, a realization of $\tau$ restricts to its local edges and one realization in each child, and these restrictions pass both tests. Edge counts add because the edge sets are disjoint even when their vertex sets overlap.

\paragraph{A leaf.}
At a leaf $u$, all edges of $H_u$ are local. Equation~\eqref{eq:ordinary-path-recurrence} asks for a forest whose components visit the prescribed classes of $\pi$. Once the order of boundary vertices on each component is fixed, we can build its paths one vertex at a time.

\begin{lemma}\label{lem:leaf-table}
Given the decomposition of Lemma~\ref{lem:decomposition}, we can compute the entire table $T_u$ of a leaf $u$ deterministically in time $2^{O(k)}|V(H_u)|^{O(1)}$.
\end{lemma}

\begin{proof}
Fix an entry $(\delta,\pi,\ell)$, and let $h\coloneqq|\pi|$. Each path component has two endpoints, both in $\bdry u$, and therefore gives one class of $\pi$. If $h=0$, the entry is true exactly when $\ell=0$. For $h>0$, we reject the entry if some class has other than two degree-one vertices or if $h>\ell$. A realization uses exactly $K\coloneqq\ell+h$ vertices, since each of its $h$ paths has one more vertex than edge. We may therefore also reject if $K>|V(H_u)|$.

We fix an order of the classes and orient each path from the smaller of its two endpoints in a fixed vertex order. Within each class we guess the order of its degree-two boundary vertices. This gives one list per class, beginning and ending at its prescribed endpoints. We seek vertex-disjoint paths that visit exactly these boundary vertices in the prescribed orders and use $K$ vertices altogether.

We build the paths in class order. A prefix starts at the first endpoint of the first class. While its current path is unfinished, it may append a fresh neighbor outside $\bdry u$ or, if adjacent, the next prescribed boundary vertex of its class. On reaching the last endpoint of a class, it may only start the next class at its prescribed first endpoint, using no edge for this step. Every appended vertex must be unused. At the last endpoint of the last class, the prefix ends. These rules generate precisely the realizations with the guessed orders when we require the final prefix to have $K$ vertices. Indeed, the steps within classes use $K-h=\ell$ edges, and each new class starts a disjoint path.

For each prefix we record its number $i$ of used vertices, its last vertex $v$, and the position $j$ of its last visited boundary vertex in the concatenated lists. At each state $(i,v,j)$ we keep a $(K-i)$-representative family of used vertex sets in the rank-$K$ uniform matroid on $V(H_u)$. Initially the family consists of the singleton containing the first endpoint. At each successive layer we form candidates by extending the retained sets according to the rules above. We compress the candidates at each new state with the deterministic representative-family algorithm of Fomin et al.~\cite{flps}, keeping at most $\binom{K}{i}$ sets in layer $i$.

To see that the candidates suffice, consider a prefix obtained by appending $x$ to a prefix of size $i$. Suppose the extended prefix avoids a set $Y$ of at most $K-i-1$ vertices. Its predecessor avoids $Y\cup\{x\}$. By representativity some retained predecessor at the same state also avoids $Y\cup\{x\}$. Its last vertex and its position in the lists agree with those of the original predecessor, so it admits the same step to $x$, including a step that starts a new class. The resulting candidate avoids $Y$. Compression preserves this property, completing the induction. Thus the entry is true exactly when some guess reaches the final endpoint in layer $K$ with a nonempty family.

Let $a\coloneqq |\bdry u|$. There are at most $k\,3^a(a+1)^a$ entries and at most $a!$ orders to try per entry. For a fixed order there are at most $K|V(H_u)|(a+1)$ states. Each retained set has at most $|V(H_u)|$ extensions, and constructing the representative families takes $2^{O(K)}|V(H_u)|^{O(1)}$ time per order using the uniform-matroid representation from Section~\ref{sec:excursions}. Since $K\le 2(k-1)$ and $a\le 12\lceil k^{2/3}\rceil+4$, enumeration contributes a factor of $2^{O(a\log(a+1)+\log k)}=2^{o(k)}$. This gives the claimed bound.
\end{proof}

\subsection{A parent's sparsifier inside a child}

\begin{corollary}\label{cor:child-sparsifier}
Let $c$ be a child of $u$ in the decomposition of Lemma~\ref{lem:decomposition}. For every subgraph $J_\Lambda$ constructed in Section~\ref{subsec:canonical-subcollections} with host $H_u$ and core $V(P_u)$, at most $d(b+1)|\sigma(c)|$ edges of $J_\Lambda$ have an endpoint in $\alpha(c)$.
\end{corollary}

\begin{proof}
Fix $\mathcal B\in\mathcal M_\Lambda$. Both ends of every excursion in $\mathcal B$ lie in $V(P_u)\subseteq\beta(u)$, which is disjoint from $\alpha(c)$. An excursion visiting $\alpha(c)$ therefore uses one edge to enter and a distinct edge to leave. Both edges have an endpoint in $\sigma(c)$ by Section~\ref{sec:prelim}. Since the excursions are edge-disjoint and their union has degree at most two at each vertex of $\sigma(c)$, at most $|\sigma(c)|$ excursions of $\mathcal B$ visit $\alpha(c)$. Each contributes at most $b+1$ edges.

Summing over $\mathcal B\in\mathcal M_\Lambda$, there are at most $(b+1)|\sigma(c)|\cdot|\mathcal M_\Lambda|$ occurrences of edges incident to $\alpha(c)$. Each such edge in $J_\Lambda$ occurs in at least $|\mathcal M_\Lambda|/d$ members. Dividing gives the bound.
\end{proof}

\end{document}